# Estimating the Economic Complexity of Services through the Organization of Work

Viktor Stojkoski[1,2,*], Petar Jolakoski[3], and César A. Hidalgo[1,4,5]

[1]Center for Collective Learning, CIAS, Corvinus University of Budapest, Budapest, Hungary
[2]Faculty of Economics–Skopje, Ss. Cyril and Methodius University in Skopje, Skopje, North Macedonia
[3]Faculty of Computer Science and Engineering, Ss. Cyril and Methodius University in Skopje, Skopje, North Macedonia
[4]Center for Collective Learning, IAST, Toulouse School of Economics, Université de Toulouse Capitole, Toulouse, France
[5]Alliance Manchester Business School, University of Manchester, Manchester, United Kingdom
[*]Corresponding author: vstojkoski@eccf.ukim.edu.mk

**Abstract**

Services account for nearly two thirds of world output, yet economic complexity measures used in international comparisons rely mainly on physical product exports, patents, research, and software. Here, we use a novel International Labour Organization dataset on the number of workers in each industry–occupation pair, which we call a job, to estimate a job-based index of economic complexity for nearly 60 countries covering goods and services. We show that ECI (jobs) explains variation in levels of income and inequality that other estimates of complexity leave unexplained. We also find that diversification in the job space is path dependent, with related industries being more strongly associated than related occupations with entries and exits. Together, these findings suggest that job-based measures can help extend economic complexity methods to the service sector.

## Introduction

Economic complexity indexes are routinely used to estimate the sophistication of economies starting from the geographic distribution of economic activities [1–5]. These indexes have grown popular because of their ability to explain long run economic growth [2,4,6–17], variations in spatial inequality [18–26], and differences in environmental performance [27–34].

For about a decade, the standard approach involved measuring complexity from the exports of goods [2]. Yet, during the last decade, this approach was greatly expanded thanks to the availability of new datasets and the recognition of important limitations affecting trade data [35,36]. This expansion built on regional and urban studies using patent applications [37,38], research papers [39,40], and employment or payroll statistics by industry [41–43], to estimate complexity. While some of these studies focused on the international scale [44–46], their combined study emerged only more recently, with the multidimensional complexity framework, the idea of estimating multiple measures of complexity simultaneously to exploit the complementarities of estimates derived from different data sources [36].

Consider the case of Australia. Australian exports include large amounts of iron ore and coal, making it rank poorly in trade-based estimates of complexity. But when looking at patents and research publications, Australia shows complexity that is hard to observe in its exports. This follows a general pattern that is idiosyncratic to trade data. Economies far from global markets (e.g. Australia, Chile, New Zealand) often specialize in products less embedded in complex value chains, whereas economies close to global centers of manufacturing (e.g. Mexico, Vietnam, Slovakia) integrate into the value chains of their neighbors [35,47]. This inflates the export complexity of the latter and understates that of the former, motivating a multidimensional framework that exploits complementarities in data sources to mitigate these biases.

This methodological expansion into patents [44,46], research [40], and software [45] has not yet reached the organization of labor. This is an important gap, as the organization of labor tends to capture information about the service sector that is absent in these other dimensions. Employment data offers a different route, recording how workers are distributed across detailed service industries and the occupations within them.

Labor data are also valuable for two further reasons. First, they are the go-to source for subnational estimates of economic complexity, which can reflect local capabilities better than export structures [43], because the allocation of workers across occupations and industries reveals capabilities that traded goods and innovation outputs capture only imperfectly. Second, they include activities that do not cross borders, such as power generation or construction. Less than 3% of the electricity generated worldwide is traded across borders [48]. Patents and research capture only part of the expertise needed to operate power systems, whereas producing and distributing energy requires engineers, technicians, and analysts who mainly serve domestic needs. Hence, a country producing few sophisticated products or patents may still sustain a skilled workforce that is reflected in its organization of labor. Yet, this dimension has remained largely absent from international comparisons, because harmonized cross-country data on employment by occupation and industry have been scarce [49].

In this paper, we follow recent work that uses occupation and industry data to study regional complexity and relatedness [50,51]. That work builds on a longer tradition of subnational complexity estimates based on employment and establishment data, from Brazil [14,17,43] and Mexico [7] to the United States [52], China [53,54], and Spain [55]. Here, we combine this approach with novel harmonized International Labour Organization employment data for 2017–2024. As in the regional literature, we define a job as an occupation–industry pair (e.g., professionals working in electricity supply), also referred to as a function in work on global value chains [56], and treat each pair as an elementary economic activity. A related literature describes work in terms of the tasks and skills it involves [57–63]. We use the term job because it captures both what workers do and the industry in which they do it, and because it connects our analysis to the regional diversification literature on which we build [50]. Jobs are a convenient unit of analysis for technical and conceptual reasons. On the technical side, they allow us to increase the granularity of data (a dataset with 10 categories for industries and 10 categories of occupations translates into 100 possible jobs or functions). But this granularity is also conceptually desirable, since unique industry-occupation pairs point to different capabilities. For example, chemists working in mining represent a different capability than those working in the food processing industry.

We investigate job-based estimates of economic complexity in three steps. First, we introduce ECI (jobs), a labor-based measure of economic complexity at the national level, and study how it relates to estimates derived from other data sources. Due to the limited country coverage in the ILO dataset, this index covers only around 50 to 60 countries depending on the year. Still, we find that service jobs are, on average, more complex than jobs in goods-producing industries. Also, we show that ECI (jobs) is positively correlated with complexity estimated from trade, patents, research papers, and software, yet produces distinct country rankings, pointing to the idea that the organization of labor captures capabilities that other sources reflect only partially.

Second, we examine whether the index complements the ability of other indicators to explain international variations in inclusive green growth [36]. We find that more complex occupation–industry structures correlate with higher incomes (proxied by GDP per capita) and with lower income inequality, but their relationship with emissions intensity remains inconclusive.

Finally, we test the principle of relatedness, the regularity that economies are more likely to enter, and less likely to exit, activities related to those they are specialized in [64]. As expected, we find that diversification in the job space is path dependent and decompose this relatedness into an industrial and an occupational channel [42,50,51]. We find that industrial relatedness is more strongly associated with entries and exits than occupational relatedness. These findings align with previous work on regional diversification showing that industry relatedness is a stronger predictor than occupational relatedness of the growth and survival of firms [42,50].

Together, these results contribute an internationally comparable estimate of economic complexity that includes the service sector and addresses a long-standing need to incorporate services more directly into the economic complexity literature.

## Economic Complexity, Services, and the Organization of Work

The study of economic complexity rests on the premise that the activities present in a location are indicative of the capabilities and productive knowledge available in an economy. Sophisticated activities require many complementary capabilities that are difficult to acquire and slow to diffuse [4,65]. Complexity methods do not specify these capabilities in advance. Instead, they infer their combined presence from the geographic distribution of economic activities, using dimensionality-reduction techniques related to those used in machine learning [3,5,66].

Economic complexity applications are based on two complementary types of measures. First, complexity metrics summarize the sophistication of a location’s productive structure. Second, relatedness metrics measure the affinity between a location and a potential new activity and are used to model path dependencies in economic and regional development [38,40–42,50,64,67–72]. Complexity thus describes the gain of specializing in an activity, while relatedness helps identify its likely paths of diversification [73].

Calculating these measures requires fine-grained data on the geography of economic activities. Without sufficient variation across both dimensions, the methods cannot reliably distinguish common activities from knowledge-intensive ones or recover stable rankings from the underlying activity structure [3]. This limits their application because few economic datasets combine detailed activity classifications with broad, internationally comparable coverage. During the decade following their introduction, these measures relied primarily on international trade data for goods. This was because trade data was readily available (initially, thanks to an important effort by Feenstra et al. [74]) and because its fine product detail, broad coverage, and long time series made it ideal for structural estimates. Since then, complexity analysis has been extended beyond exports to patents [44,46], research publications [40], digital products [75], and open-source software [45]. These extensions led to a multidimensional framework in which complexity estimates from different data sources complement each other in explaining inclusive green growth [36].

Yet, despite these advances, services remain a blind spot of this framework. Goods exports carry no direct information about services. They account for services only indirectly, since goods often use services as inputs. In fact, services account for nearly two thirds of world GDP and about half of global employment [76]. This has motivated efforts to incorporate services in economic complexity work using data on service trade. This includes a few lines of work. First, there is work using export-sophistication measures that score exports by the income of the countries that export them [77]. This work has shown that countries with more sophisticated service exports tend to grow faster [78,79]. A second line of work adds services to the country–activity matrices used to estimate economic complexity, finding that knowledge-intensive services, such as ICT and financial services, tend to be among the most complex exports and that service sophistication is associated with growth [15,80,81]. Finally, more recent work estimating digital product trade has allowed incorporating what some consider service activities with product-like qualities, such as video streaming, into international estimates of trade and economic complexity [75]. Yet, these studies were limited by services trade statistics, which distinguish only a few dozen categories, compared with the thousands of goods classified in physical product exports.

Employment data have been used extensively in regional and urban studies [41,42,50,52,57,68,72,82–84], and more recently, applied to economic history [85–87]. Early studies showed that regions tend to diversify into industries related to those they already host [41], and that occupational and skill relatedness also shape regional diversification [68,82]. Subsequent research mapped the occupation space of cities [83], documented the spatial polarization of workplace skills [57], and examined how the relatedness and complexity of workplace skills explain industrial diversification [88]. More recent work defining a job as an occupation-industry pair examines the relative contributions of industrial and occupational relatedness to regional diversification [50,51,58,72,89]. A related line of work refers to occupation–industry pairs as functions and shows that their relatedness and complexity shape functional upgrading and downgrading in global value chains in the EU [56], building on studies that measure the functional specialization of cities and countries using occupations [84,90].

Applying these approaches across countries, however, has been difficult because national employment surveys use different occupational and industrial classifications. The recently released harmonized International Labour Organization data [49] allow us to extend the study of complexity and relatedness to services and jobs to an internationally comparable setting. Yet, employment patterns may also reflect demand from high-income customers more than locally embedded productive capabilities, potentially giving rise to shallow-rooted activities. Thus, job-based measures of service complexity also require complements, and should be explored alongside trade-, technology-, research-, and software-based estimates [36].

# Data and Methods

## Data

We draw on employment data from ILOSTAT, the central statistical repository of the International Labour Organization [49]. ILOSTAT compiles labor statistics from 2013 to 2024 using national labor force surveys, establishment surveys, and administrative records, and harmonizes them onto common international standards so that the resulting series are comparable across countries.

We use its cross-tabulation which reports, for each country and year, the number of workers in every occupation-industry pair. Here, occupations follow the International Standard Classification of Occupations (ISCO-08) at the 1-digit level, giving ten major groups plus a residual "not elsewhere classified" category. Industries follow the International Standard Industrial Classification (ISIC) Rev. 4 at the 2-digit level, giving 88 divisions and 968 possible occupation–industry pairs ($11 \times 88$), or what we call jobs. Following ILOSTAT's aggregation of economic activities into agriculture (ISIC section A), industry (sections B–F), and services (sections G–U), we group jobs into two sectors. We refer to jobs in agriculture and industry (divisions 01–43), which include mining, manufacturing, utilities, and construction, as jobs in goods-producing industries, and to jobs in services (divisions 45–99) as jobs in service industries. We restrict the analysis to 2017–2024, since the cross-tabulation is markedly sparser in earlier years. Over this period, the raw data report employment for 55–71 countries per year (113 in total) and 923 of the 968 jobs. The regressions for income, inequality, and emissions intensity use 2017–2022, mainly because ECI (technology), which is based on patents, is available only until 2021. The analysis of related diversification uses only employment data and covers 2018–2024, for the 29 countries observed in every year. Several large economies, including Germany, Spain, the Netherlands, Canada, China, the Russian Federation, and the Republic of Korea, do not appear in ILOSTAT's occupation-by-industry tabulations in any year, so the results should be interpreted with this coverage in mind.

We apply two data filters that are standard in the complexity literature [2]. First, we keep countries with population above 1.5 million, which removes 22 small states and leaves 49–60 countries per year. Second, in each year we drop jobs with negligible global employment (fewer than 1,000 workers) or that appear in fewer than four countries. After these filters, 49–60 countries remain in every year from 2017 onward, against fewer than 45 in any year from 2013 to 2016, and we end up with 758–804 jobs per year (831 in total).

We note that Eurostat data allow us to extend the dataset to include 16 European countries (Belgium, Bulgaria, Croatia, Denmark, Finland, Germany, Hungary, Ireland, Lithuania, the Netherlands, Norway, Poland, Romania, Slovenia, Spain, and Sweden) using a coarser classification with ten occupation groups and 21 industry sections. The results for this extended sample lead to similar conclusions across all outcomes. Because the coarser classification reduces the number of possible jobs from 968 to 210, we keep the more granular ILOSTAT data in the main analysis and report the aggregated analysis in the Supplementary Material (Tables SM44–SM47).

## Specialization in jobs

Following standard methods, we organize the data in an output matrix $X_{cp}$, where $c$ indicates a country and $p$ a job (an occupation $o$ and industry $i$ pair $(o, i)$). $X_{cp}$ records the number of workers in country $c$ employed in job $p$. From this matrix we derive the economic complexity index (ECI) of a country and a product complexity index (PCI) for each job. We also use this matrix to estimate the relatedness of a country-job pair through a standard sequence of normalizations and transformations [4,65,66].

We first measure whether a country is relatively specialized in a job using its revealed comparative advantage (RCA),

$$R_{cp} = \frac{X_{cp} \, X}{X_c \, X_p}, \text{ where } X_c = \sum_p X_{cp}\,, \quad X_p = \sum_c X_{cp}\,, \quad X = \sum_{c,p} X_{cp},$$

which compares job $p$’s share of country $c$’s employment to job $p$’s share of world employment.

This normalization makes countries of different sizes more comparable, since it removes the effect of a country’s total employment and of a job’s global prevalence. We then binarize the revealed comparative advantage into a specialization matrix,

$$M_{cp} = 1 \text{ if } R_{cp} \geq 1 \text{ and } 0 \text{ otherwise},$$

so that $M_{cp} = 1$ if country $c$ employs proportionally more workers in job $p$ than the world average.

## Measuring complexity

Writing the diversity of a country and the ubiquity of a job as $M_c = \sum_p M_{cp}$ and $M_p = \sum_c M_{cp}$, we then define the complexity of a country and of a job as the coupled iterative mapping

$$ECI_c = \frac{1}{M_c} \sum_p M_{cp} \, PCI_p\,, \qquad PCI_p = \frac{1}{M_p} \sum_c M_{cp} \, ECI_c,$$

so that the complexity of a country $ECI_c$ is the average complexity of the jobs present in it $PCI_p$[4]. The solution of this mapping is the eigenvector associated with the second-largest eigenvalue of the row-stochastic country-country matrix

$$\widetilde{M}_{cc'} = \sum_p \frac{M_{cp} \, M_{c'p}}{M_c \, M_p},$$

which measures the similarity between two countries, weighting rare and shared specializations more heavily. Following the standard convention, we standardize the complexity scores to zero mean and unit variance.

To compare sectors, we also estimate ECI (jobs) separately from jobs in goods-producing industries and from jobs in service industries. Here, we keep the specialization matrix computed from all jobs, so that revealed comparative advantage is measured against the full employment structure of each country. We then restrict the matrix to the jobs of one sector and compute the complexity index from that submatrix with the same eigenvector method. We call the two resulting indexes goods-only and services-only ECI (jobs).

To explore the validity of this index, we compare it with estimates derived from trade [4], patents, research [36], and software data [45]. We also relate the ECI (jobs) to the three outcomes that anchor the approach used in the complexity literature: (the log of) GDP per capita at purchasing-power parity, income inequality (the Gini coefficient), and emission intensity (the log of greenhouse-gas emissions per unit of GDP). GDP per capita, emissions, population, and natural resource rents data are taken from the World Bank’s World Development Indicators [76], whereas Gini data comes from Milanovic’s All the Ginis dataset [91].

## Measuring relatedness

Relatedness relies on first estimating proximity, which captures how similar two activities are in the capabilities they require. This is inferred from how often economies specialize in both at once. Then, this is used to measure relatedness density, which quantifies how well a given activity fits an economy’s existing capabilities, and is obtained by averaging the proximity between that activity and the ones the economy is already specialized in [64,67].

Following Hidalgo et al. [64,67], we define the proximity between two jobs as the minimum of their two conditional co-specialization probabilities,

$$\phi_{pp'} = \frac{\sum_c M_{cp} M_{cp'}}{\max(M_p, M_{p'})},$$

which is high when the countries specialized in one job tend to be specialized in the other. This proximity is also used to draw the network of activities, which in our case is the job space.

The relatedness density of country $c$ to job $p$ is the proximity-weighted share of $c$’s specializations that neighbor $p$,

$$\omega_{cp} = \frac{\sum_{p'} M_{cp'} \, \phi_{pp'}}{\sum_{p'} \phi_{pp'}},$$

which is high when a country already performs many of the jobs closest to $p$.

Since a job is an occupation and an industry at once, its relatedness to a country’s existing specialization can arise from either dimension. A country may be well placed to enter a new job because it already employs workers in the same occupation elsewhere in the economy, or because it is already active in the same industry through other occupations. These two channels need not coincide, and separating them asks if diversification in the labor space is driven more by what workers do or by where they do it. Indeed, regional and firm level evidence points to this [42,50].

Here, we test this directly by splitting the single relatedness density into an occupation-side $o$ and an industry-side $i$ component, following the relatedness approach of Deegan et al. [50] and the sub-population projection of Koch et al. [86]. This differs from Jara-Figueroa et al. [42], who use labor flows among industries and occupations to create separate measures of industry- and occupation-specific relatedness.

We begin by marginalizing the job-level employment matrix onto each dimension, summing over the other index,

$$X_{co}^{occ} = \sum_{i} X_{c,(o,i)}\,, \qquad X_{ci}^{ind} = \sum_{o} X_{c,(o,i)}\,,$$

giving us a country-occupation matrix and a country-industry matrix. On each margin, we recompute the revealed comparative advantage and its binary specialization matrix,

$$M_{co}^{occ} = 1 \text{ if } R_{co}^{occ} \geq 1 \text{ and } 0 \text{ otherwise},$$

$$M_{ci}^{ind} = 1 \text{ if } R_{ci}^{ind} \geq 1 \text{ and } 0 \text{ otherwise},$$

together with a proximity between two occupations and between two industries,

$$\phi_{oo'}^{occ} = \frac{\sum_{c} M_{co}^{occ} M_{co'}^{occ}}{\max\left(M_{o}^{occ}, M_{o'}^{occ}\right)}, \qquad \phi_{ii'}^{ind} = \frac{\sum_{c} M_{ci}^{ind} M_{ci'}^{ind}}{\max\left(M_{i}^{ind}, M_{i'}^{ind}\right)}.$$

Projecting each proximity onto the country’s specialization profile yields an occupation-side and an industry-side relatedness density,

$$\omega_{co}^{occ} = \frac{\sum_{o'} M_{co'}^{occ} \, \phi_{oo'}^{occ}}{\sum_{o'} \phi_{oo'}^{occ}}, \qquad \omega_{ci}^{ind} = \frac{\sum_{i'} M_{ci'}^{ind} \, \phi_{ii'}^{ind}}{\sum_{i'} \phi_{ii'}^{ind}}.$$

Every job $p = (o, i)$ inherits the occupation-side density of its occupation, $\omega_{co}^{occ}$, and the industry-side density of its industry, $\omega_{ci}^{ind}$.

For the sectoral models, we split the industry-side density according to the sector of the related industries. The goods part sums the proximity-weighted specializations of the country only over goods-producing industries, and the service part sums them only over service industries. Both parts keep the full denominator of the density. For this reason, the two parts add up to the industry-side density, and each measures how much of the relatedness of a job comes from related industries of one sector.

### Entry and exit

Relatedness is a leading indicator of changes in an economy’s specializations designed to capture information about shared capabilities. To identify entries and exits, we track how specialization patterns change between years. To classify these entries and exits, we follow Hidalgo et al. [67] and Deegan et al. [50] and use a band for determining when a country changed its specialization patterns. In particular, we count a country–job pair as specialized when its revealed comparative advantage is at least 1 and as not specialized when it is at most 0.5, and pairs in between are treated as missing. An entry is a move from not specialized in one year to specialized in the next, and an exit is the reverse. For this reason, a pair counts as having moved only when it crosses the full band, and small fluctuations around the cutoff of 1 do not count.

Here, we define transitions over adjacent years because the one-year window retains the most events for estimating the occupation–industry decomposition. A longer window requires several years of stability on each side of the transition, which on a seven-year panel leaves very few non-overlapping windows. Results with longer window horizons are nevertheless shown in the Supplementary Material.

## Results

We use ILOSTAT data on the number of workers in 11 occupation groups and 88 industry divisions to estimate each country’s specialization across jobs. From these specializations, we estimate ECI (jobs) for each country, a product complexity index (PCI) for each job, and the relatedness of each country to each job. We also separate jobs in goods-producing industries (agriculture, mining, manufacturing, utilities, and construction) from jobs in service industries (see Methods).

We first relate ECI (jobs) to other complexity measures, then study its association with inclusive green growth, and finally examine related diversification in the job space.

## Job complexity’s relationship with other economic complexity dimensions

In Figure 1, we use data for 2020 to compare job complexity with other dimensions of economic complexity. Figure 1 a maps ECI (jobs) across countries, showing that it follows a similar geography to other economic complexity datasets. The highest-ranked economies are in Western Europe and North America, led by Switzerland, Israel, the United Kingdom, and France, whereas the lowest-ranked are low-income economies such as Rwanda, Tanzania, and Zambia. We compute these rankings among the 53 countries with data for 2020, which unfortunately does not include several large economies, such as Germany, China, and the Republic of Korea (see Methods). Because ECI is a relative measure, estimated within the cross-section of countries in the sample, the missing economies may distort the rankings, so we interpret them with caution. The close correspondence with income also raises the question of whether ECI (jobs) captures more than broad differences in development, which we address in the next section.

Figure 1 b compares the job specialization matrix with the trade, technology, research, and software matrices, ordering countries by diversity and activities by ubiquity. We find this matrix has the same nested structure documented for other economic complexity data [92]. In a nested matrix, diversified economies are specialized in both common and rare activities, whereas less diversified economies are specialized mainly in common ones. Since nestedness is the regularity that the complexity method exploits, finding it in the job matrix suggests that occupation–industry pairs can be used to estimate complexity in the same way as products, patents, publications, and software.

Figure 1 c compares ECI (jobs) with complexity estimates based on goods exports, patents, research publications, and software, which we denote ECI (trade), ECI (technology), ECI (research), and ECI (software). We find that ECI (jobs) is positively correlated with all four, with $R^2$ ranging from $0.47$ for research to $0.59$ for trade. This suggests that job complexity shares much of the information that products, patents, publications, and software encode about productive structures, yet some of the variation in ECI (jobs) is not explained by any single one of these measures. We illustrate the differences between job complexity and the other measures with the four countries highlighted in Figure 1. Australia (AUS) ranks 7th of the 53 countries in ECI (jobs) but low in trade complexity, a gap that has been linked to its distance from major markets and its specialization in commodity exports [36]. The United Arab Emirates (ARE) also ranks high in job complexity despite lower values in all four other measures. Slovakia (SVK) and Turkey (TUR), in contrast, are manufacturing-oriented economies whose exports are dominated by vehicles, machinery, and other manufactured goods. Both lie close to the diagonal in the trade panel, so their job complexity is in line with the complexity of their exports, although Slovakia ranks higher in jobs than in research and software, and Turkey ranks lower in jobs than in technology.

How can we explain the differences between these four countries? Because ECI (jobs) is built from occupation–industry pairs, we can separate jobs in goods-producing industries from jobs in service industries and compare their complexity (Figure 1 d and e). We find that, on average, jobs in service industries are more complex than jobs in goods-producing industries (median PCI of 0.35 versus −0.05). Differences within services are, however, as large as those between sectors. Jobs in ICT, finance and insurance, and professional and business services are among the most complex, whereas jobs in other services, such as personal services and work in households, are closer to those in agriculture and mining.

We then estimate ECI separately from goods and service jobs (Figure 1 e). The two indices are correlated ($R^2 = 0.68$) but rank our four examples differently. Australia ranks 14th of the 53 countries on goods jobs but first on service jobs, and the United Arab Emirates ranks high on both (11th and 14th). In both countries services account for most specialized jobs (63–64%, against about 40% in Slovakia and Turkey). Slovakia and Turkey rank on goods jobs (9th and 16th) close to where they rank on trade (10th and 16th), while on service jobs they rank 10th and 21st. Hence, service jobs, which trade data miss, can change how countries rank, most clearly for Australia. In Section SM1 we reproduce Figure 1 a–c for the separate goods and services indexes (Figures SM1 and SM2) and show that the goods-only index is more closely correlated with trade complexity than the services-only index.

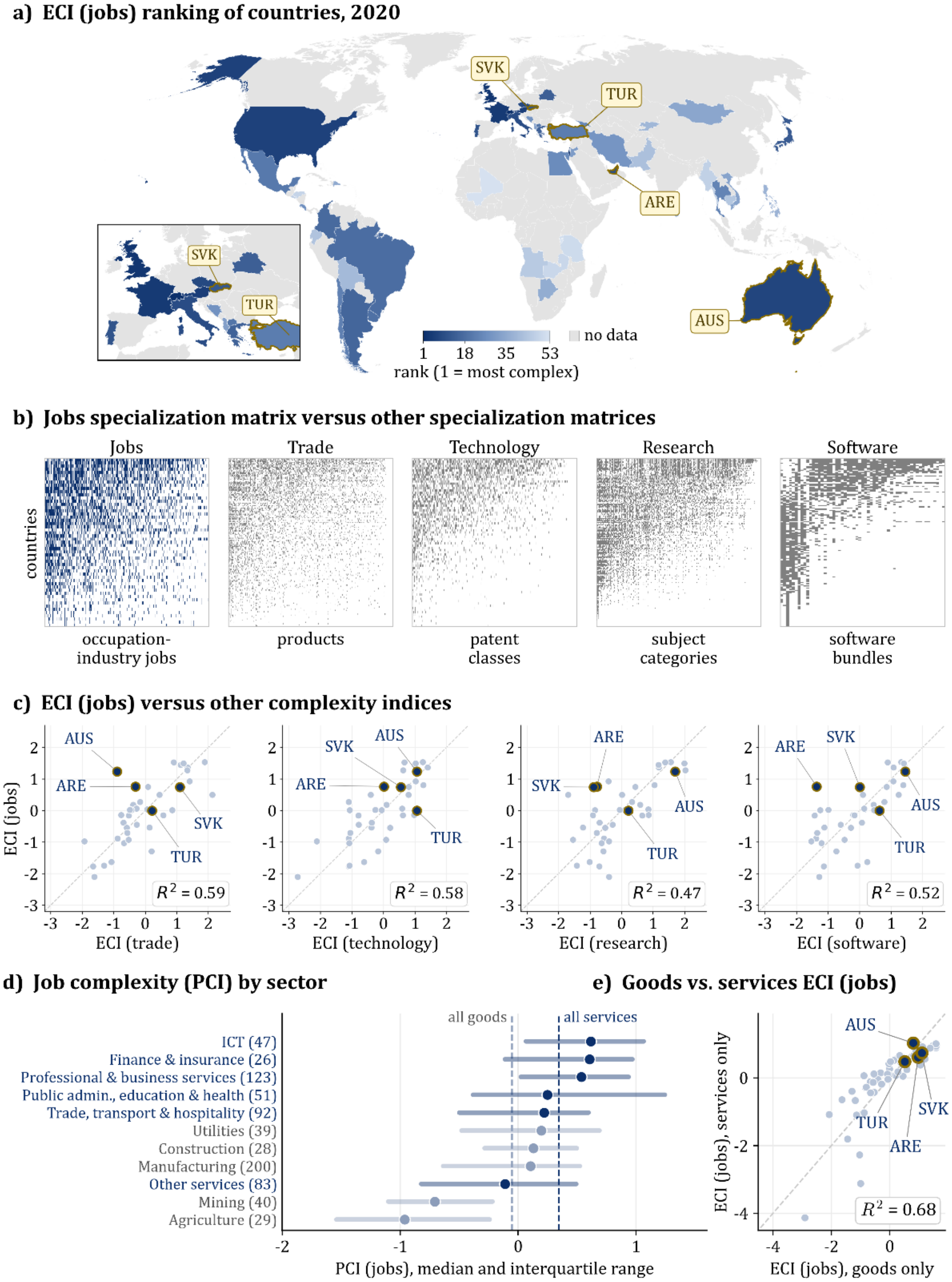

**Figure 1. Comparing the International Job Structure.** (a) World map of the ECI (jobs) ranking. (b) Specialization matrices for jobs, trade, technology, research, and software. Countries (rows) are sorted by diversity, activities (columns) by ubiquity. (c) Scatter charts for the relationships between ECI (jobs) and ECI (trade), ECI (technology), ECI (research), and ECI (software), each standardized to zero mean and unit standard deviation. (d) Median job complexity (PCI) and interquartile range of the jobs in each sector (ISIC Rev. 4 sections, with the number of jobs in parentheses), with service sectors in dark blue. Dashed lines show the medians of all goods-producing and all service jobs. (e) ECI (jobs) estimated only from the 336 jobs in goods-producing industries and only from the 422 jobs in service industries, each standardized to zero mean

and unit standard deviation. Countries above the diagonal score higher in the services-only estimate. Highlighted countries are the same as in (a) and (c).

## Job complexity and inclusive green growth

We now examine whether ECI (jobs) helps explain international variation in inclusive green growth, relating it to GDP per capita, income inequality, and emissions intensity [36]. For this, we build a country panel with three two-year periods (2017–2018, 2019–2020, and 2021–2022), average each variable within its period, and estimate regressions of the form

$$y_{ct} = \beta \, ECI_{ct}^{job} + \delta' ECI_{ct}^{other} + x_{ct}' \gamma + \mu_t + \varepsilon_{ct},$$

where $y_{ct}$ is the outcome of country $c$ in period $t$, $ECI_{ct}^{job}$ is job complexity, $ECI_{ct}^{other}$ collects the trade, technology, and research complexity indexes, $x_{ct}$ is a vector of controls, and $\mu_t$ is a period fixed effect. We first enter each complexity measure on its own and then all of them together. That is, we ask whether ECI (jobs) carries information about each outcome that the other measures lack. Because the index can also be estimated separately from goods-producing and service jobs (Figure 1 e), we also replace ECI (jobs) with its goods-only and services-only versions to ask whether each association is specific to one sector. The controls and fixed effects differ by outcome, and we describe them in each subsection.

**Job Complexity and Income.** Economies with more complex productive structures are known to sustain higher levels of income and grow faster in the long run, a relationship first observed in trade data [2,4], and later extended to patents, research output, and regional employment [6–15,17,43,54,55]. Because our panel is too short to study long run growth, we focus on income levels. We regress log GDP per capita at purchasing-power parity on ECI (jobs), controlling for log population and log natural resource rents, with period fixed effects. Table 1 shows that ECI (jobs) is positively associated with income (column 1), as are trade, technology, and research complexity when entered on their own (columns 2–4). In the full model (column 5), ECI (jobs) remains positive and significant, trade complexity loses significance, and technology and research complexity retain only small coefficients. That is, ECI (jobs) absorbs much of the income signal of the other measures. Goods-only and services-only ECI (jobs) give almost identical coefficients (columns 6 and 8) and remain significant when entered together (columns 10 and 11), suggesting that the income association is not specific to either sector.

**Table 1. Regression results for the relationship between GDP per capita and the ECI (jobs)**.

| | *Dependent variable:* Log GDP per capita | | | | | | | | | | |
|---|---|---|---|---|---|---|---|---|---|---|---|
| | (1) | (2) | (3) | (4) | (5) | (6) | (7) | (8) | (9) | (10) | (11) |
| ECI (jobs) | $0.385^{***}$ | | | | $0.293^{***}$ | | | | | | |
| | (0.025) | | | | (0.029) | | | | | | |
| ECI (jobs), goods only | | | | | | $0.372^{***}$ | $0.265^{***}$ | | | $0.251^{***}$ | $0.182^{**}$ |
| | | | | | | (0.027) | (0.042) | | | (0.052) | (0.070) |
| ECI (jobs), services only | | | | | | | | $0.367^{***}$ | $0.219^{***}$ | $0.141^{***}$ | $0.108^{**}$ |
| | | | | | | | | (0.038) | (0.035) | (0.045) | (0.046) |
| ECI (trade) | | $0.341^{***}$ | | | 0.024 | | 0.025 | | $0.061^{*}$ | | 0.021 |
| | | (0.038) | | | (0.031) | | (0.038) | | (0.035) | | (0.036) |
| ECI (technology) | | | $0.299^{***}$ | | $0.062^{**}$ | | $0.072^{*}$ | | $0.100^{***}$ | | $0.066^{**}$ |
| | | | (0.027) | | (0.028) | | (0.036) | | (0.033) | | (0.030) |
| ECI (research) | | | | $0.182^{***}$ | $0.040^{**}$ | | $0.063^{***}$ | | $0.054^{**}$ | | $0.058^{***}$ |
| | | | | (0.035) | (0.019) | | (0.021) | | (0.024) | | (0.020) |
| Log population | −0.018 | $-0.064^{***}$ | $-0.093^{***}$ | $-0.055^{**}$ | $-0.043^{***}$ | $-0.036^{**}$ | $-0.061^{***}$ | 0.000 | $-0.048^{***}$ | −0.022 | $-0.049^{***}$ |
| | (0.012) | (0.020) | (0.024) | (0.022) | (0.012) | (0.014) | (0.012) | (0.017) | (0.016) | (0.015) | (0.014) |
| Log natural resource rents | −0.012 | 0.012 | −0.025 | $-0.056^{**}$ | −0.004 | −0.006 | 0.002 | $-0.029^{*}$ | −0.006 | −0.010 | −0.002 |
| | (0.013) | (0.021) | (0.016) | (0.023) | (0.014) | (0.014) | (0.014) | (0.015) | (0.016) | (0.015) | (0.015) |
| Period fixed effects | Yes | Yes | Yes | Yes | Yes | Yes | Yes | Yes | Yes | Yes | Yes |
| Observations | 135 | 135 | 135 | 135 | 135 | 135 | 135 | 135 | 135 | 135 | 135 |
| $R^2$ | 0.874 | 0.650 | 0.733 | 0.431 | 0.897 | 0.832 | 0.878 | 0.787 | 0.864 | 0.851 | 0.889 |
| Within $R^2$ | 0.873 | 0.647 | 0.730 | 0.425 | 0.896 | 0.830 | 0.877 | 0.785 | 0.863 | 0.849 | 0.887 |

*Note:* $^{*}p<0.1$; $^{**}p<0.05$; $^{***}p<0.01$. Clustered (country) std. errors in parentheses. In columns 6–11, ECI (jobs) is estimated only from jobs in goods-producing industries or only from jobs in service industries (Section SM1).

**Table 2. Regression results for the relationship between Income inequality (Gini) and ECI (jobs)**

| | *Dependent variable:* Gini | | | | | | | | | | |
|---|---|---|---|---|---|---|---|---|---|---|---|
| | (1) | (2) | (3) | (4) | (5) | (6) | (7) | (8) | (9) | (10) | (11) |
| ECI (jobs) | $-1.000^{**}$ | | | | $-1.445^{***}$ | | | | | | |
| | (0.451) | | | | (0.379) | | | | | | |
| ECI (jobs), goods only | | | | | | $-0.924^{**}$ | $-0.894^{**}$ | | | $-0.605^{*}$ | $-0.467^{*}$ |
| | | | | | | (0.365) | (0.347) | | | (0.329) | (0.263) |
| ECI (jobs), services only | | | | | | | | $-1.218^{***}$ | $-1.457^{***}$ | $-0.872^{*}$ | $-1.234^{***}$ |
| | | | | | | | | (0.439) | (0.330) | (0.500) | (0.375) |
| ECI (trade) | | −0.368 | | | 0.168 | | 0.133 | | 0.032 | | 0.140 |
| | | (0.301) | | | (0.220) | | (0.245) | | (0.214) | | (0.212) |
| ECI (technology) | | | 0.094 | | 0.162 | | 0.138 | | 0.196 | | 0.216 |
| | | | (0.271) | | (0.195) | | (0.210) | | (0.208) | | (0.205) |
| ECI (research) | | | | $0.736^{***}$ | $0.814^{***}$ | | $0.703^{***}$ | | $0.766^{***}$ | | $0.752^{***}$ |
| | | | | (0.139) | (0.128) | | (0.135) | | (0.120) | | (0.120) |
| Log GDP per capita | $14.910^{**}$ | 7.667 | 7.383 | $22.219^{***}$ | $34.440^{***}$ | 13.292 | $27.112^{***}$ | $21.348^{**}$ | $39.392^{***}$ | $21.241^{**}$ | $39.456^{***}$ |
| | (7.251) | (7.814) | (7.372) | (6.519) | (7.659) | (8.027) | (7.538) | (8.491) | (7.777) | (8.141) | (7.694) |
| Log GDP per capita, squared | $-1.562^{*}$ | −0.890 | −0.944 | $-2.829^{***}$ | $-4.000^{***}$ | −1.401 | $-3.246^{***}$ | $-2.305^{**}$ | $-4.599^{***}$ | $-2.225^{**}$ | $-4.566^{***}$ |
| | (0.842) | (0.930) | (0.884) | (0.777) | (0.869) | (0.913) | (0.862) | (0.971) | (0.902) | (0.929) | (0.893) |
| Log population | 0.168 | 0.192 | 0.105 | 0.024 | −0.004 | $0.206^{*}$ | 0.043 | 0.121 | −0.049 | 0.173 | −0.031 |
| | (0.101) | (0.121) | (0.122) | (0.084) | (0.084) | (0.106) | (0.088) | (0.097) | (0.092) | (0.105) | (0.090) |
| Log natural resource rents | 0.079 | 0.032 | 0.104 | 0.088 | 0.092 | 0.055 | 0.073 | 0.088 | 0.085 | 0.062 | 0.085 |
| | (0.075) | (0.092) | (0.070) | (0.065) | (0.059) | (0.074) | (0.062) | (0.077) | (0.060) | (0.077) | (0.058) |
| Period fixed effects | Yes | Yes | Yes | Yes | Yes | Yes | Yes | Yes | Yes | Yes | Yes |
| Observations | 102 | 102 | 102 | 102 | 102 | 102 | 102 | 102 | 102 | 102 | 102 |
| $R^2$ | 0.253 | 0.213 | 0.191 | 0.451 | 0.565 | 0.279 | 0.521 | 0.289 | 0.585 | 0.320 | 0.600 |
| Within $R^2$ | 0.234 | 0.193 | 0.170 | 0.437 | 0.554 | 0.261 | 0.509 | 0.271 | 0.574 | 0.303 | 0.590 |

*Note:* $^{*}p<0.1$; $^{**}p<0.05$; $^{***}p<0.01$. Clustered (country) std. errors in parentheses. In columns 6–11, ECI (jobs) is estimated only from jobs in goods-producing industries or only from jobs in service industries (Section SM1).

**Table 3. Regression Results for the Relationship between Emissions intensity and the ECI (jobs)**

| | *Dependent variable:* Log emissions per unit of GDP | | | | | | | | | | |
|---|---|---|---|---|---|---|---|---|---|---|---|
| | (1) | (2) | (3) | (4) | (5) | (6) | (7) | (8) | (9) | (10) | (11) |
| ECI (jobs) | −0.023 | | | | $-0.039^{**}$ | | | | | | |
| | (0.017) | | | | (0.019) | | | | | | |
| ECI (jobs), goods only | | | | | | $-0.025^{**}$ | $-0.044^{***}$ | | | −0.028 | $-0.055^{**}$ |
| | | | | | | (0.011) | (0.011) | | | (0.022) | (0.021) |
| ECI (jobs), services only | | | | | | | | −0.014 | −0.021 | 0.004 | 0.012 |
| | | | | | | | | (0.013) | (0.015) | (0.021) | (0.019) |
| ECI (trade) | | 0.000 | | | 0.018 | | 0.026 | | 0.012 | | 0.026 |
| | | (0.046) | | | (0.045) | | (0.044) | | (0.046) | | (0.046) |
| ECI (technology) | | | 0.011 | | 0.004 | | 0.003 | | 0.007 | | 0.001 |
| | | | (0.021) | | (0.018) | | (0.019) | | (0.018) | | (0.020) |
| ECI (research) | | | | $-0.032^{*}$ | $-0.041^{**}$ | | $-0.048^{***}$ | | $-0.037^{**}$ | | $-0.049^{***}$ |
| | | | | (0.018) | (0.017) | | (0.017) | | (0.016) | | (0.017) |
| Log GDP per capita | $-0.543^{***}$ | $-0.567^{***}$ | $-0.565^{***}$ | $-0.628^{***}$ | $-0.609^{***}$ | $-0.543^{***}$ | $-0.620^{***}$ | $-0.533^{***}$ | $-0.587^{***}$ | $-0.549^{***}$ | $-0.639^{***}$ |
| | (0.146) | (0.150) | (0.149) | (0.135) | (0.134) | (0.149) | (0.138) | (0.145) | (0.133) | (0.149) | (0.140) |
| Log population | 0.190 | 0.202 | 0.211 | 0.115 | 0.087 | 0.220 | 0.128 | 0.191 | 0.100 | 0.226 | 0.140 |
| | (0.238) | (0.261) | (0.257) | (0.233) | (0.218) | (0.243) | (0.219) | (0.237) | (0.217) | (0.247) | (0.226) |
| Log natural resource rents | 0.002 | 0.001 | 0.001 | 0.001 | 0.003 | 0.002 | 0.003 | 0.002 | 0.002 | 0.002 | 0.003 |
| | (0.010) | (0.010) | (0.010) | (0.010) | (0.011) | (0.010) | (0.010) | (0.010) | (0.010) | (0.010) | (0.010) |
| Country fixed effects | Yes | Yes | Yes | Yes | Yes | Yes | Yes | Yes | Yes | Yes | Yes |
| Period fixed effects | Yes | Yes | Yes | Yes | Yes | Yes | Yes | Yes | Yes | Yes | Yes |
| Observations | 125 | 125 | 125 | 125 | 125 | 125 | 125 | 125 | 125 | 125 | 125 |
| $R^2$ | 0.992 | 0.991 | 0.992 | 0.992 | 0.992 | 0.992 | 0.993 | 0.992 | 0.992 | 0.992 | 0.993 |
| Within $R^2$ | 0.227 | 0.211 | 0.214 | 0.252 | 0.291 | 0.236 | 0.316 | 0.223 | 0.277 | 0.236 | 0.319 |

*Note:* $^{*}p<0.1$; $^{**}p<0.05$; $^{***}p<0.01$. Clustered (country) std. errors in parentheses. In columns 6–11, ECI (jobs) is estimated only from jobs in goods-producing industries or only from jobs in service industries (Section SM1).

**Job Complexity and Inequality.** Previous research shows that economies with higher economic complexity tend to have lower income inequality [18–26]. We examine whether employment data add information on this relationship beyond the measures based on trade, patents, and research.

We investigate this using the same panel, regressing the Gini coefficient on ECI (jobs), conditional on log GDP per capita and its square to capture the Kuznets relationship, with log population and log natural resource rents as additional controls and period fixed effects.

Table 2 gives the results. We find that ECI (jobs) on its own is negatively and significantly associated with inequality (column 1). Trade (column 2) and technology complexity (column 3) are not significantly associated with inequality on their own, while research complexity (column 4) enters positively and significantly. In the full model with all four measures (column 5), the coefficient of ECI (jobs) strengthens, while trade and technology remain insignificant and research retains its significant positive coefficient. ECI (jobs) is thus not absorbing a signal shared with the other measures on this outcome.

Columns 6–11 relate this result to the debate on whether service-based growth comes with more unequal labor markets. Studies of job polarization find that the expansion of services has added both high-paid professional jobs and low-paid personal service jobs [93,94]. In our data, both goods-only and services-only ECI (jobs) are negatively associated with inequality (columns 6 and 8), and the services-only coefficient remains the larger one alongside the other complexity measures and when both indices are entered together (columns 9–11). The difference between the two coefficients is, however, not statistically significant. Complex service structures are thus associated with lower inequality at least as strongly as complex goods-producing structures.

**Job Complexity and Emissions.** Economic complexity is also known to relate to environmental performance, with more sophisticated productive structures generally associated with lower emissions intensity [27–34].

We explore this using the same panel, regressing log greenhouse-gas emissions per unit of GDP on ECI (jobs), with log GDP per capita, log population, and log natural resource rents as controls and country fixed effects, our preferred specification for this outcome. Unlike the income and inequality models, here we identify the relationship from within-country variation over time, consistent with standard practice in the emissions-complexity literature [36]. We do this because the full model explains much more of the within-country variation for emissions (29.1%) than for income (9.6%) and inequality (14.7%) (Tables SM1 and SM3). We report specifications with period fixed effects alone in Table SM8.

We find that ECI (jobs) on its own is not significantly associated with emissions intensity (Table 3, column 1). Trade and technology complexity on their own are likewise not significant (columns 2–3), while research complexity on its own is negatively and significantly associated with it (column 4). In the full model (column 5), the negative association of ECI (jobs) strengthens and becomes significant, research complexity remains negative and significant, and trade and technology stay insignificant.

Columns 6–11 suggest that this within-country association is driven mainly by jobs in goods-producing industries. The goods-only index is negatively associated with emissions intensity on its own (column 6) and in the full model (column 11), whereas the services-only index is not significant in any specification (columns 8–11).

**Robustness checks.** We test our results with five alternative specifications. First, we add software complexity as a fifth complexity measure. Software data are available only from 2020, so the sample is smaller, but ECI (jobs) remains positively associated with income and negatively associated with inequality and emissions intensity in the full models (Tables SM1, SM3, and SM5). Second, we average the data over two three-year periods (2017–2019 and 2020–2022) instead of three two-year periods, and the coefficients keep the same signs (Tables SM2, SM4, and SM6). Third, we add country fixed effects, so that the estimates rely only on changes within each country over time. ECI (jobs) is then no longer significant for income and inequality, which indicates that these associations mainly reflect differences between countries, as is common over short periods [22,33,36]. The negative association with emissions intensity, in contrast, appears only within countries (Tables SM1, SM3, and SM5–SM7). Fourth, we address reverse causality, in which income, inequality, or emissions shape a country's job structure. Following Stojkoski et al. [36], we instrument a country's ECI (jobs) with the average ECI (jobs) of two countries that have similar employment structures but do not share a border with it. These countries share similar productive capabilities but are less exposed to the country's own policies and shocks. With this instrument, ECI (jobs) remains positively associated with income and, in the full model, negatively associated with inequality. For emissions intensity the estimate is inconclusive, because once country fixed effects are included the instrument is only weakly correlated with ECI (jobs) (first-stage F between 4.8 and 6.7, Tables SM14–SM16). Fifth, we add the square of ECI (jobs), a quadratic form used in other studies to capture nonlinear relationships between economic complexity and carbon emissions [31,95] and income inequality [18,96]. The squared term is not significant for income or inequality. For emissions intensity it is positive and significant with country fixed effects but not with period fixed effects alone, so we find no stable U-shaped relationship (Tables SM1, SM3, and SM5).

## Jobs and related diversification

Having characterized the macroeconomic correlates of the ECI (jobs), we now examine whether movements in countries’ labor specializations follow the principle of relatedness, that is, the regularity that economies tend to develop activities close to their existing capability base and to abandon activities far from it [41,42,64,67–71].

We test the principle by relating entries and exits to the relatedness between each job and a country’s existing specializations. An entry occurs when a country moves from not being specialized in a job (revealed comparative advantage of at most 0.5) to being specialized in it (at least 1) in the following year, and an exit is the reverse move (Methods). For this, we estimate linear probability models of the form

$$Y_{cp,t+1} = \beta_o \omega_{cot}^{occ} + \beta_i \omega_{cit}^{ind} + \beta_{oi} \omega_{cot}^{occ} \omega_{cit}^{ind} + \gamma \, M_{pt} + \mu_c + \mu_t + \varepsilon_{cpt},$$

where $Y_{cp,t+1}$ equals 1 if country $c$ enters (or exits) job $p = (o, i)$ between years $t$ and $t + 1$ and 0 otherwise, $\omega_{cot}^{occ}$ and $\omega_{cit}^{ind}$ are the occupational and industrial relatedness densities of the job, $M_{pt}$ is its ubiquity, and $\mu_c$ and $\mu_t$ are country and year fixed effects. We estimate four versions of this model. The first replaces the two densities and their interaction with the joint relatedness density of the job, $\omega_{cpt}$. The second drops the interaction, so that each density is estimated while holding the other fixed, and the third is the full equation. Finally, we estimate the second version separately for jobs in goods-producing and in service industries, splitting industrial relatedness into the part that comes from related goods industries and the part that comes from related service industries.

Table 4 reports the estimates, with entry in columns (1)–(5) and exit in columns (6)–(10). We find that labor diversification is path dependent. Countries are significantly more likely to gain comparative advantages in jobs that are related to their current specializations since we observe that the joint density enters positively and significantly (column 1), and when the two margins are considered jointly (column 2) each remains positive and statistically significant. The industrial margin, however, is more strongly associated with entry than the occupational one. The interaction between the two margins (column 3) is small and statistically insignificant.

The results for exits shown in columns (6)–(8) are analogous to those for entries. That is, countries are significantly less likely to lose comparative advantage in jobs that are related to their current specializations. Both occupational and industry relatedness remain negative and significant, and industry relatedness has a much larger coefficient. The interaction term is not significant.

Columns (4)–(5) and (9)–(10) report the sectoral models, in which the two parts of industrial relatedness add up to it. Relatedness follows the same pattern in both sectors, since occupational and industrial relatedness are positively associated with entry and negatively with exit in goods and service jobs alike, and the industrial margin exceeds the occupational one in both. Entries also tend to build on related industries of the same sector. Entry into service jobs is associated mainly with relatedness to service industries, and entry into goods jobs has a larger coefficient for relatedness to goods industries than to service industries, although the difference is not significant in this specification. For exits, the negative association is stronger for relatedness to goods industries than for relatedness to service industries, in both goods and service jobs. These patterns suggest that a related goods-producing base is associated with the persistence of existing specializations in both sectors.

**Table 4. Regression results for job entry and exit models.**

| | Entry | | | | | Exit | | | | |
|---|---|---|---|---|---|---|---|---|---|---|
| | All jobs | | | Goods | Services | All jobs | | | Goods | Services |
| | (1) | (2) | (3) | (4) | (5) | (6) | (7) | (8) | (9) | (10) |
| Relatedness density | $0.336^{***}$ | | | | | $-0.572^{***}$ | | | | |
| | (0.062) | | | | | (0.096) | | | | |
| Occupational relatedness | | $0.057^{***}$ | $0.073^{**}$ | $0.057^{***}$ | $0.064^{***}$ | | $-0.098^{***}$ | $-0.017$ | $-0.091^{***}$ | $-0.100^{***}$ |
| | | (0.012) | (0.027) | (0.013) | (0.017) | | (0.025) | (0.067) | (0.024) | (0.027) |
| Industrial relatedness | | $0.233^{***}$ | $0.249^{***}$ | | | | $-0.321^{***}$ | $-0.242^{**}$ | | |
| | | (0.034) | (0.049) | | | | (0.056) | (0.091) | | |
| Industrial, goods | | | | $0.288^{***}$ | $0.087^{*}$ | | | | $-0.585^{***}$ | $-0.566^{***}$ |
| | | | | (0.067) | (0.047) | | | | (0.102) | (0.102) |
| Industrial, services | | | | $0.214^{***}$ | $0.224^{***}$ | | | | $-0.235^{***}$ | $-0.157^{***}$ |
| | | | | (0.050) | (0.055) | | | | (0.078) | (0.054) |
| Occupational × industrial | | | $-0.049$ | | | | | $-0.154$ | | |
| | | | (0.087) | | | | | (0.137) | | |
| Ubiquity | 0.004 | $0.010^{***}$ | $0.010^{***}$ | $0.013^{***}$ | $0.010^{***}$ | $-0.044^{***}$ | $-0.040^{***}$ | $-0.040^{***}$ | $-0.037^{***}$ | $-0.043^{***}$ |
| | (0.004) | (0.003) | (0.003) | (0.004) | (0.003) | (0.004) | (0.004) | (0.004) | (0.005) | (0.005) |
| Country fixed effects | Yes | Yes | Yes | Yes | Yes | Yes | Yes | Yes | Yes | Yes |
| Year fixed effects | Yes | Yes | Yes | Yes | Yes | Yes | Yes | Yes | Yes | Yes |
| Observations | 57,551 | 57,551 | 57,551 | 25,331 | 32,220 | 34,481 | 34,481 | 34,481 | 16,353 | 18,128 |
| $R^2$ | 0.021 | 0.029 | 0.029 | 0.037 | 0.031 | 0.083 | 0.089 | 0.089 | 0.093 | 0.095 |
| Within $R^2$ | 0.008 | 0.015 | 0.015 | 0.016 | 0.011 | 0.033 | 0.040 | 0.040 | 0.037 | 0.048 |

*Note:* $^{*}p<0.1$; $^{**}p<0.05$; $^{***}p<0.01$. Clustered (country) std. errors in parentheses. We use yearly data from 2018 to 2024 and define entry and exit transitions over adjacent years. Columns (4), (5), (9), and (10) estimate the models of columns (2) and (7) separately for jobs in goods-producing and in service industries, with industrial relatedness split into the parts coming from related goods industries (ISIC Rev. 4 divisions 01–43) and related service industries (divisions 45–99), which add up to it.

To understand these results, in Figure 2 we provide a descriptive view of related diversification in the job space. Figure 2 a visualizes the job space as a network, where each node represents an occupation–industry pair and links connect jobs according to their co-specialization proximity. Nodes are colored by industry section and sized by global employment quintile. The network contains a densely connected center and several peripheral branches, resembling the structure documented in the product space [67].

We find that goods and service jobs occupy different parts of this network. The center is dominated by professional jobs in complex service industries, such as computer programming, financial services, and scientific research and development. Jobs in goods-producing industries instead extend into distinct peripheral branches, which also separate types of manufacturing, so that craft and trades workers in motor vehicle production occupy a different branch from machine operators in apparel manufacturing. Jobs also tend to cluster by sector. Indeed, more than three quarters of the closest neighbors of a service job are other service jobs, whereas the neighbors of goods jobs are more mixed, with close to a third in service industries. This clustering suggests that jobs share more capabilities with jobs of the same sector than with jobs of the other sector, which is consistent with the tendency of entries in Table 4 to build on related industries of the same sector.

In Figure 2 b, we color the same network by occupation. Managers, professionals, and technicians are prominent in the central region, while manual and elementary occupations appear more often along the peripheral branches. Both industrial and occupational composition thus help organize the job space, although the estimates in Table 4 indicate that industries are much more strongly associated with entries and exits than occupations.

Figure 2 c illustrates entry into related jobs and exit from weakly related jobs through changes in specialization between 2021 and 2022 using three country examples: Australia, Austria, and El Salvador. Blue nodes indicate existing specializations in 2021, yellow nodes identify entries, and red nodes identify exits.

The three countries illustrate both sides of related diversification. Australia and Austria enter jobs closely related to their existing specializations, with entries averaging the 88th and 97th percentiles of relatedness density among all country–job observations eligible for entry. El Salvador illustrates the exit side, since its exits average the sixth percentile of relatedness density among eligible observations, so the specializations it loses are weakly related to its existing employment structure. The examples also reflect the sectoral differences discussed above. Australia, whose job complexity rests mainly on services (Figure 1 e), makes two thirds of its entries in service jobs, whereas Austria and El Salvador enter goods and service jobs in roughly equal numbers.

These results are robust to job fixed effects, country-by-year fixed effects, and transitions measured over two or three years (Section SM3, Tables SM17–SM23). In all of them, joint relatedness remains positively associated with entry and negatively with exit, and the industrial coefficient remains larger than the occupational one. The interaction between the two margins is less stable. It is insignificant for entry throughout, but becomes positive and significant for exit once job fixed effects are included (Tables SM19–SM21), suggesting that the two margins may complement each other. The sectoral results are also robust to these checks (Tables SM39 and SM40). In both goods and service jobs, industrial relatedness remains more strongly associated with entry and exit than occupational relatedness, relatedness to goods industries remains more strongly associated with lower exit, and entry remains significantly associated with relatedness to industries of the same sector in every specification.

Our finding that industrial relatedness is more strongly associated with job entry than occupational relatedness is consistent with the regional findings of Deegan et al. [50] and the firm-level evidence of Jara-Figueroa et al. [42]. We extend this evidence to the national level. The stronger industrial association could, however, reflect the finer resolution of industries (ISIC two-digit) compared with occupations (ISCO one-digit). To test this, we draw 500 random subsets of 11 industries, matching the 11 occupation groups, and re-estimate the models in Table 4. The industrial coefficient remains larger in absolute value than the occupational one for both entry and exit, and the 95% bootstrap confidence interval of the gap excludes zero in both cases (Tables SM41–SM43). The finer industry classification might partly account for the difference. Yet, even with equal numbers of industries and occupations, the industrial association remains substantially stronger, at about twice the occupational one for entry and one and a half times for exit.

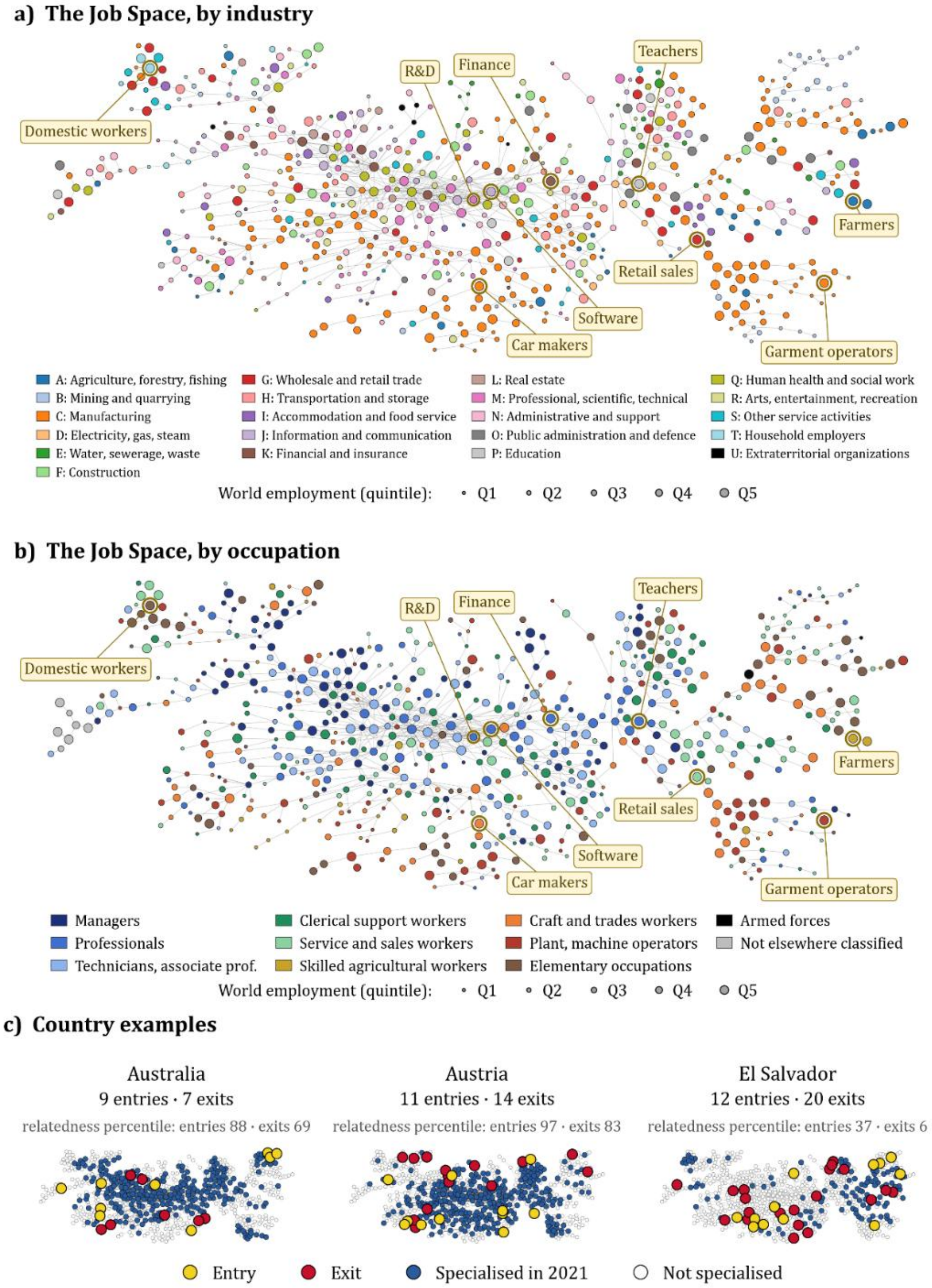

**Figure 2. The Job Space.** (a) The Job Space, with nodes representing occupation–industry pairs. The network retains a maximum-spanning-tree backbone based on mean co-specialization proximity, supplemented by the 200 highest-proximity links outside the backbone. Nodes are colored by ISIC Rev. 4 industry section and sized by quintiles of global employment in 2021. Selected jobs are labeled for illustration. (b) Same as (a), but with nodes colored by occupation. (c) Changes in specialization between 2021 and 2022 in Australia, Austria, and El Salvador, using the same network layout. Blue nodes indicate specializations in 2021 that are retained in 2022, yellow nodes indicate entries, red nodes indicate exits, and white nodes indicate jobs in which the country remains unspecialized.

# Discussion

Occupational records have enabled economic complexity to be measured as far back as the Roman Empire [85]. Yet, despite this historical reach, the lack of harmonized occupation–industry data has constrained internationally comparable analyses of contemporary employment structures. In this paper, we used a new International Labour Organization dataset [49] to investigate whether the organization of labor carries information about the structure of an economy. By defining a job as an occupation–industry pair, we were able to calculate measures of complexity and relatedness, and relate them to a country’s income, inequality, emissions, and diversification patterns. This extended research on regional employment and diversification [41,50,51,57,58,68,72,82,83,88,89] to an internationally comparable setting and brought the organization of employment into the multidimensional economic complexity framework [36,45], offering a route for incorporating services that complements estimates based on services trade [15,78–81,97].

We found that service jobs are, on average, more complex than goods jobs, and that ECI (jobs) correlates with established complexity measures while yielding distinct country rankings. In addition, higher job complexity is associated with higher income and lower inequality, whereas its relationship with emissions intensity depends on the model specification. We also found that countries are more likely to enter and retain jobs related to their existing specializations. Both occupational and industrial relatedness explain these transitions, with industrial relatedness showing the stronger association. In both goods and service jobs, entry is associated with relatedness to industries of the same sector, while relatedness to goods-producing industries is more strongly associated with retaining existing specializations.

These findings support the broader use of employment data to study national productive capabilities. Until recently, the scarcity of harmonized occupation–industry data limited this approach largely to regional settings. The new ILO dataset makes international comparisons possible while giving complexity a tangible interpretation in terms of the work people perform and the industries they sustain. This is particularly relevant for economies whose expertise is poorly reflected in exports, patents, research publications, and even software. By making capabilities in domestic services and other locally oriented activities visible, employment data could allow these economies to apply strategic diversification frameworks to a broader part of their productive structure [73,98]. Our sectoral results suggest that such opportunities lie mostly within the same sector, since entry into goods and service jobs is associated with relatedness to industries of the same sector, while a related goods-producing base is associated with retaining existing specializations in services as well. These frameworks could then help identify opportunities for upgrading based on existing employment specializations, connecting industrial priorities to the occupations and expertise needed to pursue them.

Yet, our findings are not without limitations.

First, our dataset covers only 50-60 countries over a short period, limiting both geographic generalizability and the analysis of long-term change. These exclude several large economies, such as Germany, Canada, and China. As the data expands in the future, longer employment panels would allow us to examine whether changes in labor complexity also precede changes in long-run economic outcomes.

Second, in our analysis occupations were classified more broadly than industries. This could potentially weaken the measured occupational relatedness and partly explain the stronger industrial coefficients. Even though our various robustness checks with artificially matching the industry size further suggested this is a robust result, they still do not fully resolve the difference in granularity. More detailed occupational classifications would help establish whether the industrial association remains stronger when the two dimensions are observed at comparable resolutions.

Third, our estimates do not establish causal effects. We reduce this limitation in the inclusive green growth regressions by using an instrumental variable. However, the instrument relies on the complexity of economies with similar employment structures, which may also share shocks or other determinants of these outcomes. For related diversification, the results persist under more restrictive fixed effects and alternative transition horizons, but these checks cannot distinguish knowledge transfer from other explanations for specialization. The findings therefore support the economic relevance of employment structure while leaving its causal role and underlying mechanisms open.

A final limitation concerns the interpretation of employment patterns as indicators of productive capabilities. Demand from high-income consumers can sustain local service employment [93,94]. Hence, employment patterns may reflect consumption demand as well as productive capabilities. Although this does not imply that demand-driven activities are necessarily shallow-rooted, their presence alone may provide limited information about the capabilities available to support further diversification. This, in fact, reinforces the value of assessing job complexity alongside other dimensions of economic complexity and presenting it as part of the multidimensional complexity framework.

Despite these limitations, our results establish internationally comparable employment structures as a useful basis for measuring and examining national economic development.

## Data and code availability

Employment data by occupation and industry are available from ILOSTAT (https://ilostat.ilo.org) and Eurostat (table lfsa_eisn2). Data on GDP, emissions, population, and natural resource rents are available from the World Bank’s World Development Indicators, and data on income inequality from the All the Ginis dataset. The complexity estimates based on trade, patents, research, and software come from the studies cited in the Methods. The processed data behind all figures and tables and the code that reproduces them are available at https://doi.org/10.7910/DVN/TLAKY3.

## Acknowledgements

We acknowledge funding by the European Union LearnData, GA no. 101086712 a.k.a. 101086712-LearnDataHORIZON-WIDERA-2022-TALENTS-01 (https://cordis.europa.eu/project/id/101086712), IAST funding from the French National Research Agency (ANR) under grant ANR-17-EURE-0010 (Investissements d’Avenir program), and the European Lighthouse of AI for Sustainability grant number 101120237-HORIZON-CL4-2022-HUMAN-02.

## References

[1] P.-A. Balland, T. Broekel, D. Diodato, E. Giuliani, R. Hausmann, N. O’Clery, D. Rigby, The new paradigm of economic complexity, Research Policy 51 (2022) 104450.

[2] R. Hausmann, C.A. Hidalgo, S. Bustos, M. Coscia, A. Simoes, The atlas of economic complexity: Mapping paths to prosperity, Mit Press, 2014.

[3] C.A. Hidalgo, Economic complexity theory and applications, Nature Reviews Physics 3 (2021) 92–113.

[4] C.A. Hidalgo, R. Hausmann, The building blocks of economic complexity, Proceedings of the National Academy of Sciences 106 (2009) 10570–10575.

[5] C.A. Hidalgo, V. Stojkoski, The Theory of Economic Complexity, (2025). https://arxiv.org/abs/2506.18829.

[6] S. Bustos, M.A. Yıldırım, Production Ability and Economic Growth, Research Policy 51 (2022) 104153.

[7] J.C. Chávez, M.T. Mosqueda, M. Gómez-Zaldívar, Economic complexity and regional growth performance: Evidence from the Mexican Economy, Review of Regional Studies 47 (2017) 201–219.

[8] G. Domini, Patterns of specialization and economic complexity through the lens of universal exhibitions, 1855-1900, Explorations in Economic History 83 (2022) 101421.

[9] L. Hoeriyah, N. Nuryartono, S.H. Pasaribu, Economic Complexity and Sustainable Growth in Developing Countries, Economics Development Analysis Journal 11 (2022) 23–33.

[10] P. Koch, Economic Complexity and Growth: Can value-added exports better explain the link?, Economics Letters 198 (2021) 109682.

[11] Z. Mao, Q. An, Economic Complexity Index and Economic Development Level Under Globalization: An Empirical Study, Journal of Korea Trade 25 (2021) 41–55.

[12] G. Ourens, Can the Method of Reflections help predict future growth?, (2012). https://ideas.repec.org/p/ude/wpaper/1712.html.

[13] S. Poncet, F.S. de Waldemar, Economic complexity and growth, Revue Economique 64 (2013) 495–503.

[14] J. Romero, E. Freitas, F. Silveira, G. Britto, F. Cimini, G. Jayme, Economic Complexity and Regional Economic Development: Evidence from Brazil, EAEPE, Online Proceedings (2021) 1–22.

[15] V. Stojkoski, Z. Utkovski, L. Kocarev, The impact of services on economic complexity: Service sophistication as route for economic growth, PloS One 11 (2016) e0161633.

[16] V. Stojkoski, L. Kocarev, The relationship between growth and economic complexity: evidence from Southeastern and Central Europe, (2017). https://mpra.ub.uni-muenchen.de/77837/.

[17] F.O. Teixeira, F.J. Missio, R. Dathein, Economic Complexity, Structural Transformation and Economic Growth in a Regional Context: Evidence for Brazil, PSL Quarterly Review 75 (2022) 63–79.

[18] M. Bandeira Morais, J. Swart, J.A. Jordaan, Economic Complexity and Inequality: Does Productive Structure Affect Regional Wage Differentials in Brazil?, USE Working Paper Series (2018).

[19] R. Barza, C. Jara-Figueroa, C.A. Hidalgo, M. Viarengo, Knowledge intensity and gender wage gaps: evidence from linked employer-employee data, (2020). https://papers.ssrn.com/sol3/papers.cfm?abstract_id=3689464 (accessed August 2, 2024).

[20] M. Ben Saâd, G. Assoumou-Ella, Economic complexity and gender inequality in education: An empirical study, Economics Bulletin 39 (2019) 321–334.

[21] F. Fawaz, M. Rahnama-Moghadamm, Spatial Dependence of Global Income Inequality: The Role of Economic Complexity, The International Trade Journal 33 (2019) 542–54.

[22] D. Hartmann, M.R. Guevara, C. Jara-Figueroa, M. Aristarán, C.A. Hidalgo, Linking economic complexity, institutions, and income inequality, World Development 93 (2017) 75–93.

[23] E. Le Caous, F. Huarng, Economic Complexity and the Mediating Effects of Income Inequality: Reaching Sustainable Development in Developing Countries, Sustainability 12 (2020) 2089. https://doi.org/10.3390/su12052089.

[24] C.-C. Lee, E.-Z. Wang, Economic Complexity and Income Inequality: Does Country Risk Matter?, Social Indicators Research 154 (2021) 35–60.

[25] A. Sbardella, E. Pugliese, L. Pietronero, Economic development and wage inequality: a complex system analysis, PLoS ONE 12 (2017) e0182774. https://doi.org/10.1371/journal.pone.0182774.

[26] S. Zhu, C. Yu, C. He, Export structures, income inequality and urban-rural divide in China, Applied Geography 115 (2020) 102150.

[27] D. Balsalobre-Lorente, C.C. dos S. Parente, N.C. Leitão, J.M. Cantos-Cantos, The Influence of Economic Complexity Processes and Renewable Energy on CO2 Emissions of BRICS. What about Industry 4.0?, Resources Policy 82 (2023) 103547.

[28] G. Dordmond, H.C. de Oliveira, I.R. Silva, J. Swart, The Complexity of Green Job Creation: An Analysis of Green Job Development in Brazil, Environment, Development and Sustainability (2020) 1–24.

[29] A. Lapatinas, A. Garas, E. Boleti, A. Kyriakou, Economic Complexity and Environmental Performance: Evidence from a World Sample, {MPRA} {Paper}. https://mpra.ub.uni-muenchen.de/92833/, 2019. https://mpra.ub.uni-muenchen.de/92833/.

[30] P. Mealy, A. Teytelboym, Economic complexity and the green economy, Research Policy 51 (2022) 103948. https://doi.org/10.1016/j.respol.2020.103948.

[31] O. Neagu, The Link Between Economic Complexity and Carbon Emissions in the European Union Countries: A Model Based on the Environmental Kuznets Curve (EKC) Approach, Sustainability 11 (2019) 4753.

[32] O. Neagu, M.C. Teodoru, The relationship between economic complexity, energy consumption structure and greenhouse gas emission: Heterogeneous panel evidence from the EU countries, Sustainability 11 (2019) 497. https://www.mdpi.com/2071-1050/11/2/497 (accessed July 17, 2025).

[33] J.P. Romero, C. Gramkow, Economic complexity and greenhouse gas emissions, World Development 139 (2021) 105317.

[34] F. Silveira, J.P. Romero, A. Queiroz, E. Freitas, A. Stein, Economic Complexity and Deforestation in the Brazilian Amazon, World Development 185 (2025) 106804.

[35] G. Salinas, Proximity and Horizontal Policies: The Backbone of Export Diversification and Complexity, (2021). https://ideas.repec.org/p/imf/imfwpa/2021-064.html.

[36] V. Stojkoski, P. Koch, C.A. Hidalgo, Multidimensional Economic Complexity and Inclusive Green Growth, Communications Earth & Environment 4 (2023) 130.

[37] P.-A. Balland, D. Rigby, The geography of complex knowledge, Economic Geography 93 (2017) 1–23.

[38] D.F. Kogler, D.L. Rigby, I. Tucker, Mapping knowledge space and technological relatedness in US cities, European Planning Studies 21 (2013) 1374–1391.

[39] M. Chinazzi, B. Gonçalves, Q. Zhang, A. Vespignani, Mapping the physics research space: a machine learning approach, EPJ Data Science 8 (2019) 33.

[40] M.R. Guevara, D. Hartmann, M. Aristarán, M. Mendoza, C.A. Hidalgo, The research space: using career paths to predict the evolution of the research output of individuals, institutions, and nations, Scientometrics 109 (2016) 1695–1709.

[41] F. Neffke, M. Henning, R. Boschma, How do regions diversify over time? Industry relatedness and the development of new growth paths in regions, Economic Geography 87 (2011) 237–265.

[42] C. Jara-Figueroa, B. Jun, E.L. Glaeser, C.A. Hidalgo, The role of industry-specific, occupation-specific, and location-specific knowledge in the growth and survival of new

firms, Proc. Natl. Acad. Sci. U.S.A. 115 (2018) 12646–12653. https://doi.org/10.1073/pnas.1800475115.

[43] B.-H.F. Cardoso, E.Y. da S. Catela, G. Viegas, F.L. Pinheiro, D. Hartmann, Did industrial and export complexity drive regional economic growth in Brazil?, PLoS ONE 19 (2024) e0313945. https://doi.org/10.1371/journal.pone.0313945.

[44] I. Ivanova, Ø. Strand, D. Kushnir, L. Leydesdorff, Economic and technological complexity: A model study of indicators of knowledge-based innovation systems, Technological Forecasting and Social Change 120 (2017) 77–89.

[45] S. Juhász, J. Wachs, J. Kaminski, C.A. Hidalgo, The Software Complexity of Nations, Research Policy 55 (2026) 105422.

[46] T.J. Lybbert, M. Xu, Innovation-adjusted economic complexity and growth: Do patent flows reveal enhanced economic capabilities?, Review of Development Economics 26 (2022) 442–483.

[47] X. Ding, M. Hadzi-Vaskov, Composition of Trade in Latin America and the Caribbean, International Monetary Fund, 2017.

[48] World Meteorological Organization, World Trade Organization, Supporting the renewable electricity transition through trade: Unlocking re-globalization opportunities via interconnection, World Meteorological Organization and World Trade Organization, 2024. https://www.wto.org/english/res_e/publications_e/electransition1124_e.htm.

[49] International Labour Organization, Understanding Labour Statistics: A Quick Guide on Sources and Uses of Labour Market Statistics, International Labour Office, Geneva, 2017.

[50] J. Deegan, T. Broekel, S. Haus-Reve, R.D. Fitjar, How Regions Diversify into New Jobs: From Related Industries or Related Occupations?, Regional Studies 58 (2024) 1965–80.

[51] M. Tessarin, D. Li, S.G. Petralia, R. Boschma, The Future Geography of Industries and Occupations, Papers in Evolutionary Economic Geography (2023).

[52] B.S.L. Fritz, R.A. Manduca, The economic complexity of US metropolitan areas, Regional Studies 55 (2021) 1299–1310. https://doi.org/10.1080/00343404.2021.1884215.

[53] J. Gao, T. Zhou, Quantifying China’s regional economic complexity, Physica A: Statistical Mechanics and Its Applications 492 (2018) 1591–1603. https://doi.org/10.1016/j.physa.2017.11.084.

[54] Y. Li, D. Rigby, Relatedness, Complexity, and Economic Growth in Chinese Cities, International Regional Science Review (2022) 01600176221082308.

[55] S. Pérez-Balsalobre, C. Llano-Verduras, J. Díaz-Lanchas, Measuring subnational economic complexity: an application with Spanish data, (2019). https://ideas.repec.org/p/ipt/termod/201905.html.

[56] E. Hernández-Rodríguez, R. Boschma, A. Morrison, X. Ye, The role of complementary interregional linkages for functional upgrading and downgrading of global value chains in EU regions, Industry and Innovation 32 (2025) 1002–1036. https://doi.org/10.1080/13662716.2025.2480624.

[57] A. Alabdulkareem, M.R. Frank, L. Sun, B. AlShebli, C. Hidalgo, I. Rahwan, Unpacking the Polarization of Workplace Skills, Science Advances 4 (2018) eaao6030. https://doi.org/10.1126/sciadv.aao6030.

[58] S. Aufiero, G. De Marzo, A. Sbardella, A. Zaccaria, Mapping job fitness and skill coherence into wages: an economic complexity analysis, Scientific Reports 14 (2024) 11752. https://www.nature.com/articles/s41598-024-61448-x (accessed October 13, 2026).

[59] D.H. Autor, F. Levy, R.J. Murnane, The skill content of recent technological change: An empirical exploration, The Quarterly Journal of Economics 118 (2003) 1279–1333. https://doi.org/10.1162/003355303322552801.

[60] D. Acemoglu, D. Autor, Skills, tasks and technologies: Implications for employment and earnings, in: Handbook of Labor Economics, Elsevier, 2011: pp. 1043–1171. https://doi.org/10.1016/S0169-7218(11)02410-5.

[61] D.H. Autor, The “task approach” to labor markets: an overview, Journal for Labour Market Research 46 (2013) 185–199. https://doi.org/10.1007/s12651-013-0128-z.

[62] D.J. Deming, The growing importance of social skills in the labor market, The Quarterly Journal of Economics 132 (2017) 1593–1640. https://doi.org/10.1093/qje/qjx022.

[63] C.B. Frey, M.A. Osborne, The future of employment: How susceptible are jobs to computerisation?, Technological Forecasting and Social Change 114 (2017) 254–280. https://doi.org/10.1016/j.techfore.2016.08.019.

[64] Hidalgo, P.-A. Balland, R. Boschma, M. Delgado, M. Feldman, K. Frenken, E. Glaeser, C. He, D.F. Kogler, A. Morrison, F. Neffke, D. Rigby, S. Stern, S. Zheng, S. Zhu, The Principle of Relatedness, in: A.J. Morales, C. Gershenson, D. Braha, A.A. Minai, Y. Bar-Yam (Eds.), Unifying Themes in Complex Systems IX, Springer International Publishing, 2018: pp. 451–457.

[65] R. Hausmann, C.A. Hidalgo, The network structure of economic output, Journal of Economic Growth 16 (2011) 309–342.

[66] P. Mealy, J.D. Farmer, A. Teytelboym, Interpreting economic complexity, Science Advances 5 (2019) eaau1705.

[67] C.A. Hidalgo, B. Klinger, A.-L. Barabási, R. Hausmann, The product space conditions the development of nations, Science 317 (2007) 482–487.

[68] F. Neffke, M. Henning, Skill relatedness and firm diversification, Strategic Management Journal 34 (2013) 297–316. https://doi.org/10.1002/smj.2014.

[69] R. Boschma, A. Minondo, M. Navarro, The Emergence of New Industries at the Regional Level in Spain: A Proximity Approach Based on Product Relatedness, Economic Geography 89 (2013) 29–51. https://doi.org/10.1111/j.1944-8287.2012.01170.x.

[70] P.-A. Balland, R. Boschma, J. Crespo, D.L. Rigby, Smart specialization policy in the European Union: relatedness, knowledge complexity and regional diversification, Regional Studies 53 (2019) 1252–1268.

[71] B. Jun, A. Alshamsi, J. Gao, C.A. Hidalgo, Bilateral relatedness: knowledge diffusion and the evolution of bilateral trade, Journal of Evolutionary Economics 30 (2020) 247–277.

[72] T. Farinha, P.-A. Balland, A. Morrison, R. Boschma, What drives the geography of jobs in the US? Unpacking relatedness, Industry and Innovation 26 (2019) 988–1022. https://doi.org/10.1080/13662716.2019.1591940.

[73] C.A. Hidalgo, The policy implications of economic complexity, Research Policy 52 (2023) 104863.

[74] R.C. Feenstra, R.E. Lipsey, H. Deng, A.C. Ma, H. Mo, World Trade Flows: 1962-2000, National Bureau of Economic Research, 2005. https://doi.org/10.3386/w11040.

[75] V. Stojkoski, P. Koch, E. Coll, C.A. Hidalgo, Estimating digital product trade through corporate revenue data, Nature Communications 15 (2024) 5262.

[76] World Bank, World Development Indicators, (2026). https://doi.org/10.57966/6rwy-0b07.

[77] R. Hausmann, J. Hwang, D. Rodrik, What you export matters, Journal of Economic Growth 12 (2007) 1–25. https://doi.org/10.1007/s10887-006-9009-4.

[78] S. Mishra, S. Lundstrom, R. Anand, Sophistication in Service Exports and Economic Growth, World Bank, 2011. https://doi.org/10.1596/10098.

[79] R. Anand, S. Mishra, N. Spatafora, Structural Transformation and the Sophistication of Production, International Monetary Fund, 2012. https://doi.org/10.5089/9781463937775.001.

[80] S. Mishra, I. Tewari, S. Toosi, Economic complexity and the globalization of services, Structural Change and Economic Dynamics 53 (2020) 267–280.

[81] A. Zaccaria, S. Mishra, M.Z. Cader, L. Pietronero, Integrating Services in the Economic Fitness Approach, (2018). https://doi.org/10.1596/1813-9450-8485.

[82] R.D. Fitjar, B. Timmermans, Regional Skill Relatedness: Towards a New Measure of Regional Related Diversification, European Planning Studies 25 (2017) 516–38.

[83] R. Muneepeerakul, J. Lobo, S.T. Shutters, A. Goméz-Liévano, M.R. Qubbaj, Urban Economies and Occupation Space: Can They Get ‘There’ from ‘Here’?, PloS One 8 (2013) e73676.

[84] G. Duranton, D. Puga, From sectoral to functional urban specialisation, Journal of Urban Economics 57 (2005) 343–370. https://doi.org/10.1016/j.jue.2004.12.002.

[85] M. Mazzamurro, P. Heřmánková, M. Coscia, T. Brughmans, The economic complexity of the Roman Empire as inferred from Latin inscriptions, Npj Complexity (2026). https://www.nature.com/articles/s44260-026-00100-3 (accessed October 13, 2026).

[86] P. Koch, V. Stojkoski, C.A. Hidalgo, The role of immigrants, emigrants and locals in the historical formation of European knowledge agglomerations, Regional Studies 58 (2024) 1659–1673. https://doi.org/10.1080/00343404.2023.2275571.

[87] P. Koch, V. Stojkoski, C.A. Hidalgo, Augmenting the availability of historical GDP per capita estimates through machine learning, Proceedings of the National Academy of Sciences 121 (2024) e2402060121. https://doi.org/10.1073/pnas.2402060121.

[88] D. Büyükyazıcı, L. Mazzoni, M. Riccaboni, F. Serti, Workplace Skills as Regional Capabilities: Relatedness, Complexity and Industrial Diversification of Regions, Regional Studies 58 (2024) 469–89.

[89] A. Russo, P. Scaramozzino, A. Zaccaria, A Job-Based Assessment of Economic Complexity: From Revealed to Hidden, Journal of Social Physics 1 (2026) 4.

[90] M.P. Timmer, S. Miroudot, G.J. de Vries, Functional specialisation in trade, Journal of Economic Geography 19 (2019) 1–30. https://doi.org/10.1093/jeg/lby056.

[91] B. Milanovic, All the Ginis (ATG) Dataset, version August 2026, Stone Center on Socio-Economic Inequality (2026). https://stonecenter.gc.cuny.edu/research/all-the-ginis-atg-dataset.

[92] S. Bustos, C. Gomez, R. Hausmann, C.A. Hidalgo, The dynamics of nestedness predicts the evolution of industrial ecosystems, PLoS ONE 7 (2012) e49393. https://doi.org/10.1371/journal.pone.0049393.

[93] A. Manning, We Can Work It Out: The Impact of Technological Change on the Demand for Low-Skill Workers, Scottish Journal of Political Economy 51 (2004) 581–608. https://doi.org/10.1111/j.0036-9292.2004.00322.x.

[94] F. Mazzolari, G. Ragusa, Spillovers from High-Skill Consumption to Low-Skill Labor Markets, The Review of Economics and Statistics 95 (2013) 74–86. https://doi.org/10.1162/REST_a_00234.

[95] F. Bucher, L. Scheu, B. Schröpf, Economic complexity and environmental pollution: evidence from the former socialist transition countries, Empirica 50 (2023) 807–847. https://doi.org/10.1007/s10663-023-09575-y.

[96] M.H. Pham, H.D.H. Truong, D.P. Hoang, Economic Complexity, Shadow Economy, and Income Inequality: Fresh Evidence from Panel Data, International Economic Journal 38 (2024) 270–292. https://doi.org/10.1080/10168737.2024.2311704.

[97] S.K. Gnangnon, Effect of economic complexity on services export diversification: do foreign direct investment inflows matter?, International Journal of Development Issues 21 (2022) 413–437. https://doi.org/10.1108/IJDI-01-2022-0023.

[98] V. Stojkoski, C.A. Hidalgo, Optimizing economic complexity, Research Policy 55 (2026) 105454.

# Estimating the Economic Complexity of Services through the Organization of Work

# Supplementary Material

Viktor Stojkoski[1,2,*], Petar Jolakoski[3], and César A. Hidalgo[1,4,5]

[1]Center for Collective Learning, CIAS, Corvinus University of Budapest, Budapest, Hungary
[2]Faculty of Economics–Skopje, Ss. Cyril and Methodius University in Skopje, Skopje, North Macedonia
[3]Faculty of Computer Science and Engineering, Ss. Cyril and Methodius University in Skopje, Skopje, North Macedonia
[4]Center for Collective Learning, IAST, Toulouse School of Economics, Université de Toulouse Capitole, Toulouse, France
[5]Alliance Manchester Business School, University of Manchester, Manchester, United Kingdom
[*]Corresponding author: vstojkoski@eccf.ukim.edu.mk

## Contents

# SM1. ECI (jobs) for goods and service jobs

We estimate ECI (jobs) separately for jobs in goods-producing industries (ISIC Rev. 4 divisions 01–43, 336 jobs in 2020) and for jobs in service industries (divisions 45–99, 422 jobs). Both indices use the specialization matrix of the full job space and the same eigenvector method as ECI (jobs), and are oriented so that more diversified countries score higher.

Figures SM1 and SM2 reproduce panels a–c of Figure 1 for the two indices. Among the 49 countries with trade data for 2020, the goods-only index is more closely correlated with trade complexity than the services-only index ($r = 0.82$ versus 0.63). ECI (jobs) is closely correlated with both the goods-only ($r = 0.97$) and the services-only index ($r = 0.93$).

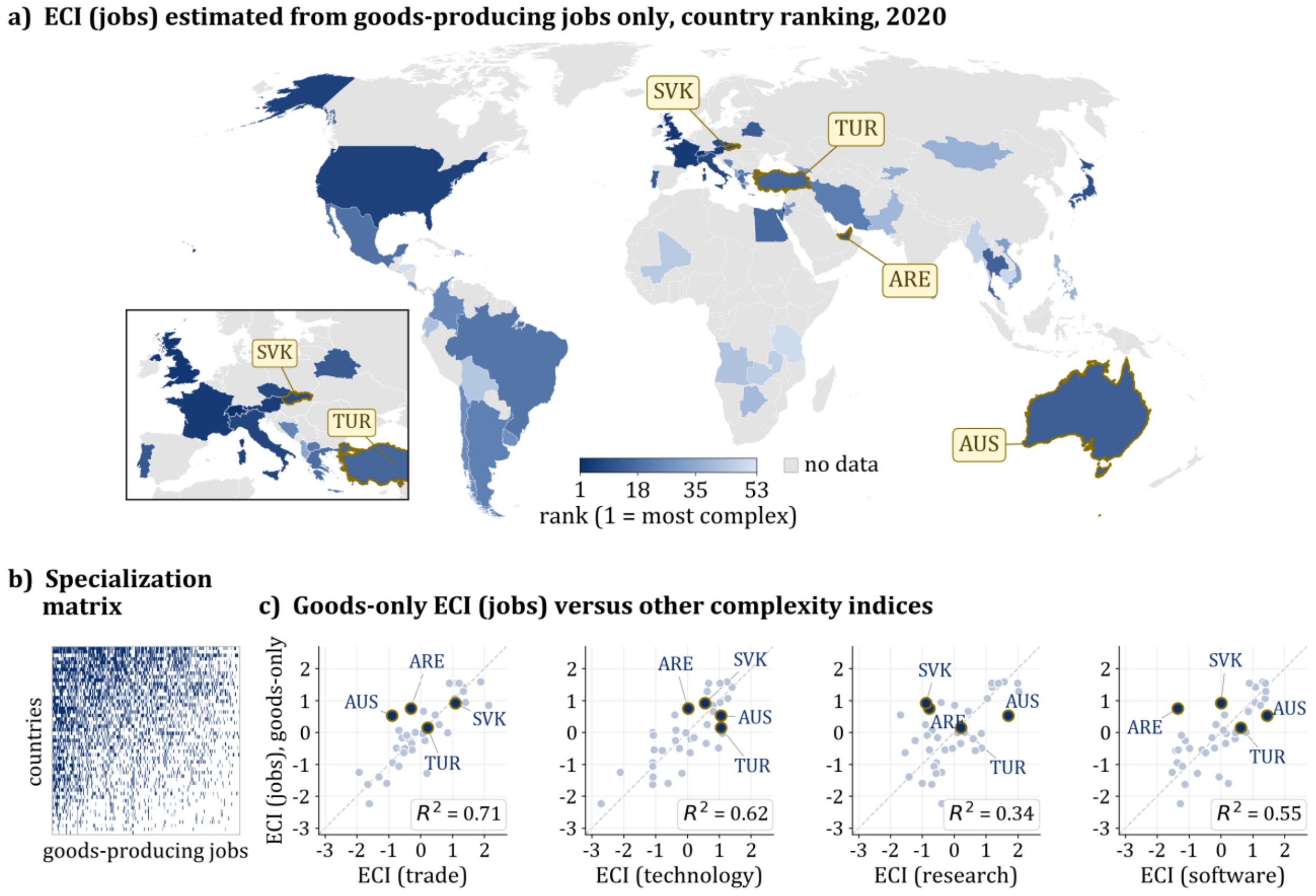

**Figure SM1. Goods-only ECI (jobs), 2020 (compare Figure 1 a–c).** (a) Country ranking of ECI (jobs) estimated only from the 336 jobs in goods-producing industries. (b) Specialization matrix for goods-producing jobs (RCA $\geq 1$ computed from the full country–job matrix), with countries (rows) sorted by diversity and jobs (columns) by ubiquity. (c) Goods-only ECI (jobs) against ECI (trade), ECI (technology), ECI (research), and ECI (software) for the 39 countries with all five measures, each standardized to zero mean and unit standard deviation. Highlighted countries as in Figure 1.

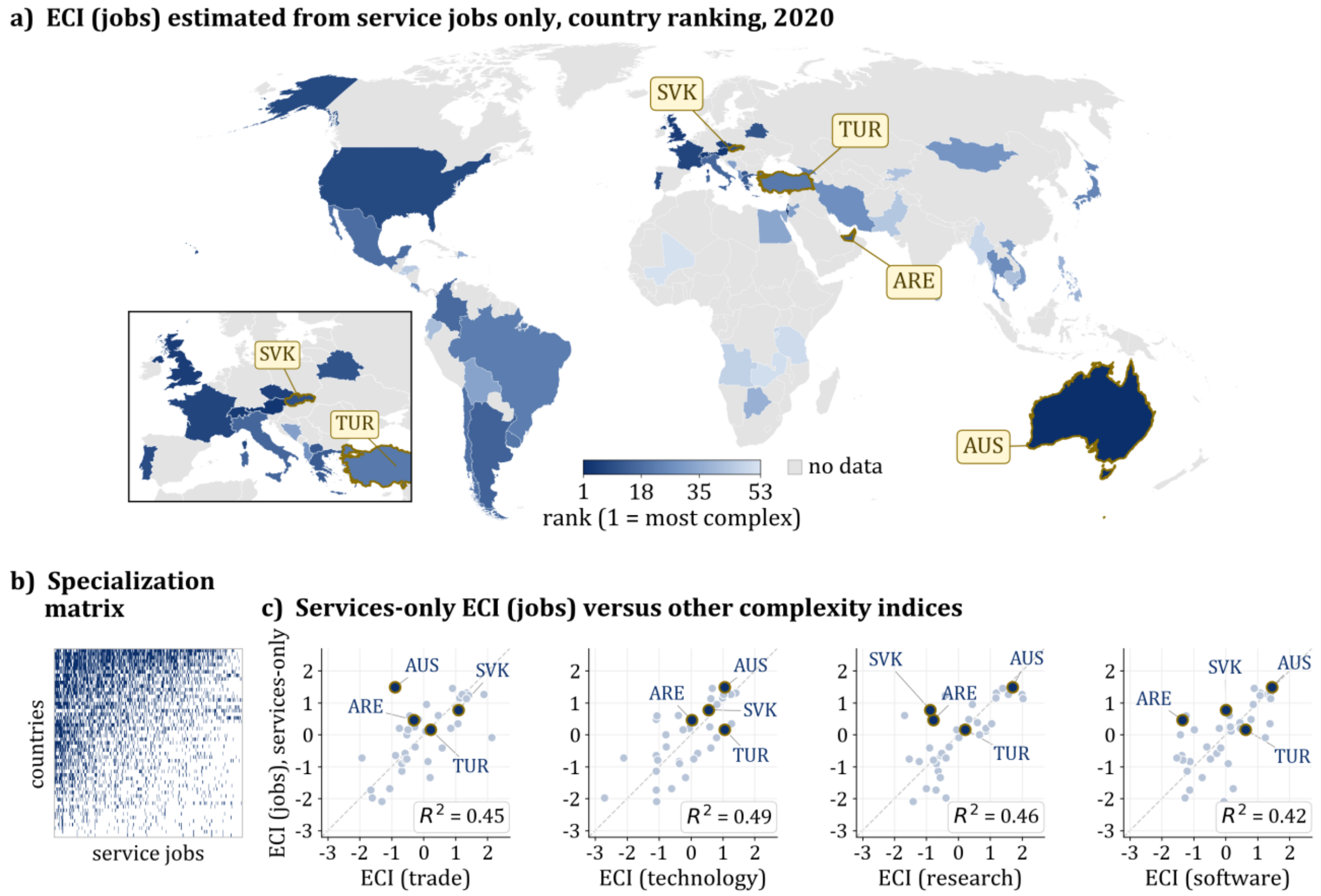

**Figure SM2. Services-only ECI (jobs), 2020 (compare Figure 1 a–c).** (a) Country ranking of ECI (jobs) estimated only from the 422 jobs in service industries. (b) Specialization matrix for service jobs (RCA $\geq 1$ computed from the full country–job matrix), with countries (rows) sorted by diversity and jobs (columns) by ubiquity. (c) Services-only ECI (jobs) against ECI (trade), ECI (technology), ECI (research), and ECI (software) for the 39 countries with all five measures, each standardized to zero mean and unit standard deviation. Highlighted countries as in Figure 1.

# SM2. Inclusive green growth

In the main text, the models for income and inequality use period fixed effects (Tables 1 and 2) and the models for emissions intensity use country and period fixed effects (Table 3). Here, we add software complexity, change the fixed effects, and add the square of ECI (jobs). We also average the annual data over two nonoverlapping three-year periods (2017–2019 and 2020–2022), using the annual observations available in each period.

The goods-only and services-only indices in Tables 1–3 are averaged within periods and standardized over the estimation panel. They are closely correlated ($r = 0.87$), so the models that include both are imprecise.

## SM2.1. Income (GDP per capita)

Table SM1 extends the full model of Table 1 (column 5). Column 1 adds software complexity for the 92 observations with software data. ECI (jobs) remains positive and significant (0.277), while software complexity is not significant. Column 2 adds country fixed effects, under which the ECI (jobs) coefficient is close to zero (0.008) and no longer significant. This suggests that the association with income is primarily driven by differences between countries. Column 3 adds the square of ECI (jobs), which is not significant.

Table SM2 estimates the models over two three-year periods, with 99 country-period observations from 56 countries. The ECI (jobs) coefficient is essentially unchanged, both on its own (0.392) and in the full model (0.302).

**Table SM1. Income (GDP): extensions to the full model — software complexity (column 1), country and period fixed effects (column 2), and quadratic jobs complexity under period fixed effects (column 3).**

| | *Dependent variable:* log GDP pc | | |
|---|---|---|---|
| | (1) | (2) | (3) |
| ECI (jobs) | $0.277^{***}$ | 0.008 | $0.316^{***}$ |
| | (0.036) | (0.015) | (0.045) |
| ECI (jobs) squared | | | 0.024 |
| | | | (0.024) |
| ECI (trade) | 0.026 | 0.012 | 0.011 |
| | (0.030) | (0.047) | (0.034) |
| ECI (technology) | $0.051^{*}$ | −0.007 | $0.057^{**}$ |
| | (0.029) | (0.025) | (0.028) |
| ECI (research) | 0.027 | −0.023 | 0.025 |
| | (0.020) | (0.015) | (0.027) |
| ECI (software) | 0.058 | | |
| | (0.044) | | |
| Log population | $-0.058^{***}$ | −0.299 | $-0.039^{***}$ |
| | (0.012) | (0.178) | (0.011) |
| Log natural res. | 0.000 | 0.003 | −0.004 |
| | (0.012) | (0.006) | (0.013) |
| Period fixed effects | Yes | Yes | Yes |
| Country fixed effects | | Yes | |
| Observations | 92 | 125 | 135 |
| $R^2$ | 0.904 | 0.998 | 0.899 |
| Within $R^2$ | 0.903 | 0.096 | 0.898 |

*Note:* $^{*}p<0.1$; $^{**}p<0.05$; $^{***}p<0.01$. Clustered (country) std. errors in parentheses.

**Table SM2. Income (GDP) — two three-year periods, 2017–2019 and 2020–2022; period fixed effects.**

| | *Dependent variable:* log GDP pc | | | | | | | |
|---|---|---|---|---|---|---|---|---|
| | (1) | (2) | (3) | (4) | (5) | (6) | (7) | (8) |
| ECI (jobs) | $0.392^{***}$ | | | | $0.351^{***}$ | $0.322^{***}$ | $0.368^{***}$ | $0.302^{***}$ |
| | (0.024) | | | | (0.032) | (0.034) | (0.025) | (0.029) |
| ECI (trade) | | $0.344^{***}$ | | | $0.060^{*}$ | | | 0.036 |
| | | (0.038) | | | (0.030) | | | (0.030) |
| ECI (technology) | | | $0.298^{***}$ | | | $0.077^{***}$ | | $0.048^{*}$ |
| | | | (0.028) | | | (0.025) | | (0.028) |
| ECI (research) | | | | $0.186^{***}$ | | | $0.052^{***}$ | $0.044^{**}$ |
| | | | | (0.036) | | | (0.017) | (0.019) |
| Log population | $-0.021^{*}$ | $-0.062^{***}$ | $-0.095^{***}$ | $-0.053^{**}$ | $-0.027^{**}$ | $-0.039^{***}$ | $-0.028^{***}$ | $-0.043^{***}$ |
| | (0.012) | (0.020) | (0.023) | (0.022) | (0.011) | (0.015) | (0.010) | (0.011) |
| Log natural res. | −0.014 | 0.006 | $-0.035^{**}$ | $-0.064^{***}$ | −0.006 | −0.014 | −0.012 | −0.007 |
| | (0.012) | (0.020) | (0.016) | (0.022) | (0.012) | (0.011) | (0.012) | (0.013) |
| Period fixed effects | Yes | Yes | Yes | Yes | Yes | Yes | Yes | Yes |
| Observations | 99 | 99 | 99 | 99 | 99 | 99 | 99 | 99 |
| $R^2$ | 0.877 | 0.667 | 0.737 | 0.443 | 0.882 | 0.888 | 0.888 | 0.897 |
| Within $R^2$ | 0.875 | 0.662 | 0.733 | 0.436 | 0.880 | 0.887 | 0.887 | 0.896 |

*Note:* $^{*}p<0.1$; $^{**}p<0.05$; $^{***}p<0.01$. Clustered (country) std. errors in parentheses.

## SM2.2. Income inequality

Table SM3 extends the full model of Table 2 (column 5) in the same three directions. Column 1 adds software complexity for the 68 observations with software data. ECI (jobs) remains negative and significant (−1.276), and software complexity is negative and significant at the 10% level (−0.508). Column 2 adds country fixed effects, under which the ECI (jobs) coefficient changes sign and is no longer significant. As for income, this suggests that the association is primarily driven by differences between countries. Column 3 adds the square of ECI (jobs), which is not significant.

Table SM4 estimates the models over two three-year periods, with 78 country-period observations from 48 countries. A three-year period does not necessarily contain three observed annual Gini values. The ECI (jobs) coefficient remains negative and significant, both on its own (−0.866) and in the full model (−1.178).

**Table SM3. ATG Gini inequality: extensions to the full model — software complexity (column 1), country and period fixed effects (column 2), and quadratic jobs complexity under period fixed effects (column 3).**

| | *Dependent variable:*<br>Gini (z, ATG 2026) | | |
|---|---|---|---|
| | (1) | (2) | (3) |
| ECI (jobs) | $-1.276^{**}$ | 0.319 | $-1.398^{***}$ |
| | (0.506) | (0.255) | (0.353) |
| ECI (jobs) squared | | | −0.195 |
| | | | (0.182) |
| ECI (trade) | 0.127 | −0.104 | 0.215 |
| | (0.265) | (0.433) | (0.225) |
| ECI (technology) | 0.296 | $0.517^{*}$ | 0.172 |
| | (0.256) | (0.282) | (0.197) |
| ECI (research) | $0.919^{***}$ | −0.128 | $0.855^{***}$ |
| | (0.198) | (0.232) | (0.131) |
| ECI (software) | $-0.508^{*}$ | | |
| | (0.282) | | |
| Log GDP pc | $32.343^{***}$ | −3.528 | $27.400^{***}$ |
| | (9.333) | (11.551) | (9.864) |
| Log GDP pc sq. | $-3.745^{***}$ | 0.412 | $-3.181^{***}$ |
| | (1.049) | (1.410) | (1.131) |
| Log population | 0.031 | −0.538 | −0.026 |
| | (0.106) | (2.842) | (0.093) |
| Log natural res. | 0.050 | 0.031 | $0.097^{*}$ |
| | (0.077) | (0.096) | (0.057) |
| Period fixed effects | Yes | Yes | Yes |
| Country fixed effects | | Yes | |
| Observations | 68 | 89 | 102 |
| $R^2$ | 0.549 | 0.980 | 0.571 |
| Within $R^2$ | 0.549 | 0.147 | 0.560 |

*Note:* $^{*}p<0.1$; $^{**}p<0.05$; $^{***}p<0.01$. Clustered (country) std. errors in parentheses.

**Table SM4. Gini inequality (ATG) — two three-year periods, 2017–2019 and 2020–2022; period fixed effects.**

| | *Dependent variable:* Gini (z, ATG 2026) | | | | | | | |
|---|---|---|---|---|---|---|---|---|
| | (1) | (2) | (3) | (4) | (5) | (6) | (7) | (8) |
| ECI (jobs) | $-0.866^{**}$ | | | | $-0.839^{**}$ | $-0.997^{**}$ | $-1.025^{***}$ | $-1.178^{***}$ |
| | (0.404) | | | | (0.399) | (0.391) | (0.324) | (0.341) |
| ECI (trade) | | −0.182 | | | −0.067 | | | 0.180 |
| | | (0.269) | | | (0.241) | | | (0.182) |
| ECI (technology) | | | 0.168 | | | 0.298 | | 0.175 |
| | | | (0.252) | | | (0.248) | | (0.181) |
| ECI (research) | | | | $0.760^{***}$ | | | $0.794^{***}$ | $0.816^{***}$ |
| | | | | (0.136) | | | (0.107) | (0.122) |
| Log GDP pc | $13.672^{**}$ | 7.486 | 7.266 | $22.757^{***}$ | $13.511^{*}$ | $14.391^{**}$ | $30.866^{***}$ | $32.202^{***}$ |
| | (6.588) | (6.590) | (6.227) | (5.583) | (6.800) | (6.643) | (6.328) | (6.543) |
| Log GDP pc sq. | $-1.450^{*}$ | −0.896 | −0.944 | $-2.885^{***}$ | $-1.426^{*}$ | $-1.578^{**}$ | $-3.603^{***}$ | $-3.803^{***}$ |
| | (0.762) | (0.791) | (0.752) | (0.677) | (0.791) | (0.784) | (0.711) | (0.744) |
| Log population | $0.172^{*}$ | 0.155 | 0.078 | 0.034 | 0.181 | 0.094 | 0.085 | 0.012 |
| | (0.101) | (0.115) | (0.123) | (0.079) | (0.109) | (0.122) | (0.071) | (0.077) |
| Log natural res. | 0.070 | 0.050 | 0.091 | 0.076 | 0.057 | 0.075 | 0.055 | $0.092^{*}$ |
| | (0.069) | (0.084) | (0.061) | (0.063) | (0.083) | (0.063) | (0.057) | (0.055) |
| Period fixed effects | Yes | Yes | Yes | Yes | Yes | Yes | Yes | Yes |
| Observations | 78 | 78 | 78 | 78 | 78 | 78 | 78 | 78 |
| $R^2$ | 0.217 | 0.163 | 0.163 | 0.449 | 0.219 | 0.241 | 0.536 | 0.556 |
| Within $R^2$ | 0.209 | 0.154 | 0.154 | 0.443 | 0.210 | 0.233 | 0.531 | 0.551 |

*Note:* $^{*}p<0.1$; $^{**}p<0.05$; $^{***}p<0.01$. Clustered (country) std. errors in parentheses.

### SM2.3. Emissions intensity

Table SM5 extends the full model of Table 3 (column 5). Column 1 adds software complexity with country and period fixed effects, for the 76 observations with software data. The ECI (jobs) coefficient is negative and larger in absolute value than in the full sample (−0.059), and software complexity is not significant. Column 2 reports the full model with period fixed effects only, under which the ECI (jobs) coefficient becomes positive (0.133). Columns 3 and 4 add the square of ECI (jobs). The squared term is positive and significant with country and period fixed effects (column 4) but not with period fixed effects only (column 3). Column 5 adds software complexity with period fixed effects only, for 92 observations from 54 countries. Neither ECI (jobs) nor software complexity is significant in this model.

Tables SM6 and SM7 estimate the models over two three-year periods, with 99 country-period observations from 56 countries. With country and period fixed effects, the ECI (jobs) coefficient remains negative and significant, both on its own (−0.029) and in the full model (−0.047). With period fixed effects only, it is positive. Table SM8 reports the models for the three two-year periods with period fixed effects only, and the ECI (jobs) coefficient is again positive in every specification.

Tables SM9–SM12 compare the two fixed-effect specifications on identical samples. Table SM9 reports the linear and quadratic full models for both averaging windows. Table SM10 repeats this comparison with and without software complexity. Tables SM11 and SM12 add the other complexity measures one at a time to the quadratic model, for the two-year and three-year periods. The squared term is positive and significant with country and period fixed effects, but it is not significant in any model with period fixed effects only. These results do not establish a stable U-shaped relationship.

Table SM13 estimates the goods-only and services-only models of Table 3 with period fixed effects only. Columns 1 and 5 repeat columns 1 and 8 of Table SM8. The goods-only and services-only coefficients are both positive and nearly identical when entered together.

**Table SM5. Emissions intensity: software complexity with country and period fixed effects (column 1), the full linear model with period fixed effects only (column 2), quadratic jobs-complexity models with period effects only (column 3) and country and period effects (column 4), and software complexity with period fixed effects only (column 5).**

| | *Dependent variable:* log Emissions/GDP | | | | |
|---|---|---|---|---|---|
| | (1) | (2) | (3) | (4) | (5) |
| ECI (jobs) | $-0.059^{***}$ | $0.133^{**}$ | $0.165^{**}$ | −0.013 | 0.090 |
| | (0.016) | (0.064) | (0.070) | (0.018) | (0.066) |
| ECI (jobs) squared | | | 0.025 | $0.027^{***}$ | |
| | | | (0.024) | (0.009) | |
| ECI (trade) | −0.049 | 0.020 | 0.007 | 0.030 | 0.014 |
| | (0.068) | (0.050) | (0.053) | (0.047) | (0.056) |
| ECI (technology) | −0.014 | −0.047 | −0.052 | 0.004 | −0.016 |
| | (0.033) | (0.044) | (0.043) | (0.018) | (0.048) |
| ECI (research) | $-0.055^{**}$ | −0.026 | $-0.041^{*}$ | $-0.036^{**}$ | −0.019 |
| | (0.024) | (0.022) | (0.024) | (0.017) | (0.025) |
| ECI (software) | 0.000 | | | | −0.050 |
| | (0.025) | | | | (0.053) |
| Log GDP pc | −0.241 | $-0.298^{**}$ | $-0.319^{**}$ | $-0.631^{***}$ | −0.245 |
| | (0.322) | (0.134) | (0.136) | (0.129) | (0.164) |
| Log population | 0.438 | −0.021 | −0.017 | 0.024 | −0.015 |
| | (0.387) | (0.019) | (0.020) | (0.191) | (0.023) |
| Log natural res. | $-0.032^{*}$ | $0.074^{***}$ | $0.074^{***}$ | 0.004 | 0.064*** |
| | (0.016) | (0.016) | (0.016) | (0.008) | (0.018) |
| Country fixed effects | Yes | | | Yes | |
| Period fixed effects | Yes | Yes | Yes | Yes | Yes |
| Observations | 76 | 135 | 135 | 125 | 92 |
| $R^2$ | 0.996 | 0.554 | 0.560 | 0.993 | 0.543 |
| Within $R^2$ | 0.343 | 0.548 | 0.554 | 0.350 | 0.541 |

*Note:* $^{*}p<0.1$; $^{**}p<0.05$; $^{***}p<0.01$. Clustered (country) std. errors in parentheses.

**Table SM6. Emissions intensity — two three-year periods, 2017–2019 and 2020–2022; country and period fixed effects.**

| | *Dependent variable:* log Emissions/GDP | | | | | | | |
| --- | --- | --- | --- | --- | --- | --- | --- | --- |
| | (1) | (2) | (3) | (4) | (5) | (6) | (7) | (8) |
| ECI (jobs) | $-0.029^{**}$ | | | | $-0.033^{***}$ | $-0.030^{**}$ | $-0.041^{***}$ | $-0.047^{***}$ |
| | (0.012) | | | | (0.012) | (0.014) | (0.011) | (0.015) |
| ECI (trade) | | 0.026 | | | 0.045 | | | 0.051 |
| | | (0.060) | | | (0.054) | | | (0.051) |
| ECI (technology) | | | −0.008 | | | 0.006 | | 0.007 |
| | | | (0.033) | | | (0.033) | | (0.029) |
| ECI (research) | | | | −0.021 | | | $-0.039^{*}$ | $-0.040^{**}$ |
| | | | | (0.022) | | | (0.020) | (0.018) |
| Log GDP pc | $-0.474^{***}$ | $-0.459^{**}$ | $-0.456^{***}$ | $-0.453^{**}$ | $-0.488^{***}$ | $-0.473^{***}$ | $-0.483^{***}$ | $-0.498^{***}$ |
| | (0.132) | (0.173) | (0.168) | (0.181) | (0.132) | (0.132) | (0.131) | (0.129) |
| Log population | $0.430^{*}$ | 0.368 | 0.351 | 0.269 | $0.473^{*}$ | $0.432^{*}$ | 0.316 | $0.365^{*}$ |
| | (0.229) | (0.241) | (0.243) | (0.243) | (0.237) | (0.221) | (0.216) | (0.213) |
| Log natural res. | 0.012 | 0.012 | 0.010 | 0.009 | 0.016 | 0.012 | 0.012 | 0.016 |
| | (0.013) | (0.012) | (0.012) | (0.011) | (0.013) | (0.013) | (0.013) | (0.013) |
| Country fixed effects | Yes | Yes | Yes | Yes | Yes | Yes | Yes | Yes |
| Period fixed effects | Yes | Yes | Yes | Yes | Yes | Yes | Yes | Yes |
| Observations | 99 | 99 | 99 | 99 | 99 | 99 | 99 | 99 |
| $R^2$ | 0.995 | 0.994 | 0.994 | 0.994 | 0.995 | 0.995 | 0.995 | 0.995 |
| Within $R^2$ | 0.299 | 0.263 | 0.260 | 0.274 | 0.312 | 0.300 | 0.344 | 0.359 |

*Note:* $^{*}p<0.1$; $^{**}p<0.05$; $^{***}p<0.01$. Clustered (country) std. errors in parentheses.

**Table SM7. Emissions intensity — two three-year periods, 2017–2019 and 2020–2022; period fixed effects only.**

| | *Dependent variable:* log Emissions/GDP | | | | | | | |
|---|---|---|---|---|---|---|---|---|
| | (1) | (2) | (3) | (4) | (5) | (6) | (7) | (8) |
| ECI (jobs) | $0.103^{*}$ | | | | $0.099^{*}$ | $0.128^{**}$ | $0.095^{*}$ | $0.111^{*}$ |
| | (0.054) | | | | (0.058) | (0.060) | (0.053) | (0.060) |
| ECI (trade) | | 0.027 | | | 0.009 | | | 0.033 |
| | | (0.042) | | | (0.045) | | | (0.050) |
| ECI (technology) | | | −0.037 | | | −0.057 | | −0.063 |
| | | | (0.036) | | | (0.038) | | (0.044) |
| ECI (research) | | | | $-0.038^{*}$ | | | −0.034 | −0.026 |
| | | | | (0.022) | | | (0.022) | (0.023) |
| Log GDP pc | $-0.347^{***}$ | $-0.171^{**}$ | −0.048 | −0.079 | $-0.354^{***}$ | $-0.277^{**}$ | $-0.286^{**}$ | $-0.248^{**}$ |
| | (0.114) | (0.082) | (0.096) | (0.056) | (0.114) | (0.113) | (0.108) | (0.110) |
| Log population | $-0.034^{*}$ | $-0.034^{**}$ | −0.020 | −0.024 | $-0.036^{**}$ | −0.019 | −0.028 | −0.017 |
| | (0.018) | (0.017) | (0.018) | (0.018) | (0.017) | (0.018) | (0.018) | (0.018) |
| Log natural res. | $0.068^{***}$ | $0.071^{***}$ | $0.068^{***}$ | $0.067^{***}$ | $0.069^{***}$ | $0.068^{***}$ | $0.067^{***}$ | $0.072^{***}$ |
| | (0.016) | (0.017) | (0.015) | (0.016) | (0.016) | (0.015) | (0.016) | (0.017) |
| Period fixed effects | Yes | Yes | Yes | Yes | Yes | Yes | Yes | Yes |
| Observations | 99 | 99 | 99 | 99 | 99 | 99 | 99 | 99 |
| $R^2$ | 0.533 | 0.516 | 0.521 | 0.529 | 0.533 | 0.549 | 0.545 | 0.561 |
| Within $R^2$ | 0.524 | 0.507 | 0.511 | 0.519 | 0.524 | 0.540 | 0.536 | 0.552 |

*Note:* $^{*}p<0.1$; $^{**}p<0.05$; $^{***}p<0.01$. Clustered (country) std. errors in parentheses.

**Table SM8. Emissions intensity — three two-year periods, period fixed effects (contrast with the main, country-fixed-effects specification in Table 3).**

| | *Dependent variable:* log Emissions/GDP | | | | | | | |
|---|---|---|---|---|---|---|---|---|
| | (1) | (2) | (3) | (4) | (5) | (6) | (7) | (8) |
| ECI (jobs) | $0.131^{**}$ | | | | $0.129^{**}$ | $0.147^{**}$ | $0.124^{**}$ | $0.133^{**}$ |
| | (0.058) | | | | (0.064) | (0.060) | (0.058) | (0.064) |
| ECI (trade) | | 0.028 | | | 0.004 | | | 0.020 |
| | | (0.042) | | | (0.045) | | | (0.050) |
| ECI (technology) | | | −0.027 | | | −0.046 | | −0.047 |
| | | | (0.038) | | | (0.038) | | (0.044) |
| ECI (research) | | | | −0.036 | | | −0.032 | −0.026 |
| | | | | (0.021) | | | (0.021) | (0.022) |
| Log GDP pc | $-0.401^{***}$ | $-0.161^{*}$ | −0.057 | −0.066 | $-0.403^{***}$ | $-0.335^{**}$ | $-0.342^{***}$ | $-0.298^{**}$ |
| | (0.130) | (0.083) | (0.100) | (0.058) | (0.128) | (0.138) | (0.128) | (0.134) |
| Log population | $-0.036^{*}$ | $-0.035^{**}$ | −0.024 | −0.024 | $-0.036^{**}$ | −0.024 | −0.030 | −0.021 |
| | (0.019) | (0.018) | (0.019) | (0.018) | (0.018) | (0.019) | (0.019) | (0.019) |
| Log natural res. | $0.073^{***}$ | $0.076^{***}$ | $0.072^{***}$ | $0.071^{***}$ | $0.073^{***}$ | $0.072^{***}$ | $0.072^{***}$ | $0.074^{***}$ |
| | (0.015) | (0.017) | (0.015) | (0.016) | (0.016) | (0.015) | (0.015) | (0.016) |
| Period fixed effects | Yes | Yes | Yes | Yes | Yes | Yes | Yes | Yes |
| Observations | 135 | 135 | 135 | 135 | 135 | 135 | 135 | 135 |
| $R^2$ | 0.535 | 0.508 | 0.508 | 0.519 | 0.535 | 0.545 | 0.546 | 0.554 |
| Within $R^2$ | 0.529 | 0.501 | 0.502 | 0.512 | 0.529 | 0.539 | 0.540 | 0.548 |

*Note:* $^{*}p<0.1$; $^{**}p<0.05$; $^{***}p<0.01$. Clustered (country) std. errors in parentheses.

**Table SM9. Emissions intensity: linear and quadratic full models under alternative fixed effects and averaging windows.**

| Specification | 2yr P linear | 2yr P quadratic | 2yr C+P linear | 2yr C+P quadratic | 3yr P linear | 3yr P quadratic | 3yr C+P linear | 3yr C+P quadratic |
|---|---|---|---|---|---|---|---|---|
| | **(1)** | **(2)** | **(3)** | **(4)** | **(5)** | **(6)** | **(7)** | **(8)** |
| ECI (jobs) | 0.175** | 0.184** | −0.039** | −0.013 | 0.113* | 0.136* | −0.047*** | −0.002 |
| | (0.069) | (0.075) | (0.019) | (0.018) | (0.059) | (0.071) | (0.015) | (0.020) |
| ECI (jobs) squared | | 0.008 | | 0.027*** | | 0.024 | | 0.031*** |
| | | (0.023) | | (0.009) | | (0.024) | | (0.009) |
| ECI (trade) | 0.026 | 0.021 | 0.018 | 0.030 | 0.035 | 0.022 | 0.051 | 0.047 |
| | (0.048) | (0.053) | (0.045) | (0.047) | (0.047) | (0.053) | (0.052) | (0.052) |
| ECI (technology) | −0.052 | −0.054 | 0.004 | 0.004 | −0.057 | −0.061 | 0.007 | 0.007 |
| | (0.045) | (0.044) | (0.018) | (0.018) | (0.042) | (0.041) | (0.030) | (0.029) |
| ECI (research) | −0.016 | −0.021 | −0.041** | −0.036** | −0.009 | −0.024 | −0.040** | −0.029 |
| | (0.022) | (0.023) | (0.017) | (0.017) | (0.023) | (0.024) | (0.018) | (0.020) |
| Log GDP pc | −0.359** | −0.364** | −0.609*** | −0.631*** | −0.260** | −0.275** | −0.498*** | −0.562*** |
| | (0.136) | (0.140) | (0.134) | (0.129) | (0.117) | (0.126) | (0.130) | (0.113) |
| Log population | −0.019 | −0.018 | 0.087 | 0.024 | −0.018 | −0.015 | 0.365* | 0.296 |
| | (0.020) | (0.021) | (0.218) | (0.191) | (0.018) | (0.020) | (0.214) | (0.205) |
| Log natural res. | 0.093*** | 0.093*** | 0.003 | 0.004 | 0.099*** | 0.098*** | 0.016 | 0.017 |
| | (0.014) | (0.014) | (0.011) | (0.008) | (0.014) | (0.014) | (0.013) | (0.011) |
| Period fixed effects | Yes | Yes | Yes | Yes | Yes | Yes | Yes | Yes |
| Country fixed effects | No | No | Yes | Yes | No | No | Yes | Yes |
| Observations | 125 | 125 | 125 | 125 | 86 | 86 | 86 | 86 |
| Countries | 46 | 46 | 46 | 46 | 43 | 43 | 43 | 43 |
| $R^2$ | 0.628 | 0.629 | 0.992 | 0.993 | 0.674 | 0.679 | 0.994 | 0.995 |
| Within $R^2$ | 0.623 | 0.624 | 0.291 | 0.350 | 0.669 | 0.674 | 0.359 | 0.412 |

Note: P denotes period fixed effects; C+P denotes country and period fixed effects. The dependent variable is log10 emissions per unit of GDP. Columns 1–4 use three two-year periods (2017–2018, 2019–2020, 2021–2022); columns 5–8 use two three-year periods (2017–2019, 2020–2022). Country singletons are excluded from both fixed-effect specifications to ensure identical samples within each window: $N = 125$ from 46 countries and $N = 86$ from 43 countries, respectively. Tables SM6–SM8 retain their original samples. Standard errors clustered by country are in parentheses. * $p < 0.10$; ** $p < 0.05$; *** $p < 0.01$.

**Table SM10. Emissions intensity: software complexity and functional form on an identical two-year sample.**

| Specification | Four ECIs P linear | Four ECIs P quadratic | Four ECIs C+P linear | Four ECIs C+P quadratic | Five ECIs P linear | Five ECIs P quadratic | Five ECIs C+P linear | Five ECIs C+P quadratic |
| --- | --- | --- | --- | --- | --- | --- | --- | --- |
| | **(1)** | **(2)** | **(3)** | **(4)** | **(5)** | **(6)** | **(7)** | **(8)** |
| ECI (jobs) | 0.092 | 0.102 | −0.059*** | −0.038** | 0.100 | 0.122 | −0.059*** | −0.038** |
| | (0.071) | (0.087) | (0.016) | (0.018) | (0.072) | (0.090) | (0.016) | (0.018) |
| ECI (jobs) squared | | 0.008 | | 0.023** | | 0.016 | | 0.023** |
| | | (0.022) | | (0.009) | | (0.023) | | (0.009) |
| ECI (trade) | 0.015 | 0.010 | −0.049 | −0.030 | 0.014 | 0.004 | −0.049 | −0.031 |
| | (0.053) | (0.060) | (0.068) | (0.066) | (0.053) | (0.059) | (0.068) | (0.067) |
| ECI (technology) | −0.027 | −0.028 | −0.014 | −0.001 | −0.015 | −0.015 | −0.014 | −0.002 |
| | (0.061) | (0.061) | (0.031) | (0.031) | (0.063) | (0.063) | (0.033) | (0.034) |
| ECI (research) | −0.017 | −0.023 | −0.055** | −0.052** | −0.011 | −0.021 | −0.055** | −0.052** |
| | (0.024) | (0.026) | (0.024) | (0.024) | (0.024) | (0.027) | (0.024) | (0.024) |
| ECI (software) | | | | | −0.047 | −0.056 | 0.000 | −0.002 |
| | | | | | (0.053) | (0.054) | (0.025) | (0.024) |
| Log GDP pc | −0.285 | −0.293 | −0.241 | −0.243 | −0.265 | −0.276 | −0.241 | −0.252 |
| | (0.191) | (0.197) | (0.286) | (0.287) | (0.189) | (0.195) | (0.322) | (0.327) |
| Log population | −0.025 | −0.023 | 0.438 | 0.468 | −0.015 | −0.010 | 0.438 | 0.472 |
| | (0.025) | (0.027) | (0.385) | (0.349) | (0.027) | (0.029) | (0.387) | (0.347) |
| Log natural res. | 0.091*** | 0.090*** | −0.032** | −0.031** | 0.087*** | 0.085*** | −0.032* | −0.031** |
| | (0.017) | (0.017) | (0.015) | (0.013) | (0.018) | (0.018) | (0.016) | (0.014) |
| Period fixed effects | Yes | Yes | Yes | Yes | Yes | Yes | Yes | Yes |
| Country fixed effects | No | No | Yes | Yes | No | No | Yes | Yes |
| Observations | 76 | 76 | 76 | 76 | 76 | 76 | 76 | 76 |
| Countries | 38 | 38 | 38 | 38 | 38 | 38 | 38 | 38 |
| $R^2$ | 0.635 | 0.635 | 0.996 | 0.996 | 0.640 | 0.642 | 0.996 | 0.996 |
| Within $R^2$ | 0.633 | 0.634 | 0.343 | 0.412 | 0.638 | 0.640 | 0.343 | 0.413 |

Note: P denotes period fixed effects; C+P denotes country and period fixed effects. All columns use the same 76 observations from 38 countries, with observations in both 2019–2020 and 2021–2022. Columns 1–4 omit software ECI; columns 5–8 include it. Software for 2019–2020 uses the available 2020 value; the subsequent period averages available 2021–2022 values. The dependent variable is log10 emissions per unit of GDP. Original controls and scaling are retained. Standard errors clustered by country are in parentheses. * $p < 0.10$; ** $p < 0.05$; *** $p < 0.01$. Software is not combined with three-year averaging because it is observed in only the 2020–2022 period, which does not identify a within-country panel comparison.

**Table SM11. Emissions intensity: quadratic jobs-complexity models across the two-year specification ladder.**

| Specification | P: Jobs | P: Jobs + trade | P: Jobs + technology | P: Jobs + research | P: All four | C+P: Jobs | C+P: Jobs + trade | C+P: Jobs + technology | C+P: Jobs + research | C+P: All four |
| --- | --- | --- | --- | --- | --- | --- | --- | --- | --- | --- |
| | **(1)** | **(2)** | **(3)** | **(4)** | **(5)** | **(6)** | **(7)** | **(8)** | **(9)** | **(10)** |
| ECI (jobs) | 0.163** | 0.157** | 0.188*** | 0.169*** | 0.184** | 0.005 | 0.002 | 0.005 | −0.010 | −0.013 |
| | (0.061) | (0.076) | (0.066) | (0.060) | (0.075) | (0.019) | (0.018) | (0.018) | (0.019) | (0.018) |
| ECI (jobs) squared | −0.006 | −0.008 | 0.000 | 0.006 | 0.008 | 0.029*** | 0.030*** | 0.029*** | 0.026*** | 0.027*** |
| | (0.018) | (0.021) | (0.021) | (0.019) | (0.023) | (0.009) | (0.010) | (0.009) | (0.009) | (0.009) |
| ECI (trade) | | 0.012 | | | 0.021 | | 0.027 | | | 0.030 |
| | | (0.049) | | | (0.053) | | (0.047) | | | (0.047) |
| ECI (technology) | | | −0.047 | | −0.054 | | | 0.009 | | 0.004 |
| | | | (0.041) | | (0.044) | | | (0.019) | | (0.018) |
| ECI (research) | | | | −0.025 | −0.021 | | | | −0.037** | −0.036** |
| | | | | (0.023) | (0.023) | | | | (0.017) | (0.017) |
| Log GDP pc | −0.430*** | −0.434*** | −0.381** | −0.411*** | −0.364** | −0.573*** | −0.578*** | −0.571*** | −0.626*** | −0.631*** |
| | (0.135) | (0.129) | (0.142) | (0.137) | (0.140) | (0.137) | (0.140) | (0.137) | (0.127) | (0.129) |
| Log population | −0.032* | −0.033* | −0.020 | −0.028 | −0.018 | 0.098 | 0.114 | 0.105 | 0.002 | 0.024 |
| | (0.019) | (0.018) | (0.021) | (0.020) | (0.021) | (0.198) | (0.202) | (0.196) | (0.178) | (0.191) |
| Log natural res. | 0.091*** | 0.093*** | 0.090*** | 0.091*** | 0.093*** | 0.002 | 0.004 | 0.002 | 0.002 | 0.004 |
| | (0.015) | (0.013) | (0.014) | (0.015) | (0.014) | (0.008) | (0.008) | (0.008) | (0.009) | (0.008) |
| Period fixed effects | Yes | Yes | Yes | Yes | Yes | Yes | Yes | Yes | Yes | Yes |
| Country fixed effects | No | No | No | No | No | Yes | Yes | Yes | Yes | Yes |
| Observations | 125 | 125 | 125 | 125 | 125 | 125 | 125 | 125 | 125 | 125 |
| Countries | 46 | 46 | 46 | 46 | 46 | 46 | 46 | 46 | 46 | 46 |
| $R^2$ | 0.614 | 0.614 | 0.623 | 0.619 | 0.629 | 0.992 | 0.992 | 0.992 | 0.993 | 0.993 |
| Within $R^2$ | 0.609 | 0.609 | 0.617 | 0.614 | 0.624 | 0.297 | 0.302 | 0.299 | 0.344 | 0.350 |

Note: P denotes period fixed effects; C+P denotes country and period fixed effects. Three two-year periods, 2017–2022. The dependent variable is log10 emissions per unit of GDP. Country singletons are excluded before fitting either fixed-effect specification. Every model includes log GDP per capita, log population and log natural resource rents. Standard errors clustered by country are in parentheses. * $p < 0.10$; ** $p < 0.05$; *** $p < 0.01$.

**Table SM12. Emissions intensity: quadratic jobs-complexity models across the three-year specification ladder.**

| Specification | P: Jobs | P: Jobs + trade | P: Jobs + technology | P: Jobs + research | P: All four | C+P: Jobs | C+P: Jobs + trade | C+P: Jobs + technology | C+P: Jobs + research | C+P: All four |
|---|---|---|---|---|---|---|---|---|---|---|
| | **(1)** | **(2)** | **(3)** | **(4)** | **(5)** | **(6)** | **(7)** | **(8)** | **(9)** | **(10)** |
| ECI (jobs) | 0.113* | 0.109 | 0.141** | 0.116* | 0.136* | 0.019 | 0.015 | 0.018 | 0.004 | −0.002 |
| | (0.060) | (0.071) | (0.064) | (0.059) | (0.071) | (0.020) | (0.018) | (0.020) | (0.021) | (0.020) |
| ECI (jobs) squared | 0.005 | 0.004 | 0.015 | 0.018 | 0.024 | 0.036*** | 0.036*** | 0.036*** | 0.031*** | 0.031*** |
| | (0.019) | (0.022) | (0.021) | (0.021) | (0.024) | (0.010) | (0.009) | (0.010) | (0.010) | (0.009) |
| ECI (trade) | | 0.008 | | | 0.022 | | 0.042 | | | 0.047 |
| | | (0.049) | | | (0.053) | | (0.054) | | | (0.052) |
| ECI (technology) | | | −0.054 | | −0.061 | | | 0.005 | | 0.007 |
| | | | (0.037) | | (0.041) | | | (0.030) | | (0.029) |
| ECI (research) | | | | −0.027 | −0.024 | | | | −0.029 | −0.029 |
| | | | | (0.023) | (0.024) | | | | (0.021) | (0.020) |
| Log GDP pc | −0.339** | −0.342*** | −0.291** | −0.320** | −0.275** | −0.554*** | −0.566*** | −0.553*** | −0.550*** | −0.562*** |
| | (0.129) | (0.124) | (0.131) | (0.128) | (0.126) | (0.115) | (0.116) | (0.114) | (0.113) | (0.113) |
| Log population | −0.030 | −0.031* | −0.018 | −0.026 | −0.015 | 0.320 | 0.360 | 0.321 | 0.251 | 0.296 |
| | (0.018) | (0.017) | (0.019) | (0.019) | (0.020) | (0.216) | (0.219) | (0.212) | (0.210) | (0.205) |
| Log natural res. | 0.096*** | 0.097*** | 0.096*** | 0.095*** | 0.098*** | 0.014 | 0.017 | 0.014 | 0.013 | 0.017 |
| | (0.015) | (0.014) | (0.014) | (0.015) | (0.014) | (0.011) | (0.011) | (0.011) | (0.011) | (0.011) |
| Period fixed effects | Yes | Yes | Yes | Yes | Yes | Yes | Yes | Yes | Yes | Yes |
| Country fixed effects | No | No | No | No | No | Yes | Yes | Yes | Yes | Yes |
| Observations | 86 | 86 | 86 | 86 | 86 | 86 | 86 | 86 | 86 | 86 |
| Countries | 43 | 43 | 43 | 43 | 43 | 43 | 43 | 43 | 43 | 43 |
| $R^2$ | 0.659 | 0.660 | 0.672 | 0.665 | 0.679 | 0.995 | 0.995 | 0.995 | 0.995 | 0.995 |
| Within $R^2$ | 0.654 | 0.654 | 0.667 | 0.659 | 0.674 | 0.376 | 0.387 | 0.377 | 0.399 | 0.412 |

Note: P denotes period fixed effects; C+P denotes country and period fixed effects. The dependent variable is log10 emissions per unit of GDP. Columns 1–5 use period fixed effects and columns 6–10 use country + period fixed effects. Country singletons are excluded before fitting either fixed-effect specification, so these matched samples differ from the 99 observations retained in Tables SM6 and SM7. Original controls and scaling are retained. Standard errors clustered by country are in parentheses. * $p < 0.10$; ** $p < 0.05$; *** $p < 0.01$.

**Table SM13. Emissions intensity: goods-only and services-only ECI (jobs); period fixed effects only (compare Table SM8).**

| | *Dependent variable:* log Emissions/GDP | | | | | | | |
|---|---|---|---|---|---|---|---|---|
| | (1) | (2) | (3) | (4) | (5) | (6) | (7) | (8) |
| ECI (jobs) | 0.131** | | | | 0.133** | | | |
| | (0.058) | | | | (0.064) | | | |
| ECI (jobs), goods only | | 0.093* | | 0.061 | | 0.089 | | 0.058 |
| | | (0.052) | | (0.047) | | (0.058) | | (0.049) |
| ECI (jobs), services only | | | 0.087 | 0.058 | | | 0.079 | 0.057 |
| | | | (0.054) | (0.050) | | | (0.058) | (0.053) |
| ECI (trade) | | | | | 0.020 | 0.022 | 0.030 | 0.021 |
| | | | | | (0.050) | (0.050) | (0.050) | (0.051) |
| ECI (technology) | | | | | −0.047 | −0.047 | −0.041 | −0.046 |
| | | | | | (0.044) | (0.044) | (0.044) | (0.044) |
| ECI (research) | | | | | −0.026 | −0.021 | −0.025 | −0.021 |
| | | | | | (0.022) | (0.023) | (0.022) | (0.023) |
| Log GDP pc | −0.401*** | −0.312** | −0.286*** | −0.359*** | −0.298** | −0.205 | −0.194 | −0.251* |
| | (0.130) | (0.119) | (0.106) | (0.127) | (0.134) | (0.133) | (0.117) | (0.137) |
| Log population | −0.036* | −0.039** | −0.029 | −0.035* | −0.021 | −0.024 | −0.018 | −0.021 |
| | (0.019) | (0.019) | (0.018) | (0.018) | (0.019) | (0.019) | (0.019) | (0.019) |
| Log natural res. | 0.073*** | 0.075*** | 0.071*** | 0.073*** | 0.074*** | 0.077*** | 0.074*** | 0.075*** |
| | (0.015) | (0.016) | (0.015) | (0.015) | (0.016) | (0.016) | (0.016) | (0.016) |
| Period fixed effects | Yes | Yes | Yes | Yes | Yes | Yes | Yes | Yes |
| Observations | 135 | 135 | 135 | 135 | 135 | 135 | 135 | 135 |
| R2 | 0.535 | 0.525 | 0.526 | 0.532 | 0.554 | 0.541 | 0.543 | 0.548 |
| Within R2 | 0.529 | 0.519 | 0.519 | 0.526 | 0.548 | 0.535 | 0.537 | 0.542 |

*Note:* *p<0.1; **p<0.05; ***p<0.01. Clustered (country) std. errors in parentheses.

## SM2.4. Instrumental variable analysis

Tables SM14–SM16 report the instrumental variable estimates for income, inequality, and emissions intensity. We instrument ECI (jobs) with the average ECI (jobs) of two countries with similar employment structures that do not share a border with the country. The other complexity measures are treated as exogenous controls.

**Table SM14. Income with the two-country jobs instrument.**

| | *Dependent variable:* log GDP pc | | | | | | | |
|---|---|---|---|---|---|---|---|---|
| | (1) | (2) | (3) | (4) | (5) | (6) | (7) | (8) |
| ECI (jobs) | $0.405^{***}$ | | | | $0.394^{***}$ | $0.353^{***}$ | $0.384^{***}$ | $0.346^{***}$ |
| | (0.030) | | | | (0.043) | (0.045) | (0.033) | (0.048) |
| ECI (trade) | | $0.341^{***}$ | | | 0.015 | | | 0.003 |
| | | (0.038) | | | (0.035) | | | (0.035) |
| ECI (technology) | | | $0.299^{***}$ | | | $0.054^{**}$ | | 0.041 |
| | | | (0.027) | | | (0.026) | | (0.025) |
| ECI (research) | | | | $0.182^{***}$ | | | $0.040^{**}$ | $0.035^{*}$ |
| | | | | (0.035) | | | (0.019) | (0.020) |
| Log population | −0.018 | $-0.064^{***}$ | $-0.093^{***}$ | $-0.055^{**}$ | −0.020 | $-0.031^{**}$ | $-0.024^{**}$ | $-0.034^{***}$ |
| | (0.012) | (0.020) | (0.024) | (0.022) | (0.012) | (0.014) | (0.011) | (0.012) |
| Log natural res. | −0.008 | 0.012 | −0.025 | $-0.056^{**}$ | −0.006 | −0.007 | −0.006 | −0.005 |
| | (0.013) | (0.021) | (0.016) | (0.023) | (0.013) | (0.012) | (0.013) | (0.013) |
| Country fixed effects | No | No | No | No | No | No | No | No |
| Period fixed effects | Yes | Yes | Yes | Yes | Yes | Yes | Yes | Yes |
| Observations | 135 | 135 | 135 | 135 | 135 | 135 | 135 | 135 |
| Countries | 56 | 56 | 56 | 56 | 56 | 56 | 56 | 56 |
| Estimation method | 2SLS | OLS | OLS | OLS | 2SLS | 2SLS | 2SLS | 2SLS |
| Endogenous ECIs | 1 | 0 | 0 | 0 | 1 | 1 | 1 | 1 |
| Excluded instruments | 1 | 0 | 0 | 0 | 1 | 1 | 1 | 1 |
| First-stage F (jobs) | 446.5 | | | | 146.8 | 141.4 | 244.9 | 84.1 |
| Conventional p (jobs) | $<0.001$ | | | | $<0.001$ | $<0.001$ | $<0.001$ | $<0.001$ |

*Note:* Country-clustered standard errors in parentheses. * $p < 0.10$; ** $p < 0.05$; *** $p < 0.01$.

**Table SM15. ATG inequality with the two-country jobs instrument.**

| | *Dependent variable:* Gini (z, ATG 2026) | | | | | | | |
| --- | --- | --- | --- | --- | --- | --- | --- | --- |
| | (1) | (2) | (3) | (4) | (5) | (6) | (7) | (8) |
| ECI (jobs) | −0.946 | | | | −0.832 | −1.190 | $−1.241^{*}$ | $−1.518^{**}$ |
| | (0.825) | | | | (0.900) | (0.818) | (0.623) | (0.673) |
| ECI (trade) | | −0.368 | | | −0.201 | | | 0.183 |
| | | (0.301) | | | (0.325) | | | (0.253) |
| ECI (technology) | | | 0.094 | | | 0.253 | | 0.168 |
| | | | (0.271) | | | (0.271) | | (0.185) |
| ECI (research) | | | | $0.736^{***}$ | | | $0.789^{***}$ | $0.819^{***}$ |
| | | | | (0.139) | | | (0.114) | (0.129) |
| Log GDP pc | 14.508 | 7.667 | 7.383 | $22.219^{***}$ | 13.788 | $16.240^{*}$ | $32.590^{***}$ | $35.074^{***}$ |
| | (8.755) | (7.814) | (7.372) | (6.519) | (9.309) | (8.931) | (7.932) | (8.584) |
| Log GDP pc sq. | −1.528 | −0.890 | −0.944 | $−2.829^{***}$ | −1.436 | $−1.734^{*}$ | $−3.758^{***}$ | $−4.062^{***}$ |
| | (0.937) | (0.930) | (0.884) | (0.777) | (1.003) | (0.976) | (0.850) | (0.932) |
| Log population | $0.166^{*}$ | 0.192 | 0.105 | 0.024 | $0.195^{*}$ | 0.107 | 0.064 | −0.006 |
| | (0.097) | (0.121) | (0.122) | (0.084) | (0.114) | (0.120) | (0.067) | (0.086) |
| Log natural res. | 0.080 | 0.032 | 0.104 | 0.088 | 0.046 | 0.083 | 0.061 | 0.093 |
| | (0.079) | (0.092) | (0.070) | (0.065) | (0.089) | (0.076) | (0.061) | (0.059) |
| Country fixed effects | No | No | No | No | No | No | No | No |
| Period fixed effects | Yes | Yes | Yes | Yes | Yes | Yes | Yes | Yes |
| Observations | 102 | 102 | 102 | 102 | 102 | 102 | 102 | 102 |
| Countries | 47 | 47 | 47 | 47 | 47 | 47 | 47 | 47 |
| Estimation method | 2SLS | OLS | OLS | OLS | 2SLS | 2SLS | 2SLS | 2SLS |
| Endogenous ECIs | 1 | 0 | 0 | 0 | 1 | 1 | 1 | 1 |
| Excluded instruments | 1 | 0 | 0 | 0 | 1 | 1 | 1 | 1 |
| First-stage F (jobs) | 45.6 | | | | 50.1 | 38.6 | 42.2 | 42.1 |
| Conventional p (jobs) | 0.257 | | | | 0.360 | 0.153 | 0.052 | 0.029 |

*Note:* Country-clustered standard errors in parentheses. * $p < 0.10$; ** $p < 0.05$; *** $p < 0.01$.

**Table SM16. Emissions intensity with the two-country jobs instrument.**

| | *Dependent variable:* log Emissions/GDP | | | | | | | |
|---|---|---|---|---|---|---|---|---|
| | (1) | (2) | (3) | (4) | (5) | (6) | (7) | (8) |
| ECI (jobs) | −0.008 | | | | −0.010 | −0.010 | −0.015 | −0.018 |
| | (0.051) | | | | (0.061) | (0.049) | (0.049) | (0.054) |
| ECI (trade) | | 0.000 | | | 0.006 | | | 0.007 |
| | | (0.046) | | | (0.059) | | | (0.054) |
| ECI (technology) | | | 0.011 | | | 0.011 | | 0.005 |
| | | | (0.021) | | | (0.022) | | (0.020) |
| ECI (research) | | | | $−0.032^{*}$ | | | $−0.036^{*}$ | $−0.036^{*}$ |
| | | | | (0.018) | | | (0.021) | (0.021) |
| Log GDP pc | $−0.559^{***}$ | $−0.567^{***}$ | $−0.565^{***}$ | $−0.628^{***}$ | $−0.559^{***}$ | $−0.554^{***}$ | $−0.619^{***}$ | $−0.618^{***}$ |
| | (0.138) | (0.150) | (0.149) | (0.135) | (0.139) | (0.138) | (0.128) | (0.130) |
| Log population | 0.198 | 0.202 | 0.211 | 0.115 | 0.201 | 0.205 | 0.097 | 0.104 |
| | (0.263) | (0.261) | (0.257) | (0.233) | (0.255) | (0.257) | (0.245) | (0.251) |
| Log natural res. | 0.002 | 0.001 | 0.001 | 0.001 | 0.002 | 0.002 | 0.001 | 0.002 |
| | (0.010) | (0.010) | (0.010) | (0.010) | (0.011) | (0.010) | (0.010) | (0.011) |
| Country fixed effects | Yes | Yes | Yes | Yes | Yes | Yes | Yes | Yes |
| Period fixed effects | Yes | Yes | Yes | Yes | Yes | Yes | Yes | Yes |
| Observations | 125 | 125 | 125 | 125 | 125 | 125 | 125 | 125 |
| Countries | 46 | 46 | 46 | 46 | 46 | 46 | 46 | 46 |
| Estimation method | 2SLS | OLS | OLS | OLS | 2SLS | 2SLS | 2SLS | 2SLS |
| Endogenous ECIs | 1 | 0 | 0 | 0 | 1 | 1 | 1 | 1 |
| Excluded instruments | 1 | 0 | 0 | 0 | 1 | 1 | 1 | 1 |
| First-stage F (jobs) | 6.1 | | | | 4.9 | 6.7 | 5.8 | 4.8 |
| Conventional p (jobs) | 0.872 | | | | 0.871 | 0.833 | 0.760 | 0.736 |

*Note:* Country-clustered standard errors in parentheses. * $p < 0.10$; ** $p < 0.05$; *** $p < 0.01$.

# SM3. Related diversification

This section extends the related diversification models in Table 4 of the main text, which cover 29 countries and 705 jobs between 2018 and 2024.

## SM3.1. Alternative fixed effects

Tables SM17 and SM18 report the joint relatedness models for entry and exit, varying the fixed effects and the ubiquity control. Their final columns include country×year and job fixed effects. Tables SM19 and SM20 separate relatedness into its occupational and industrial components, with alternative fixed effects and interactions. Table SM21 reports the interaction between occupational and industrial relatedness with complexity and diversity controls.

**Table SM17. Entry into related jobs.** Joint-density linear probability models, full set (2018–2024). Columns vary the fixed-effect structure and the ubiquity control, including a joint country×year (interacted) plus per-job fixed effect in column 9; the transition is defined on the hysteresis band. Standard errors clustered by country.

| | *Dependent variable:* Entry | | | | | | | | |
|---|---|---|---|---|---|---|---|---|---|
| | (1) | (2) | (3) | (4) | (5) | (6) | (7) | (8) | (9) |
| Relatedness density | $0.128^{***}$ | $0.380^{***}$ | $0.097^{***}$ | $0.203^{***}$ | | $0.120^{***}$ | $0.336^{***}$ | $0.272^{***}$ | $0.532^{***}$ |
| | (0.024) | (0.050) | (0.025) | (0.069) | | (0.024) | (0.062) | (0.073) | (0.059) |
| Ubiquity | | | | | $0.010^{***}$ | $0.009^{**}$ | 0.004 | $-0.034^{***}$ | $-0.041^{***}$ |
| | | | | | (0.004) | (0.003) | (0.004) | (0.005) | (0.005) |
| Time fixed effects | Yes | Yes | Yes | Yes | Yes | Yes | Yes | Yes | |
| Country fixed effects | | Yes | | Yes | | | Yes | Yes | |
| Activity fixed effects | | | Yes | Yes | | | | Yes | Yes |
| Country × Time fixed effects | | | | | | | | | Yes |
| Observations | 57,551 | 57,551 | 57,551 | 57,551 | 57,551 | 57,551 | 57,551 | 57,551 | 57,551 |
| $R^2$ | 0.006 | 0.021 | 0.048 | 0.058 | 0.004 | 0.008 | 0.021 | 0.061 | 0.076 |
| Within $R^2$ | 0.005 | 0.008 | 0.003 | 0.001 | 0.003 | 0.007 | 0.008 | 0.005 | 0.010 |

*Note:* $^{*}p<0.1$; $^{**}p<0.05$; $^{***}p<0.01$. Clustered (country) std. errors in parentheses.

**Table SM18. Exit from related jobs.** Joint-density linear probability models, full set (same structure as Table SM17).

| | *Dependent variable:* Exit | | | | | | | | |
|---|---|---|---|---|---|---|---|---|---|
| | (1) | (2) | (3) | (4) | (5) | (6) | (7) | (8) | (9) |
| Relatedness density | $-0.269^{***}$ | $-0.406^{***}$ | $-0.325^{***}$ | $-0.573^{***}$ | | $-0.323^{***}$ | $-0.572^{***}$ | $-0.527^{***}$ | $-0.684^{***}$ |
| | (0.061) | (0.127) | (0.074) | (0.074) | | (0.067) | (0.096) | (0.079) | (0.101) |
| Ubiquity | | | | | $-0.025^{***}$ | $-0.035^{***}$ | $-0.044^{***}$ | $0.045^{***}$ | $0.042^{***}$ |
| | | | | | (0.006) | (0.004) | (0.004) | (0.008) | (0.008) |
| Time fixed effects | Yes | Yes | Yes | Yes | Yes | Yes | Yes | Yes | |
| Country fixed effects | | Yes | | Yes | | | Yes | Yes | |
| Activity fixed effects | | | Yes | Yes | | | | Yes | Yes |
| Country × Time fixed effects | | | | | | | | | Yes |
| Observations | 34,481 | 34,481 | 34,481 | 34,481 | 34,481 | 34,481 | 34,481 | 34,481 | 34,481 |
| $R^2$ | 0.023 | 0.057 | 0.132 | 0.176 | 0.010 | 0.041 | 0.083 | 0.179 | 0.199 |
| Within $R^2$ | 0.022 | 0.006 | 0.029 | 0.009 | 0.010 | 0.041 | 0.033 | 0.012 | 0.014 |

*Note:* $^{*}p<0.1$; $^{**}p<0.05$; $^{***}p<0.01$. Clustered (country) std. errors in parentheses.

**Table SM19. Occupational and industrial relatedness on entry, full set of models.**

| | *Dependent variable:*<br>Entry | | | | | | | | | | | | |
| --- | --- | --- | --- | --- | --- | --- | --- | --- | --- | --- | --- | --- | --- |
| | (1) | (2) | (3) | (4) | (5) | (6) | (7) | (8) | (9) | (10) | (11) | (12) | (13) |
| Occupational relatedness | $0.040^{***}$ | $0.057^{***}$ | $0.048^{***}$ | $0.063^{***}$ | 0.053 | $0.048^{***}$ | $0.045^{***}$ | $0.045^{***}$ | 0.050 | 0.061 | $0.049^{***}$ | 0.056 | 0.053 |
| | (0.013) | (0.012) | (0.015) | (0.013) | (0.036) | (0.015) | (0.015) | (0.015) | (0.039) | (0.037) | (0.014) | (0.036) | (0.038) |
| Industrial relatedness | $0.136^{***}$ | $0.233^{***}$ | $0.205^{***}$ | $0.248^{***}$ | $0.210^{***}$ | $0.206^{***}$ | $0.202^{***}$ | $0.201^{***}$ | $0.206^{***}$ | $0.244^{***}$ | $0.213^{***}$ | $0.220^{***}$ | $0.216^{***}$ |
| | (0.022) | (0.034) | (0.033) | (0.038) | (0.058) | (0.033) | (0.033) | (0.032) | (0.059) | (0.062) | (0.034) | (0.059) | (0.060) |
| Ubiquity | $0.012^{***}$ | $0.010^{***}$ | $-0.027^{***}$ | $-0.027^{***}$ | $-0.027^{***}$ | $-0.026^{***}$ | $-0.026^{***}$ | $-0.026^{***}$ | $-0.026^{***}$ | $-0.026^{***}$ | $-0.027^{***}$ | $-0.027^{***}$ | $-0.026^{***}$ |
| | (0.003) | (0.003) | (0.004) | (0.004) | (0.004) | (0.004) | (0.004) | (0.004) | (0.004) | (0.004) | (0.004) | (0.004) | (0.004) |
| Occ. × Ind. | | | | | −0.014 | | | | −0.015 | 0.000 | | −0.019 | −0.020 |
| | | | | | (0.106) | | | | (0.115) | (0.115) | | (0.105) | (0.114) |
| Activity complexity (PCI) | | | | | | 0.006 | −0.000 | 0.001 | 0.001 | 0.001 | | | 0.001 |
| | | | | | | (0.004) | (0.007) | (0.006) | (0.006) | (0.006) | | | (0.006) |
| Occ. × PCI | | | | | | −0.000 | | −0.004 | −0.004 | −0.003 | | | −0.005 |
| | | | | | | (0.008) | | (0.008) | (0.009) | (0.009) | | | (0.009) |
| Ind. × PCI | | | | | | | $0.019^{*}$ | 0.021 | 0.021 | 0.017 | | | 0.021 |
| | | | | | | | (0.011) | (0.013) | (0.013) | (0.013) | | | (0.013) |
| Occ. diversity | | | | | | | | | | | $0.785^{*}$ | $0.779^{*}$ | $0.784^{*}$ |
| | | | | | | | | | | | (0.440) | (0.432) | (0.431) |
| Ind. diversity | | | | | | | | | | | $-1.221^{**}$ | $-1.221^{**}$ | $-1.218^{**}$ |
| | | | | | | | | | | | (0.472) | (0.472) | (0.470) |
| Time fixed effects | Yes | Yes | Yes | | Yes | Yes | Yes | Yes | Yes | | Yes | Yes | Yes |
| Country fixed effects | | Yes | Yes | | Yes | Yes | Yes | Yes | Yes | | Yes | Yes | Yes |
| Activity fixed effects | | | Yes | Yes | Yes | Yes | Yes | Yes | Yes | Yes | Yes | Yes | Yes |
| Country × Time fixed effects | | | | Yes | | | | | | Yes | | | |
| Observations | 57,551 | 57,551 | 57,551 | 57,551 | 57,551 | 57,551 | 57,551 | 57,551 | 57,551 | 57,551 | 57,551 | 57,551 | 57,551 |
| $R^2$ | 0.017 | 0.029 | 0.065 | 0.078 | 0.065 | 0.065 | 0.065 | 0.065 | 0.065 | 0.078 | 0.066 | 0.066 | 0.066 |
| Within $R^2$ | 0.016 | 0.015 | 0.009 | 0.012 | 0.009 | 0.009 | 0.009 | 0.010 | 0.010 | 0.012 | 0.010 | 0.010 | 0.010 |

*Note:* $^{*}p<0.1$; $^{**}p<0.05$; $^{***}p<0.01$. Clustered (country) std. errors in parentheses.

**Table SM20. Occupational and industrial relatedness on exit, full set of models.**

| | *Dependent variable:*<br>Exit | | | | | | | | | | | | |
|---|---|---|---|---|---|---|---|---|---|---|---|---|---|
| | (1) | (2) | (3) | (4) | (5) | (6) | (7) | (8) | (9) | (10) | (11) | (12) | (13) |
| Occupational relatedness | $-0.103^{***}$ | $-0.098^{***}$ | $-0.046^{**}$ | $-0.060^{***}$ | $-0.200^{**}$ | $-0.047^{**}$ | $-0.041^{**}$ | $-0.042^{**}$ | $-0.214^{***}$ | $-0.282^{***}$ | $-0.048^{**}$ | $-0.217^{**}$ | $-0.228^{***}$ |
| | (0.028) | (0.025) | (0.018) | (0.019) | (0.076) | (0.019) | (0.018) | (0.018) | (0.077) | (0.077) | (0.018) | (0.079) | (0.079) |
| Industrial relatedness | $-0.237^{***}$ | $-0.321^{***}$ | $-0.282^{***}$ | $-0.308^{***}$ | $-0.432^{***}$ | $-0.284^{***}$ | $-0.273^{***}$ | $-0.275^{***}$ | $-0.442^{***}$ | $-0.521^{***}$ | $-0.290^{***}$ | $-0.455^{***}$ | $-0.462^{***}$ |
| | (0.061) | (0.056) | (0.042) | (0.049) | (0.096) | (0.042) | (0.042) | (0.042) | (0.095) | (0.105) | (0.044) | (0.100) | (0.100) |
| Ubiquity | $-0.031^{***}$ | $-0.040^{***}$ | $0.050^{***}$ | $0.049^{***}$ | $0.050^{***}$ | $0.049^{***}$ | $0.049^{***}$ | $0.048^{***}$ | $0.048^{***}$ | $0.048^{***}$ | $0.050^{***}$ | $0.050^{***}$ | $0.049^{***}$ |
| | (0.005) | (0.004) | (0.006) | (0.006) | (0.006) | (0.005) | (0.005) | (0.005) | (0.005) | (0.005) | (0.006) | (0.006) | (0.005) |
| Occ. × Ind. | | | | | $0.315^{*}$ | | | | $0.350^{**}$ | $0.457^{**}$ | | $0.344^{*}$ | $0.374^{**}$ |
| | | | | | (0.166) | | | | (0.167) | (0.169) | | (0.172) | (0.172) |
| Activity complexity (PCI) | | | | | | 0.005 | 0.017 | 0.025 | 0.029 | 0.019 | | | 0.027 |
| | | | | | | (0.016) | (0.020) | (0.022) | (0.023) | (0.024) | | | (0.023) |
| Occ. × PCI | | | | | | −0.022 | | −0.019 | −0.027 | −0.021 | | | −0.026 |
| | | | | | | (0.023) | | (0.022) | (0.022) | (0.022) | | | (0.022) |
| Ind. × PCI | | | | | | | −0.046 | −0.043 | −0.044 | −0.031 | | | −0.040 |
| | | | | | | | (0.029) | (0.028) | (0.029) | (0.030) | | | (0.029) |
| Occ. diversity | | | | | | | | | | | −0.398 | −0.321 | −0.369 |
| | | | | | | | | | | | (0.759) | (0.817) | (0.789) |
| Ind. diversity | | | | | | | | | | | $1.412^{*}$ | $1.556^{*}$ | $1.462^{*}$ |
| | | | | | | | | | | | (0.803) | (0.804) | (0.806) |
| Time fixed effects | Yes | Yes | Yes | | Yes | Yes | Yes | Yes | Yes | | Yes | Yes | Yes |
| Country fixed effects | | Yes | Yes | | Yes | Yes | Yes | Yes | Yes | | Yes | Yes | Yes |
| Activity fixed effects | | | Yes | Yes | Yes | Yes | Yes | Yes | Yes | Yes | Yes | Yes | Yes |
| Country × Time fixed effects | | | | Yes | | | | | | Yes | | | |
| Observations | 34,481 | 34,481 | 34,481 | 34,481 | 34,481 | 34,481 | 34,481 | 34,481 | 34,481 | 34,481 | 34,481 | 34,481 | 34,481 |
| $R^2$ | 0.040 | 0.089 | 0.181 | 0.201 | 0.182 | 0.181 | 0.181 | 0.182 | 0.182 | 0.202 | 0.181 | 0.182 | 0.183 |
| Within $R^2$ | 0.040 | 0.040 | 0.015 | 0.016 | 0.016 | 0.015 | 0.016 | 0.016 | 0.017 | 0.018 | 0.016 | 0.016 | 0.017 |

*Note:* $^{*}p<0.1$; $^{**}p<0.05$; $^{***}p<0.01$. Clustered (country) std. errors in parentheses.

**Table SM21. The Occ. × Ind. interaction, entry in columns 1–4 and exit in columns 5–8.** Country, activity, and time fixed effects throughout; SE clustered by country. Columns 1 and 5 are the base specification (occupational and industrial relatedness, their interaction, and ubiquity); columns 2 and 6 add the full set of complexity ($PCI$) interactions; columns 3 and 7 add occupational and industrial diversity to the base specification instead; columns 4 and 8 include both.

| | Entry | | | | Exit | | | |
|---|---|---|---|---|---|---|---|---|
| | (1) | (2) | (3) | (4) | (5) | (6) | (7) | (8) |
| Occupational relatedness | 0.053 | 0.050 | 0.056 | 0.053 | $-0.200^{**}$ | $-0.214^{***}$ | $-0.217^{**}$ | $-0.228^{***}$ |
| | (0.036) | (0.039) | (0.036) | (0.038) | (0.076) | (0.077) | (0.079) | (0.079) |
| Industrial relatedness | $0.210^{***}$ | $0.206^{***}$ | $0.220^{***}$ | $0.216^{***}$ | $-0.432^{***}$ | $-0.442^{***}$ | $-0.455^{***}$ | $-0.462^{***}$ |
| | (0.058) | (0.059) | (0.059) | (0.060) | (0.096) | (0.095) | (0.100) | (0.100) |
| Occ. × Ind. | −0.014 | −0.015 | −0.019 | −0.020 | $0.315^{*}$ | $0.350^{**}$ | $0.344^{*}$ | $0.374^{**}$ |
| | (0.106) | (0.115) | (0.105) | (0.114) | (0.166) | (0.167) | (0.172) | (0.172) |
| Activity complexity (PCI) | | 0.001 | | 0.001 | | 0.029 | | 0.027 |
| | | (0.006) | | (0.006) | | (0.023) | | (0.023) |
| Occ. diversity | | | $0.779^{*}$ | $0.784^{*}$ | | | −0.321 | −0.369 |
| | | | (0.432) | (0.431) | | | (0.817) | (0.789) |
| Ind. diversity | | | $-1.221^{**}$ | $-1.218^{**}$ | | | $1.556^{*}$ | $1.462^{*}$ |
| | | | (0.472) | (0.470) | | | (0.804) | (0.806) |
| Ubiquity | $-0.027^{***}$ | $-0.026^{***}$ | $-0.027^{***}$ | $-0.026^{***}$ | $0.050^{***}$ | $0.048^{***}$ | $0.050^{***}$ | $0.049^{***}$ |
| | (0.004) | (0.004) | (0.004) | (0.004) | (0.006) | (0.005) | (0.006) | (0.005) |
| Occ. × PCI | | −0.004 | | −0.005 | | −0.027 | | −0.026 |
| | | (0.009) | | (0.009) | | (0.022) | | (0.022) |
| Ind. × PCI | | 0.021 | | 0.021 | | −0.044 | | −0.040 |
| | | (0.013) | | (0.013) | | (0.029) | | (0.029) |
| Country fixed effects | Yes | Yes | Yes | Yes | Yes | Yes | Yes | Yes |
| Activity fixed effects | Yes | Yes | Yes | Yes | Yes | Yes | Yes | Yes |
| Time fixed effects | Yes | Yes | Yes | Yes | Yes | Yes | Yes | Yes |
| Observations | 57,551 | 57,551 | 57,551 | 57,551 | 34,481 | 34,481 | 34,481 | 34,481 |
| $R^2$ | 0.065 | 0.065 | 0.066 | 0.066 | 0.182 | 0.182 | 0.182 | 0.183 |
| Within $R^2$ | 0.009 | 0.010 | 0.010 | 0.010 | 0.016 | 0.017 | 0.016 | 0.017 |

*Note:* $^{*}p<0.1$; $^{**}p<0.05$; $^{***}p<0.01$. Clustered (country) std. errors in parentheses.

## SM3.2. Longer transition windows

We redefine entry and exit by comparing specialization status two years apart ($t-2$ to $t$) and three years apart ($t-3$ to $t$), without restricting the status in the intervening years. All other variables are the same as in the main analysis. The 2018–2024 panel provides five two-year and four three-year windows, compared with six one-year windows, so longer windows reduce the number of observations. Tables SM22 and SM23 use the six all-jobs specifications of Table 4 (columns 1–3 and 6–8). Tables SM24–SM33 give the corresponding estimates for the models with alternative fixed effects (Tables SM17–SM21).

**Table SM22. Two-year-gap transitions: entry into, and exit from, related jobs, comparing specialization status two years apart (same three-specification structure as Table 4).**

| | Entry | | | Exit | | |
|---|---|---|---|---|---|---|
| | (1) | (2) | (3) | (4) | (5) | (6) |
| Relatedness density | $0.476^{***}$ | | | $-0.659^{***}$ | | |
| | (0.080) | | | (0.123) | | |
| Occupational relatedness | | $0.093^{***}$ | $0.085^{**}$ | | $-0.137^{***}$ | 0.021 |
| | | (0.015) | (0.031) | | (0.034) | (0.086) |
| Industrial relatedness | | $0.293^{***}$ | $0.285^{***}$ | | $-0.393^{***}$ | $-0.242^{**}$ |
| | | (0.040) | (0.055) | | (0.066) | (0.110) |
| Occ. × Ind. | | | 0.023 | | | −0.296 |
| | | | (0.108) | | | (0.188) |
| Ubiquity | 0.006 | $0.015^{***}$ | $0.015^{***}$ | $-0.057^{***}$ | $-0.054^{***}$ | $-0.053^{***}$ |
| | (0.005) | (0.005) | (0.005) | (0.005) | (0.006) | (0.006) |
| Country fixed effects | Yes | Yes | Yes | Yes | Yes | Yes |
| Time fixed effects | Yes | Yes | Yes | Yes | Yes | Yes |
| Observations | 47,458 | 47,458 | 47,458 | 28,255 | 28,255 | 28,255 |
| $R^2$ | 0.032 | 0.041 | 0.041 | 0.100 | 0.110 | 0.110 |
| Within $R^2$ | 0.012 | 0.021 | 0.021 | 0.042 | 0.052 | 0.053 |

*Note:* $^{*}p<0.1$; $^{**}p<0.05$; $^{***}p<0.01$. Clustered (country) std. errors in parentheses.

**Table SM23. Three-year-gap transitions: entry into, and exit from, related jobs, comparing specialization status three years apart (same three-specification structure as Table 4).**

| | Entry | | | Exit | | |
|---|---|---|---|---|---|---|
| | (1) | (2) | (3) | (4) | (5) | (6) |
| Relatedness density | $0.545^{***}$ | | | $-0.677^{***}$ | | |
| | (0.093) | | | (0.135) | | |
| Occupational relatedness | | $0.102^{***}$ | $0.103^{***}$ | | $-0.158^{***}$ | 0.043 |
| | | (0.018) | (0.035) | | (0.043) | (0.112) |
| Industrial relatedness | | $0.314^{***}$ | $0.315^{***}$ | | $-0.409^{***}$ | −0.218 |
| | | (0.040) | (0.057) | | (0.069) | (0.133) |
| Occ. × Ind. | | | −0.002 | | | −0.374 |
| | | | (0.122) | | | (0.240) |
| Ubiquity | 0.006 | $0.016^{***}$ | $0.016^{***}$ | $-0.060^{***}$ | $-0.057^{***}$ | $-0.056^{***}$ |
| | (0.006) | (0.005) | (0.005) | (0.006) | (0.007) | (0.007) |
| Country fixed effects | Yes | Yes | Yes | Yes | Yes | Yes |
| Time fixed effects | Yes | Yes | Yes | Yes | Yes | Yes |
| Observations | 37,780 | 37,780 | 37,780 | 22,480 | 22,480 | 22,480 |
| $R^2$ | 0.034 | 0.043 | 0.043 | 0.109 | 0.121 | 0.122 |
| Within $R^2$ | 0.013 | 0.022 | 0.022 | 0.043 | 0.056 | 0.057 |

*Note:* $^{*}p<0.1$; $^{**}p<0.05$; $^{***}p<0.01$. Clustered (country) std. errors in parentheses.

**Table SM24. Entry into related jobs, two-year gap.** Joint-density linear probability models, full set (same structure as Table SM17).

| | *Dependent variable:* Entry | | | | | | | | |
|---|---|---|---|---|---|---|---|---|---|
| | (1) | (2) | (3) | (4) | (5) | (6) | (7) | (8) | (9) |
| Relatedness density | $0.177^{***}$ | $0.540^{***}$ | $0.140^{***}$ | $0.296^{***}$ | | $0.165^{***}$ | $0.476^{***}$ | $0.377^{***}$ | $0.689^{***}$ |
| | (0.034) | (0.062) | (0.035) | (0.093) | | (0.034) | (0.080) | (0.099) | (0.082) |
| Ubiquity | | | | | $0.014^{***}$ | $0.012^{**}$ | 0.006 | $-0.043^{***}$ | $-0.051^{***}$ |
| | | | | | (0.005) | (0.005) | (0.005) | (0.006) | (0.007) |
| Time fixed effects | Yes | Yes | Yes | Yes | Yes | Yes | Yes | Yes | |
| Country fixed effects | | Yes | | Yes | | | Yes | Yes | |
| Activity fixed effects | | | Yes | Yes | | | | Yes | Yes |
| Country × Time fixed effects | | | | | | | | | Yes |
| Observations | 47,458 | 47,458 | 47,458 | 47,458 | 47,458 | 47,458 | 47,458 | 47,458 | 47,458 |
| $R^2$ | 0.009 | 0.031 | 0.061 | 0.077 | 0.005 | 0.011 | 0.032 | 0.080 | 0.093 |
| Within $R^2$ | 0.008 | 0.011 | 0.004 | 0.002 | 0.004 | 0.010 | 0.012 | 0.006 | 0.012 |

*Note:* $^{*}p<0.1$; $^{**}p<0.05$; $^{***}p<0.01$. Clustered (country) std. errors in parentheses.

**Table SM25. Exit from related jobs, two-year gap.** Joint-density linear probability models, full set (same structure as Table SM17).

| | *Dependent variable:* Exit | | | | | | | | |
| --- | --- | --- | --- | --- | --- | --- | --- | --- | --- |
| | (1) | (2) | (3) | (4) | (5) | (6) | (7) | (8) | (9) |
| Relatedness density | $-0.304^{***}$ | $-0.434^{***}$ | $-0.370^{***}$ | $-0.690^{***}$ | | $-0.375^{***}$ | $-0.659^{***}$ | $-0.632^{***}$ | $-0.996^{***}$ |
| | (0.068) | (0.150) | (0.087) | (0.107) | | (0.079) | (0.123) | (0.108) | (0.128) |
| Ubiquity | | | | | $-0.034^{***}$ | $-0.046^{***}$ | $-0.057^{***}$ | $0.059^{***}$ | $0.053^{***}$ |
| | | | | | (0.008) | (0.006) | (0.005) | (0.009) | (0.009) |
| Time fixed effects | Yes | Yes | Yes | Yes | Yes | Yes | Yes | Yes | |
| Country fixed effects | | Yes | | Yes | | | Yes | Yes | |
| Activity fixed effects | | | Yes | Yes | | | | Yes | Yes |
| Country × Time fixed effects | | | | | | | | | Yes |
| Observations | 28,255 | 28,255 | 28,255 | 28,255 | 28,255 | 28,255 | 28,255 | 28,255 | 28,255 |
| $R^2$ | 0.023 | 0.066 | 0.160 | 0.216 | 0.014 | 0.046 | 0.100 | 0.220 | 0.238 |
| Within $R^2$ | 0.022 | 0.005 | 0.030 | 0.009 | 0.013 | 0.046 | 0.042 | 0.014 | 0.020 |

*Note:* $^{*}p<0.1$; $^{**}p<0.05$; $^{***}p<0.01$. Clustered (country) std. errors in parentheses.

**Table SM26. Entry into related jobs, three-year gap.** Joint-density linear probability models, full set (same structure as Table SM17).

| | *Dependent variable:* Entry | | | | | | | | |
|---|---|---|---|---|---|---|---|---|---|
| | (1) | (2) | (3) | (4) | (5) | (6) | (7) | (8) | (9) |
| Relatedness density | $0.184^{***}$ | $0.605^{***}$ | $0.146^{***}$ | $0.371^{***}$ | | $0.173^{***}$ | $0.545^{***}$ | $0.438^{***}$ | $0.767^{***}$ |
| | (0.041) | (0.073) | (0.041) | (0.100) | | (0.041) | (0.093) | (0.107) | (0.087) |
| Ubiquity | | | | | $0.015^{***}$ | $0.013^{**}$ | 0.006 | $-0.038^{***}$ | $-0.046^{***}$ |
| | | | | | (0.005) | (0.005) | (0.006) | (0.006) | (0.007) |
| Time fixed effects | Yes | Yes | Yes | Yes | Yes | Yes | Yes | Yes | |
| Country fixed effects | | Yes | | Yes | | | Yes | Yes | |
| Activity fixed effects | | | Yes | Yes | | | | Yes | Yes |
| Country × Time fixed effects | | | | | | | | | Yes |
| Observations | 37,780 | 37,780 | 37,780 | 37,780 | 37,780 | 37,780 | 37,780 | 37,780 | 37,780 |
| $R^2$ | 0.008 | 0.033 | 0.067 | 0.083 | 0.005 | 0.011 | 0.034 | 0.086 | 0.098 |
| Within $R^2$ | 0.008 | 0.013 | 0.004 | 0.003 | 0.004 | 0.011 | 0.013 | 0.006 | 0.012 |

*Note:* $^{*}p<0.1$; $^{**}p<0.05$; $^{***}p<0.01$. Clustered (country) std. errors in parentheses.

**Table SM27. Exit from related jobs, three-year gap.** Joint-density linear probability models, full set (same structure as Table SM17).

| | *Dependent variable:* Exit | | | | | | | | |
|---|---|---|---|---|---|---|---|---|---|
| | (1) | (2) | (3) | (4) | (5) | (6) | (7) | (8) | (9) |
| Relatedness density | $-0.270^{***}$ | $-0.440^{**}$ | $-0.337^{***}$ | $-0.666^{***}$ | | $-0.343^{***}$ | $-0.677^{***}$ | $-0.607^{***}$ | $-1.115^{***}$ |
| | (0.081) | (0.162) | (0.106) | (0.122) | | (0.093) | (0.135) | (0.123) | (0.154) |
| Ubiquity | | | | | $-0.036^{***}$ | $-0.047^{***}$ | $-0.060^{***}$ | $0.059^{***}$ | $0.052^{***}$ |
| | | | | | (0.008) | (0.006) | (0.006) | (0.010) | (0.010) |
| Time fixed effects | Yes | Yes | Yes | Yes | Yes | Yes | Yes | Yes | |
| Country fixed effects | | Yes | | Yes | | | Yes | Yes | |
| Activity fixed effects | | | Yes | Yes | | | | Yes | Yes |
| Country × Time fixed effects | | | | | | | | | Yes |
| Observations | 22,480 | 22,480 | 22,480 | 22,480 | 22,480 | 22,480 | 22,480 | 22,480 | 22,480 |
| $R^2$ | 0.017 | 0.073 | 0.170 | 0.238 | 0.015 | 0.040 | 0.109 | 0.242 | 0.261 |
| Within $R^2$ | 0.017 | 0.005 | 0.024 | 0.008 | 0.014 | 0.040 | 0.043 | 0.012 | 0.022 |

*Note:* $^{*}p<0.1$; $^{**}p<0.05$; $^{***}p<0.01$. Clustered (country) std. errors in parentheses.

**Table SM28. Occupational and industrial relatedness on entry, two-year gap, full set of models (same structure as Table SM19).**

| | *Dependent variable:* Entry | | | | | | | | | | | | |
|---|---|---|---|---|---|---|---|---|---|---|---|---|---|
| | (1) | (2) | (3) | (4) | (5) | (6) | (7) | (8) | (9) | (10) | (11) | (12) | (13) |
| Occupational relatedness | $0.071^{***}$ | $0.093^{***}$ | $0.086^{***}$ | $0.097^{***}$ | 0.067 | $0.086^{***}$ | $0.082^{***}$ | $0.082^{***}$ | 0.056 | 0.056 | $0.087^{***}$ | 0.069 | 0.058 |
| | (0.016) | (0.015) | (0.018) | (0.018) | (0.042) | (0.018) | (0.018) | (0.018) | (0.043) | (0.043) | (0.018) | (0.043) | (0.043) |
| Industrial relatedness | $0.177^{***}$ | $0.293^{***}$ | $0.255^{***}$ | $0.316^{***}$ | $0.236^{***}$ | $0.257^{***}$ | $0.250^{***}$ | $0.251^{***}$ | $0.225^{***}$ | $0.275^{***}$ | $0.263^{***}$ | $0.245^{***}$ | $0.233^{***}$ |
| | (0.029) | (0.040) | (0.034) | (0.047) | (0.063) | (0.034) | (0.033) | (0.033) | (0.064) | (0.073) | (0.035) | (0.065) | (0.066) |
| Ubiquity | $0.017^{***}$ | $0.015^{***}$ | $-0.034^{***}$ | $-0.034^{***}$ | $-0.033^{***}$ | $-0.033^{***}$ | $-0.033^{***}$ | $-0.033^{***}$ | $-0.033^{***}$ | $-0.033^{***}$ | $-0.033^{***}$ | $-0.033^{***}$ | $-0.033^{***}$ |
| | (0.005) | (0.005) | (0.004) | (0.004) | (0.004) | (0.005) | (0.005) | (0.005) | (0.005) | (0.005) | (0.004) | (0.004) | (0.005) |
| Occ. × Ind. | | | | | 0.054 | | | | 0.074 | 0.105 | | 0.050 | 0.070 |
| | | | | | (0.126) | | | | (0.131) | (0.132) | | (0.127) | (0.132) |
| Activity complexity (PCI) | | | | | | 0.001 | −0.005 | −0.006 | −0.007 | −0.007 | | | −0.007 |
| | | | | | | (0.006) | (0.009) | (0.009) | (0.008) | (0.008) | | | (0.008) |
| Occ. × PCI | | | | | | 0.009 | | 0.004 | 0.006 | 0.007 | | | 0.005 |
| | | | | | | (0.009) | | (0.010) | (0.010) | (0.010) | | | (0.010) |
| Ind. × PCI | | | | | | | $0.029^{*}$ | $0.027^{*}$ | $0.027^{*}$ | 0.025 | | | $0.027^{*}$ |
| | | | | | | | (0.015) | (0.015) | (0.015) | (0.015) | | | (0.016) |
| Occ. diversity | | | | | | | | | | | $1.159^{**}$ | $1.174^{**}$ | $1.181^{**}$ |
| | | | | | | | | | | | (0.471) | (0.456) | (0.454) |
| Ind. diversity | | | | | | | | | | | $-1.603^{**}$ | $-1.601^{**}$ | $-1.598^{**}$ |
| | | | | | | | | | | | (0.637) | (0.637) | (0.636) |
| Time fixed effects | Yes | Yes | Yes | | Yes | Yes | Yes | Yes | Yes | | Yes | Yes | Yes |
| Country fixed effects | | Yes | Yes | | Yes | Yes | Yes | Yes | Yes | | Yes | Yes | Yes |
| Activity fixed effects | | | Yes | Yes | Yes | Yes | Yes | Yes | Yes | Yes | Yes | Yes | Yes |
| Country × Time fixed effects | | | | Yes | | | | | | Yes | | | |
| Observations | 47,458 | 47,458 | 47,458 | 47,458 | 47,458 | 47,458 | 47,458 | 47,458 | 47,458 | 47,458 | 47,458 | 47,458 | 47,458 |
| $R^2$ | 0.024 | 0.041 | 0.085 | 0.096 | 0.085 | 0.085 | 0.086 | 0.086 | 0.086 | 0.096 | 0.086 | 0.086 | 0.087 |
| Within $R^2$ | 0.023 | 0.021 | 0.012 | 0.015 | 0.012 | 0.012 | 0.012 | 0.012 | 0.012 | 0.015 | 0.013 | 0.013 | 0.013 |

*Note:* $^{*}p<0.1$; $^{**}p<0.05$; $^{***}p<0.01$. Clustered (country) std. errors in parentheses.

**Table SM29. Occupational and industrial relatedness on exit, two-year gap, full set of models (same structure as Table SM19).**

| | *Dependent variable:* Exit | | | | | | | | | | | | |
| --- | --- | --- | --- | --- | --- | --- | --- | --- | --- | --- | --- | --- | --- |
| | (1) | (2) | (3) | (4) | (5) | (6) | (7) | (8) | (9) | (10) | (11) | (12) | (13) |
| Occupational relatedness | $-0.134^{***}$ | $-0.137^{***}$ | $-0.071^{***}$ | $-0.082^{***}$ | $-0.207^{**}$ | $-0.071^{***}$ | $-0.061^{**}$ | $-0.062^{**}$ | $-0.209^{**}$ | $-0.265^{**}$ | $-0.076^{***}$ | $-0.250^{**}$ | $-0.248^{**}$ |
| | (0.033) | (0.034) | (0.024) | (0.025) | (0.098) | (0.024) | (0.022) | (0.023) | (0.096) | (0.106) | (0.024) | (0.100) | (0.098) |
| Industrial relatedness | $-0.258^{***}$ | $-0.393^{***}$ | $-0.338^{***}$ | $-0.415^{***}$ | $-0.470^{***}$ | $-0.339^{***}$ | $-0.320^{***}$ | $-0.320^{***}$ | $-0.463^{***}$ | $-0.586^{***}$ | $-0.353^{***}$ | $-0.522^{***}$ | $-0.510^{***}$ |
| | (0.072) | (0.066) | (0.051) | (0.064) | (0.126) | (0.051) | (0.053) | (0.052) | (0.125) | (0.141) | (0.053) | (0.129) | (0.129) |
| Ubiquity | $-0.040^{***}$ | $-0.054^{***}$ | $0.064^{***}$ | $0.063^{***}$ | $0.064^{***}$ | $0.064^{***}$ | $0.063^{***}$ | $0.063^{***}$ | $0.063^{***}$ | $0.062^{***}$ | $0.064^{***}$ | $0.064^{***}$ | $0.063^{***}$ |
| | (0.007) | (0.006) | (0.007) | (0.006) | (0.007) | (0.006) | (0.006) | (0.006) | (0.006) | (0.006) | (0.006) | (0.006) | (0.006) |
| Occ. × Ind. | | | | | 0.279 | | | | 0.301 | 0.383 | | 0.354 | 0.367 |
| | | | | | (0.224) | | | | (0.219) | (0.240) | | (0.226) | (0.222) |
| Activity complexity (PCI) | | | | | | 0.001 | 0.038 | 0.040 | 0.044 | 0.027 | | | 0.039 |
| | | | | | | (0.020) | (0.026) | (0.027) | (0.028) | (0.030) | | | (0.029) |
| Occ. × PCI | | | | | | −0.010 | | −0.005 | −0.011 | −0.010 | | | −0.007 |
| | | | | | | (0.024) | | (0.022) | (0.021) | (0.021) | | | (0.021) |
| Ind. × PCI | | | | | | | $-0.085^{**}$ | $-0.084^{**}$ | $-0.085^{**}$ | −0.054 | | | $-0.078^{**}$ |
| | | | | | | | (0.033) | (0.033) | (0.033) | (0.034) | | | (0.034) |
| Occ. diversity | | | | | | | | | | | 1.465 | 1.542 | 1.496 |
| | | | | | | | | | | | (1.034) | (1.061) | (1.043) |
| Ind. diversity | | | | | | | | | | | 1.610 | 1.785 | 1.664 |
| | | | | | | | | | | | (1.151) | (1.173) | (1.161) |
| Time fixed effects | Yes | Yes | Yes | | Yes | Yes | Yes | Yes | Yes | | Yes | Yes | Yes |
| Country fixed effects | | Yes | Yes | | Yes | Yes | Yes | Yes | Yes | | Yes | Yes | Yes |
| Activity fixed effects | | | Yes | Yes | Yes | Yes | Yes | Yes | Yes | Yes | Yes | Yes | Yes |
| Country × Time fixed effects | | | | Yes | | | | | | Yes | | | |
| Observations | 28,255 | 28,255 | 28,255 | 28,255 | 28,255 | 28,255 | 28,255 | 28,255 | 28,255 | 28,255 | 28,255 | 28,255 | 28,255 |
| $R^2$ | 0.045 | 0.110 | 0.223 | 0.239 | 0.223 | 0.223 | 0.224 | 0.224 | 0.224 | 0.240 | 0.224 | 0.225 | 0.226 |
| Within $R^2$ | 0.044 | 0.052 | 0.018 | 0.022 | 0.018 | 0.018 | 0.019 | 0.019 | 0.020 | 0.024 | 0.020 | 0.021 | 0.022 |

*Note:* $^{*}p<0.1$; $^{**}p<0.05$; $^{***}p<0.01$. Clustered (country) std. errors in parentheses.

**Table SM30. Occupational and industrial relatedness on entry, three-year gap, full set of models (same structure as Table SM19).**

| | *Dependent variable:* Entry | | | | | | | | | | | | |
|---|---|---|---|---|---|---|---|---|---|---|---|---|---|
| | (1) | (2) | (3) | (4) | (5) | (6) | (7) | (8) | (9) | (10) | (11) | (12) | (13) |
| Occupational relatedness | $0.075^{***}$ | $0.102^{***}$ | $0.095^{***}$ | $0.110^{***}$ | $0.078^{*}$ | $0.095^{***}$ | $0.090^{***}$ | $0.089^{***}$ | 0.072 | $0.087^{*}$ | $0.099^{***}$ | $0.090^{*}$ | $0.084^{*}$ |
| | (0.019) | (0.018) | (0.023) | (0.022) | (0.046) | (0.023) | (0.024) | (0.024) | (0.047) | (0.047) | (0.022) | (0.045) | (0.047) |
| Industrial relatedness | $0.181^{***}$ | $0.314^{***}$ | $0.274^{***}$ | $0.330^{***}$ | $0.257^{***}$ | $0.274^{***}$ | $0.267^{***}$ | $0.266^{***}$ | $0.249^{***}$ | $0.306^{***}$ | $0.284^{***}$ | $0.275^{***}$ | $0.268^{***}$ |
| | (0.033) | (0.040) | (0.032) | (0.044) | (0.064) | (0.032) | (0.032) | (0.033) | (0.066) | (0.073) | (0.033) | (0.066) | (0.068) |
| Ubiquity | $0.018^{***}$ | $0.016^{***}$ | $-0.027^{***}$ | $-0.027^{***}$ | $-0.027^{***}$ | $-0.027^{***}$ | $-0.027^{***}$ | $-0.027^{***}$ | $-0.027^{***}$ | $-0.027^{***}$ | $-0.027^{***}$ | $-0.027^{***}$ | $-0.027^{***}$ |
| | (0.005) | (0.005) | (0.005) | (0.005) | (0.005) | (0.005) | (0.005) | (0.005) | (0.005) | (0.005) | (0.005) | (0.005) | (0.005) |
| Occ. × Ind. | | | | | 0.047 | | | | 0.048 | 0.051 | | 0.024 | 0.025 |
| | | | | | (0.139) | | | | (0.149) | (0.146) | | (0.139) | (0.149) |
| Activity complexity (PCI) | | | | | | 0.004 | −0.007 | −0.006 | −0.006 | −0.005 | | | −0.006 |
| | | | | | | (0.007) | (0.009) | (0.009) | (0.009) | (0.009) | | | (0.009) |
| Occ. × PCI | | | | | | 0.002 | | −0.006 | −0.004 | −0.003 | | | −0.005 |
| | | | | | | (0.011) | | (0.012) | (0.013) | (0.013) | | | (0.013) |
| Ind. × PCI | | | | | | | $0.036^{*}$ | $0.038^{**}$ | $0.038^{**}$ | $0.035^{*}$ | | | $0.038^{*}$ |
| | | | | | | | (0.018) | (0.019) | (0.019) | (0.018) | | | (0.019) |
| Occ. diversity | | | | | | | | | | | $1.407^{*}$ | $1.412^{*}$ | $1.413^{*}$ |
| | | | | | | | | | | | (0.698) | (0.694) | (0.690) |
| Ind. diversity | | | | | | | | | | | $-2.144^{***}$ | $-2.141^{***}$ | $-2.138^{***}$ |
| | | | | | | | | | | | (0.701) | (0.702) | (0.697) |
| Time fixed effects | Yes | Yes | Yes | | Yes | Yes | Yes | Yes | Yes | | Yes | Yes | Yes |
| Country fixed effects | | Yes | Yes | | Yes | Yes | Yes | Yes | Yes | | Yes | Yes | Yes |
| Activity fixed effects | | | Yes | Yes | Yes | Yes | Yes | Yes | Yes | Yes | Yes | Yes | Yes |
| Country × Time fixed effects | | | | Yes | | | | | | Yes | | | |
| Observations | 37,780 | 37,780 | 37,780 | 37,780 | 37,780 | 37,780 | 37,780 | 37,780 | 37,780 | 37,780 | 37,780 | 37,780 | 37,780 |
| $R^2$ | 0.024 | 0.043 | 0.091 | 0.101 | 0.091 | 0.091 | 0.091 | 0.091 | 0.091 | 0.101 | 0.092 | 0.092 | 0.093 |
| Within $R^2$ | 0.023 | 0.022 | 0.012 | 0.015 | 0.012 | 0.012 | 0.012 | 0.012 | 0.012 | 0.015 | 0.013 | 0.013 | 0.014 |

*Note:* $^{*}p<0.1$; $^{**}p<0.05$; $^{***}p<0.01$. Clustered (country) std. errors in parentheses.

**Table SM31. Occupational and industrial relatedness on exit, three-year gap, full set of models (same structure as Table SM19).**

| | *Dependent variable:* Exit | | | | | | | | | | | | |
|---|---|---|---|---|---|---|---|---|---|---|---|---|---|
| | (1) | (2) | (3) | (4) | (5) | (6) | (7) | (8) | (9) | (10) | (11) | (12) | (13) |
| Occupational relatedness | $-0.156^{***}$ | $-0.158^{***}$ | $-0.091^{***}$ | $-0.102^{***}$ | $-0.193$ | $-0.094^{***}$ | $-0.079^{***}$ | $-0.083^{***}$ | $-0.216$ | $-0.251^{*}$ | $-0.095^{***}$ | $-0.223$ | $-0.241^{*}$ |
| | (0.039) | (0.043) | (0.030) | (0.031) | (0.131) | (0.031) | (0.028) | (0.029) | (0.132) | (0.133) | (0.031) | (0.134) | (0.134) |
| Industrial relatedness | $-0.225^{***}$ | $-0.409^{***}$ | $-0.336^{***}$ | $-0.398^{***}$ | $-0.434^{**}$ | $-0.341^{***}$ | $-0.314^{***}$ | $-0.319^{***}$ | $-0.447^{***}$ | $-0.533^{***}$ | $-0.347^{***}$ | $-0.470^{***}$ | $-0.478^{***}$ |
| | (0.080) | (0.069) | (0.053) | (0.064) | (0.158) | (0.053) | (0.054) | (0.054) | (0.160) | (0.163) | (0.055) | (0.161) | (0.164) |
| Ubiquity | $-0.042^{***}$ | $-0.057^{***}$ | $0.064^{***}$ | $0.064^{***}$ | $0.064^{***}$ | $0.064^{***}$ | $0.062^{***}$ | $0.062^{***}$ | $0.062^{***}$ | $0.062^{***}$ | $0.064^{***}$ | $0.064^{***}$ | $0.062^{***}$ |
| | (0.008) | (0.007) | (0.008) | (0.008) | (0.008) | (0.007) | (0.007) | (0.007) | (0.007) | (0.007) | (0.008) | (0.008) | (0.007) |
| Occ. × Ind. | | | | | 0.206 | | | | 0.270 | 0.317 | | 0.259 | 0.311 |
| | | | | | (0.295) | | | | (0.295) | (0.298) | | (0.299) | (0.299) |
| Activity complexity (PCI) | | | | | | 0.019 | 0.046 | $0.064^{**}$ | $0.067^{**}$ | $0.056^{*}$ | | | $0.063^{**}$ |
| | | | | | | (0.018) | (0.029) | (0.029) | (0.029) | (0.031) | | | (0.030) |
| Occ. × PCI | | | | | | $-0.049^{*}$ | | $-0.042^{*}$ | $-0.048^{*}$ | $-0.045^{*}$ | | | $-0.044^{*}$ |
| | | | | | | (0.027) | | (0.025) | (0.024) | (0.024) | | | (0.024) |
| Ind. × PCI | | | | | | | $-0.101^{**}$ | $-0.096^{**}$ | $-0.097^{**}$ | $-0.078^{*}$ | | | $-0.091^{**}$ |
| | | | | | | | (0.040) | (0.038) | (0.039) | (0.040) | | | (0.039) |
| Occ. diversity | | | | | | | | | | | 1.057 | 1.035 | 0.983 |
| | | | | | | | | | | | (1.131) | (1.158) | (1.133) |
| Ind. diversity | | | | | | | | | | | 1.481 | 1.655 | 1.415 |
| | | | | | | | | | | | (1.360) | (1.387) | (1.369) |
| Time fixed effects | Yes | Yes | Yes | | Yes | Yes | Yes | Yes | Yes | | Yes | Yes | Yes |
| Country fixed effects | | Yes | Yes | | Yes | Yes | Yes | Yes | Yes | | Yes | Yes | Yes |
| Activity fixed effects | | | Yes | Yes | Yes | Yes | Yes | Yes | Yes | Yes | Yes | Yes | Yes |
| Country × Time fixed effects | | | | Yes | | | | | | Yes | | | |
| Observations | 22,480 | 22,480 | 22,480 | 22,480 | 22,480 | 22,480 | 22,480 | 22,480 | 22,480 | 22,480 | 22,480 | 22,480 | 22,480 |
| $R^2$ | 0.043 | 0.121 | 0.246 | 0.260 | 0.246 | 0.246 | 0.247 | 0.247 | 0.248 | 0.262 | 0.247 | 0.247 | 0.248 |
| Within $R^2$ | 0.043 | 0.056 | 0.018 | 0.021 | 0.018 | 0.018 | 0.019 | 0.020 | 0.020 | 0.023 | 0.019 | 0.019 | 0.021 |

*Note:* $^{*}p<0.1$; $^{**}p<0.05$; $^{***}p<0.01$. Clustered (country) std. errors in parentheses.

**Table SM32. The Occ. × Ind. interaction at a two-year gap (same structure as Table SM21).**

| | Entry | | | | Exit | | | |
|---|---|---|---|---|---|---|---|---|
| | (1) | (2) | (3) | (4) | (5) | (6) | (7) | (8) |
| Occupational relatedness | 0.067 | 0.056 | 0.069 | 0.058 | $-0.207^{**}$ | $-0.209^{**}$ | $-0.250^{**}$ | $-0.248^{**}$ |
| | (0.042) | (0.043) | (0.043) | (0.043) | (0.098) | (0.096) | (0.100) | (0.098) |
| Industrial relatedness | $0.236^{***}$ | $0.225^{***}$ | $0.245^{***}$ | $0.233^{***}$ | $-0.470^{***}$ | $-0.463^{***}$ | $-0.522^{***}$ | $-0.510^{***}$ |
| | (0.063) | (0.064) | (0.065) | (0.066) | (0.126) | (0.125) | (0.129) | (0.129) |
| Occ. × Ind. | 0.054 | 0.074 | 0.050 | 0.070 | 0.279 | 0.301 | 0.354 | 0.367 |
| | (0.126) | (0.131) | (0.127) | (0.132) | (0.224) | (0.219) | (0.226) | (0.222) |
| Activity complexity (PCI) | | −0.007 | | −0.007 | | 0.044 | | 0.039 |
| | | (0.008) | | (0.008) | | (0.028) | | (0.029) |
| Occ. diversity | | | $1.174^{**}$ | $1.181^{**}$ | | | 1.542 | 1.496 |
| | | | (0.456) | (0.454) | | | (1.061) | (1.043) |
| Ind. diversity | | | $-1.601^{**}$ | $-1.598^{**}$ | | | 1.785 | 1.664 |
| | | | (0.637) | (0.636) | | | (1.173) | (1.161) |
| Ubiquity | $-0.033^{***}$ | $-0.033^{***}$ | $-0.033^{***}$ | $-0.033^{***}$ | $0.064^{***}$ | $0.063^{***}$ | $0.064^{***}$ | $0.063^{***}$ |
| | (0.004) | (0.005) | (0.004) | (0.005) | (0.007) | (0.006) | (0.006) | (0.006) |
| Occ. × PCI | | 0.006 | | 0.005 | | −0.011 | | −0.007 |
| | | (0.010) | | (0.010) | | (0.021) | | (0.021) |
| Ind. × PCI | | $0.027^{*}$ | | $0.027^{*}$ | | $-0.085^{**}$ | | $-0.078^{**}$ |
| | | (0.015) | | (0.016) | | (0.033) | | (0.034) |
| Country fixed effects | Yes | Yes | Yes | Yes | Yes | Yes | Yes | Yes |
| Activity fixed effects | Yes | Yes | Yes | Yes | Yes | Yes | Yes | Yes |
| Time fixed effects | Yes | Yes | Yes | Yes | Yes | Yes | Yes | Yes |
| Observations | 47,458 | 47,458 | 47,458 | 47,458 | 28,255 | 28,255 | 28,255 | 28,255 |
| $R^2$ | 0.085 | 0.086 | 0.086 | 0.087 | 0.223 | 0.224 | 0.225 | 0.226 |
| Within $R^2$ | 0.012 | 0.012 | 0.013 | 0.013 | 0.018 | 0.020 | 0.021 | 0.022 |

*Note:* $^{*}p<0.1$; $^{**}p<0.05$; $^{***}p<0.01$. Clustered (country) std. errors in parentheses.

**Table SM33. The Occ. × Ind. interaction at a three-year gap (same structure as Table SM21).**

| | Entry | | | | Exit | | | |
|---|---|---|---|---|---|---|---|---|
| | (1) | (2) | (3) | (4) | (5) | (6) | (7) | (8) |
| Occupational relatedness | $0.078^{*}$ | 0.072 | $0.090^{*}$ | $0.084^{*}$ | −0.193 | −0.216 | −0.223 | $−0.241^{*}$ |
| | (0.046) | (0.047) | (0.045) | (0.047) | (0.131) | (0.132) | (0.134) | (0.134) |
| Industrial relatedness | $0.257^{***}$ | $0.249^{***}$ | $0.275^{***}$ | $0.268^{***}$ | $−0.434^{**}$ | $−0.447^{***}$ | $−0.470^{***}$ | $−0.478^{***}$ |
| | (0.064) | (0.066) | (0.066) | (0.068) | (0.158) | (0.160) | (0.161) | (0.164) |
| Occ. × Ind. | 0.047 | 0.048 | 0.024 | 0.025 | 0.206 | 0.270 | 0.259 | 0.311 |
| | (0.139) | (0.149) | (0.139) | (0.149) | (0.295) | (0.295) | (0.299) | (0.299) |
| Activity complexity (PCI) | | −0.006 | | −0.006 | | $0.067^{**}$ | | $0.063^{**}$ |
| | | (0.009) | | (0.009) | | (0.029) | | (0.030) |
| Occ. diversity | | | $1.412^{*}$ | $1.413^{*}$ | | | 1.035 | 0.983 |
| | | | (0.694) | (0.690) | | | (1.158) | (1.133) |
| Ind. diversity | | | $−2.141^{***}$ | $−2.138^{***}$ | | | 1.655 | 1.415 |
| | | | (0.702) | (0.697) | | | (1.387) | (1.369) |
| Ubiquity | $−0.027^{***}$ | $−0.027^{***}$ | $−0.027^{***}$ | $−0.027^{***}$ | $0.064^{***}$ | $0.062^{***}$ | $0.064^{***}$ | $0.062^{***}$ |
| | (0.005) | (0.005) | (0.005) | (0.005) | (0.008) | (0.007) | (0.008) | (0.007) |
| Occ. × PCI | | −0.004 | | −0.005 | | $−0.048^{*}$ | | $−0.044^{*}$ |
| | | (0.013) | | (0.013) | | (0.024) | | (0.024) |
| Ind. × PCI | | $0.038^{**}$ | | $0.038^{*}$ | | $−0.097^{**}$ | | $−0.091^{**}$ |
| | | (0.019) | | (0.019) | | (0.039) | | (0.039) |
| Country fixed effects | Yes | Yes | Yes | Yes | Yes | Yes | Yes | Yes |
| Activity fixed effects | Yes | Yes | Yes | Yes | Yes | Yes | Yes | Yes |
| Time fixed effects | Yes | Yes | Yes | Yes | Yes | Yes | Yes | Yes |
| Observations | 37,780 | 37,780 | 37,780 | 37,780 | 22,480 | 22,480 | 22,480 | 22,480 |
| $R^2$ | 0.091 | 0.091 | 0.092 | 0.093 | 0.246 | 0.248 | 0.247 | 0.248 |
| Within $R^2$ | 0.012 | 0.012 | 0.013 | 0.014 | 0.018 | 0.020 | 0.019 | 0.021 |

*Note:* $^{*}p<0.1$; $^{**}p<0.05$; $^{***}p<0.01$. Clustered (country) std. errors in parentheses.

## SM3.3. Goods and service jobs

Tables SM34 and SM35 estimate the models of Table 4 separately for jobs in goods-producing and in service industries. Relatedness is associated with entry and exit in both sectors, and the industrial coefficient is larger than the occupational one in both. The interaction between occupational and industrial relatedness is not significant in either sector.

Table SM36 pools the two sectors and interacts each relatedness measure with an indicator for service jobs. The coefficients without this interaction are the slopes for goods jobs. The industrial coefficient is weaker for service jobs, significantly so for exit, and the interaction between occupational and industrial relatedness is lower for service jobs in entry.

Tables SM37 and SM38 separate each relatedness measure into goods and services. Industrial relatedness splits exactly into the part that comes from related goods industries and the part that comes from related service industries. Occupations are not goods or services, so occupational relatedness has no such split. For this reason, we recompute it twice, from the occupational structure of employment in goods industries and in service industries, each time with its own revealed comparative advantage, proximity, and density. These two measures do not add up to occupational relatedness. Columns 2 and 6 of Tables SM37 and SM38 correspond to columns 4, 5, 9, and 10 of Table 4.

Entry into service jobs is associated mainly with relatedness to service industries. Entry into goods jobs has a larger, though not significantly larger, coefficient for relatedness to goods industries. Relatedness to goods industries is more strongly associated with lower exit in both sectors. The occupational structure of service-industry employment is more strongly associated with entry and exit than that of goods industries.

Tables SM39 and SM40 repeat the industry-split models with job fixed effects, with country×year and job fixed effects, and with transitions measured over two and three years. Relatedness to goods industries is more strongly associated with lower exit than relatedness to service industries in every specification. Yet, the difference is not always significant, and it is negligible for service jobs with country×year and job fixed effects. Entry into goods jobs is more strongly associated with relatedness to goods industries in every specification, significantly so with job fixed effects. Entry into service jobs is more strongly associated with relatedness to service industries in the baseline models and with longer transitions, but not with job fixed effects.

**Table SM34. Entry into related jobs, estimated separately for goods and service jobs (compare columns 1–3 of Table 4).**

| | *Dependent variable:* Entry | | | | | |
|---|---|---|---|---|---|---|
| | Goods jobs | | | Service jobs | | |
| | (1) | (2) | (3) | (4) | (5) | (6) |
| Relatedness density | 0.239*** | | | 0.323*** | | |
| | (0.078) | | | (0.076) | | |
| Occupational relatedness | | 0.057*** | 0.032 | | 0.063*** | 0.083** |
| | | (0.013) | (0.035) | | (0.017) | (0.034) |
| Industrial relatedness | | 0.252*** | 0.227*** | | 0.164*** | 0.187*** |
| | | (0.042) | (0.049) | | (0.036) | (0.063) |
| Occ. × Ind. | | | 0.073 | | | −0.065 |
| | | | (0.088) | | | (0.127) |
| Ubiquity | 0.010* | 0.013*** | 0.013*** | 0.003 | 0.010*** | 0.010*** |
| | (0.005) | (0.004) | (0.004) | (0.003) | (0.003) | (0.003) |
| Country fixed effects | Yes | Yes | Yes | Yes | Yes | Yes |
| Time fixed effects | Yes | Yes | Yes | Yes | Yes | Yes |
| Observations | 25,331 | 25,331 | 25,331 | 32,220 | 32,220 | 32,220 |
| R2 | 0.029 | 0.037 | 0.037 | 0.027 | 0.031 | 0.031 |
| Within R2 | 0.007 | 0.016 | 0.016 | 0.007 | 0.011 | 0.011 |

*Note:* *p<0.1; **p<0.05; ***p<0.01. Clustered (country) std. errors in parentheses.

**Table SM35. Exit from related jobs, estimated separately for goods and service jobs (compare columns 6–8 of Table 4).**

| | *Dependent variable:* Exit | | | | | |
|---|---|---|---|---|---|---|
| | Goods jobs | | | Service jobs | | |
| | (1) | (2) | (3) | (4) | (5) | (6) |
| Relatedness density | −0.550*** | | | −0.609*** | | |
| | (0.108) | | | (0.112) | | |
| Occupational relatedness | | −0.092*** | −0.052 | | −0.100*** | 0.014 |
| | | (0.025) | (0.098) | | (0.028) | (0.062) |
| Industrial relatedness | | −0.398*** | −0.358*** | | −0.282*** | −0.178* |
| | | (0.073) | (0.128) | | (0.056) | (0.088) |
| Occ. × Ind. | | | −0.081 | | | −0.203 |
| | | | (0.192) | | | (0.130) |
| Ubiquity | −0.038*** | −0.036*** | −0.036*** | −0.050*** | −0.045*** | −0.045*** |
| | (0.005) | (0.004) | (0.004) | (0.005) | (0.005) | (0.005) |
| Country fixed effects | Yes | Yes | Yes | Yes | Yes | Yes |
| Time fixed effects | Yes | Yes | Yes | Yes | Yes | Yes |
| Observations | 16,353 | 16,353 | 16,353 | 18,128 | 18,128 | 18,128 |
| R2 | 0.083 | 0.091 | 0.091 | 0.090 | 0.093 | 0.094 |
| Within R2 | 0.026 | 0.035 | 0.035 | 0.042 | 0.045 | 0.046 |

*Note:* *p<0.1; **p<0.05; ***p<0.01. Clustered (country) std. errors in parentheses.

**Table SM36. Entry and exit, pooling goods and service jobs, with service-job interactions.**

| | *Dependent variable:* | | | | | |
|---|---|---|---|---|---|---|
| | | Entry | | | Exit | |
| | (1) | (2) | (3) | (4) | (5) | (6) |
| Relatedness density | 0.266*** | | | −0.614*** | | |
| | (0.071) | | | (0.106) | | |
| Density × Service job | 0.096* | | | 0.055* | | |
| | (0.049) | | | (0.030) | | |
| Occupational relatedness | | 0.053*** | 0.014 | | −0.084*** | 0.000 |
| | | (0.014) | (0.032) | | (0.023) | (0.082) |
| Occ. × Service job | | 0.008 | 0.084** | | −0.024 | −0.038 |
| | | (0.020) | (0.035) | | (0.015) | (0.051) |
| Industrial relatedness | | 0.245*** | 0.206*** | | −0.414*** | −0.327*** |
| | | (0.039) | (0.048) | | (0.068) | (0.107) |
| Ind. × Service job | | −0.018 | 0.064 | | 0.129*** | 0.107** |
| | | (0.040) | (0.055) | | (0.030) | (0.046) |
| Occ. × Ind. | | | 0.122 | | | −0.170 |
| | | | (0.086) | | | (0.167) |
| Occ. × Ind. × Service job | | | −0.256** | | | 0.044 |
| | | | (0.125) | | | (0.099) |
| Service job, ubiquity | Yes | Yes | Yes | Yes | Yes | Yes |
| Country fixed effects | Yes | Yes | Yes | Yes | Yes | Yes |
| Time fixed effects | Yes | Yes | Yes | Yes | Yes | Yes |
| Observations | 57,551 | 57,551 | 57,551 | 34,481 | 34,481 | 34,481 |
| R2 | 0.022 | 0.029 | 0.029 | 0.083 | 0.090 | 0.090 |
| Within R2 | 0.009 | 0.015 | 0.016 | 0.034 | 0.041 | 0.041 |

*Note:* *p<0.1; **p<0.05; ***p<0.01. Clustered (country) std. errors in parentheses.

**Table SM37. Entry into related jobs, with occupational and industrial relatedness split into goods and services (compare columns 4 and 5 of Table 4).**

Columns 1 and 5 repeat columns 2 and 5 of Table SM34. Columns 7 and 8 exclude 228 service-job observations without a goods-industry occupational measure.

| | *Dependent variable:* | | | | | | | |
|---|---|---|---|---|---|---|---|---|
| | Entry into goods jobs | | | | Entry into service jobs | | | |
| | Margins | Industry split | Occupation split | Both split | Margins | Industry split | Occupation split | Both split |
| | (1) | (2) | (3) | (4) | (5) | (6) | (7) | (8) |
| Occupational relatedness | 0.057*** | 0.057*** | | | 0.063*** | 0.064*** | | |
| | (0.013) | (0.013) | | | (0.017) | (0.017) | | |
| Occupational, goods employment | | | 0.033** | 0.034** | | | 0.020* | 0.019* |
| | | | (0.016) | (0.016) | | | (0.011) | (0.011) |
| Occupational, service employment | | | 0.060*** | 0.060*** | | | 0.071*** | 0.072*** |
| | | | (0.014) | (0.013) | | | (0.014) | (0.014) |
| Industrial relatedness | 0.252*** | | 0.255*** | | 0.164*** | | 0.175*** | |
| | (0.042) | | (0.043) | | (0.036) | | (0.037) | |
| Industrial, goods industries | | 0.288*** | | 0.289*** | | 0.087* | | 0.092* |
| | | (0.067) | | (0.067) | | (0.047) | | (0.046) |
| Industrial, service industries | | 0.214*** | | 0.220*** | | 0.224*** | | 0.239*** |
| | | (0.050) | | (0.052) | | (0.055) | | (0.055) |
| Ubiquity | 0.013*** | 0.013*** | 0.013*** | 0.013*** | 0.010*** | 0.010*** | 0.010*** | 0.010*** |
| | (0.004) | (0.004) | (0.004) | (0.004) | (0.003) | (0.003) | (0.003) | (0.003) |
| Country fixed effects | Yes | Yes | Yes | Yes | Yes | Yes | Yes | Yes |
| Year fixed effects | Yes | Yes | Yes | Yes | Yes | Yes | Yes | Yes |
| Observations | 25,331 | 25,331 | 25,331 | 25,331 | 32,220 | 32,220 | 31,992 | 31,992 |
| $R^2$ | 0.037 | 0.037 | 0.039 | 0.039 | 0.031 | 0.031 | 0.033 | 0.033 |
| Within $R^2$ | 0.016 | 0.016 | 0.018 | 0.018 | 0.011 | 0.011 | 0.012 | 0.013 |

*Note:* *$p<0.1$; **$p<0.05$; ***$p<0.01$. Clustered (country) std. errors in parentheses.

**Table SM38. Exit from related jobs, with occupational and industrial relatedness split into goods and services (compare columns 9 and 10 of Table 4).**

Columns 1 and 5 repeat columns 2 and 5 of Table SM35. Columns 7 and 8 exclude 94 service-job observations without a goods-industry occupational measure.

| | *Dependent variable:* | | | | | | | |
|---|---|---|---|---|---|---|---|---|
| | Exit from goods jobs | | | | Exit from service jobs | | | |
| | Margins | Industry split | Occupation split | Both split | Margins | Industry split | Occupation split | Both split |
| | (1) | (2) | (3) | (4) | (5) | (6) | (7) | (8) |
| Occupational relatedness | −0.092*** | −0.091*** | | | −0.100*** | −0.100*** | | |
| | (0.025) | (0.024) | | | (0.028) | (0.027) | | |
| Occupational, goods employment | | | −0.048** | −0.047** | | | −0.035 | −0.035 |
| | | | (0.020) | (0.021) | | | (0.024) | (0.023) |
| Occupational, service employment | | | −0.075*** | −0.074*** | | | −0.095*** | −0.093*** |
| | | | (0.023) | (0.024) | | | (0.026) | (0.026) |
| Industrial relatedness | −0.398*** | | −0.402*** | | −0.282*** | | −0.283*** | |
| | (0.073) | | (0.074) | | (0.056) | | (0.057) | |
| Industrial, goods industries | | −0.585*** | | −0.584*** | | −0.566*** | | −0.550*** |
| | | (0.102) | | (0.101) | | (0.102) | | (0.101) |
| Industrial, service industries | | −0.235*** | | −0.243*** | | −0.157*** | | −0.167*** |
| | | (0.078) | | (0.081) | | (0.054) | | (0.056) |
| Ubiquity | −0.036*** | −0.037*** | −0.036*** | −0.037*** | −0.045*** | −0.043*** | −0.046*** | −0.043*** |
| | (0.004) | (0.005) | (0.005) | (0.005) | (0.005) | (0.005) | (0.005) | (0.005) |
| Country fixed effects | Yes | Yes | Yes | Yes | Yes | Yes | Yes | Yes |
| Year fixed effects | Yes | Yes | Yes | Yes | Yes | Yes | Yes | Yes |
| Observations | 16,353 | 16,353 | 16,353 | 16,353 | 18,128 | 18,128 | 18,034 | 18,034 |
| $R^2$ | 0.091 | 0.093 | 0.091 | 0.093 | 0.093 | 0.095 | 0.094 | 0.096 |
| Within $R^2$ | 0.035 | 0.037 | 0.035 | 0.037 | 0.045 | 0.048 | 0.046 | 0.048 |

*Note:* *$p<0.1$; **$p<0.05$; ***$p<0.01$. Clustered (country) std. errors in parentheses.

**Table SM39. Entry into related jobs with industrial relatedness split into goods and service industries, robustness checks (compare columns 4 and 5 of Table 4).** Columns 1 and 6 repeat the baseline models; the other columns add job fixed effects, use country×year and job fixed effects, or measure transitions over two or three years.

| | *Dependent variable:* | | | | | | | | | |
|---|---|---|---|---|---|---|---|---|---|---|
| | Entry into goods jobs | | | | | Entry into service jobs | | | | |
| | (1) | (2) | (3) | (4) | (5) | (6) | (7) | (8) | (9) | (10) |
| Occupational relatedness | 0.057*** | 0.054*** | 0.070*** | 0.097*** | 0.106*** | 0.064*** | 0.049** | 0.062*** | 0.100*** | 0.111*** |
| | (0.013) | (0.014) | (0.013) | (0.017) | (0.020) | (0.017) | (0.020) | (0.020) | (0.020) | (0.025) |
| Industrial, goods industries | 0.288*** | 0.454*** | 0.611*** | 0.396*** | 0.385*** | 0.087* | 0.195*** | 0.210** | 0.106* | 0.137** |
| | (0.067) | (0.101) | (0.117) | (0.086) | (0.090) | (0.047) | (0.069) | (0.082) | (0.053) | (0.065) |
| Industrial, service industries | 0.214*** | −0.015 | −0.034 | 0.197*** | 0.261*** | 0.224*** | 0.123** | 0.180*** | 0.289*** | 0.291*** |
| | (0.050) | (0.062) | (0.061) | (0.053) | (0.058) | (0.055) | (0.052) | (0.064) | (0.063) | (0.066) |
| Ubiquity | 0.013*** | −0.029*** | −0.028*** | 0.019*** | 0.021*** | 0.010*** | −0.024*** | −0.024*** | 0.015*** | 0.015*** |
| | (0.004) | (0.006) | (0.006) | (0.006) | (0.007) | (0.003) | (0.005) | (0.005) | (0.004) | (0.004) |
| Country fixed effects | Yes | Yes | No | Yes | Yes | Yes | Yes | No | Yes | Yes |
| Year fixed effects | Yes | Yes | No | Yes | Yes | Yes | Yes | No | Yes | Yes |
| Country×year fixed effects | No | No | Yes | No | No | No | No | Yes | No | No |
| Job fixed effects | No | Yes | Yes | No | No | No | Yes | Yes | No | No |
| Transition length (years) | 1 | 1 | 1 | 2 | 3 | 1 | 1 | 1 | 2 | 3 |
| Observations | 25,331 | 25,331 | 25,331 | 20,893 | 16,659 | 32,220 | 32,220 | 32,220 | 26,565 | 21,121 |
| Within $R^2$ | 0.016 | 0.010 | 0.013 | 0.021 | 0.023 | 0.011 | 0.006 | 0.007 | 0.016 | 0.016 |

*Note:* *$p<0.1$; **$p<0.05$; ***$p<0.01$. Clustered (country) std. errors in parentheses.

**Table SM40. Exit from related jobs with industrial relatedness split into goods and service industries, robustness checks (compare columns 9 and 10 of Table 4).** Columns 1 and 6 repeat the baseline models; the other columns add job fixed effects, use country×year and job fixed effects, or measure transitions over two or three years.

| | *Dependent variable:* | | | | | | | | | |
|---|---|---|---|---|---|---|---|---|---|---|
| | Exit from goods jobs | | | | | Exit from service jobs | | | | |
| | (1) | (2) | (3) | (4) | (5) | (6) | (7) | (8) | (9) | (10) |
| Occupational relatedness | −0.091*** | −0.059*** | −0.082*** | −0.136*** | −0.155*** | −0.100*** | −0.031 | −0.037 | −0.132*** | −0.155*** |
| | (0.024) | (0.021) | (0.023) | (0.033) | (0.041) | (0.027) | (0.025) | (0.026) | (0.038) | (0.046) |
| Industrial, goods industries | −0.585*** | −0.616*** | −0.727*** | −0.535*** | −0.576*** | −0.566*** | −0.440*** | −0.269** | −0.632*** | −0.591*** |
| | (0.102) | (0.118) | (0.124) | (0.115) | (0.144) | (0.102) | (0.129) | (0.116) | (0.118) | (0.133) |
| Industrial, service industries | −0.235*** | −0.144 | −0.133 | −0.330*** | −0.320*** | −0.157*** | −0.127* | −0.258*** | −0.244*** | −0.249*** |
| | (0.078) | (0.111) | (0.123) | (0.103) | (0.107) | (0.054) | (0.073) | (0.074) | (0.067) | (0.072) |
| Ubiquity | −0.037*** | 0.054*** | 0.054*** | −0.050*** | −0.050*** | −0.043*** | 0.044*** | 0.043*** | −0.057*** | −0.063*** |
| | (0.005) | (0.007) | (0.007) | (0.007) | (0.008) | (0.005) | (0.007) | (0.007) | (0.007) | (0.008) |
| Country fixed effects | Yes | Yes | No | Yes | Yes | Yes | Yes | No | Yes | Yes |
| Year fixed effects | Yes | Yes | No | Yes | Yes | Yes | Yes | No | Yes | Yes |
| Country×year fixed effects | No | No | Yes | No | No | No | No | Yes | No | No |
| Job fixed effects | No | Yes | Yes | No | No | No | Yes | Yes | No | No |
| Transition length (years) | 1 | 1 | 1 | 2 | 3 | 1 | 1 | 1 | 2 | 3 |
| Observations | 16,353 | 16,353 | 16,353 | 13,410 | 10,649 | 18,128 | 18,128 | 18,128 | 14,845 | 11,831 |
| Within $R^2$ | 0.037 | 0.021 | 0.023 | 0.044 | 0.046 | 0.048 | 0.011 | 0.012 | 0.062 | 0.065 |

*Note:* *p<0.1; **p<0.05; ***p<0.01. Clustered (country) std. errors in parentheses.

## SM3.4. Industry subsampling

We test whether the relatedness results depend on the unequal numbers of occupation and industry categories. To do this, we draw 11 distinct ISIC Rev. 4 divisions without replacement from the original 88. Each subset covers all 29 countries from 2018 to 2024, and the occupation classification retains its 10 major groups and the unclassified category. For each subset, we recalculate revealed comparative advantage, relatedness, ubiquity, and adjacent-year entry and exit, and then estimate the six all-jobs models of Table 4 with country and year fixed effects. Table SM41 uses 500 subsets in which every occupation group has positive employment somewhere in the pooled country-year panel. Table SM42 uses 500 unrestricted subsets.

Tables SM41 and SM42 give median coefficients and 2.5th–97.5th percentiles across subsets. The brackets report the variation of the estimated coefficients across industry selections. For the additive models in columns 2 and 5, the final rows give the median gap and the share of subsets with a larger absolute industrial coefficient. They also give the share with both that ordering and rejection of coefficient equality at 5%, using country-clustered covariance matrices.

**Table SM41. Industry subsampling retaining all 11 occupation groups.**

| | Entry | | | Exit | | |
|---|---|---|---|---|---|---|
| | (1) | (2) | (3) | (4) | (5) | (6) |
| Relatedness density | 0.238 | | | −0.349 | | |
| | [0.059, 0.395] | | | [−0.557, −0.168] | | |
| Occupational relatedness | | 0.057 | 0.012 | | −0.110 | −0.168 |
| | | [0.013, 0.130] | [−0.076, 0.094] | | [−0.194, −0.044] | [−0.379, 0.017] |
| Industrial relatedness | | 0.124 | 0.065 | | −0.168 | −0.230 |
| | | [0.053, 0.202] | [−0.038, 0.166] | | [−0.296, −0.071] | [−0.454, −0.026] |
| Occ. × Ind. | | | 0.156 | | | 0.119 |
| | | | [−0.090, 0.484] | | | [−0.233, 0.421] |
| Ubiquity | 0.004 | 0.008 | 0.008 | −0.047 | −0.043 | −0.043 |
| | [−0.006, 0.016] | [−0.001, 0.020] | [−0.001, 0.020] | [−0.068, −0.028] | [−0.062, −0.026] | [−0.062, −0.026] |
| Country fixed effects | Yes | Yes | Yes | Yes | Yes | Yes |
| Time fixed effects | Yes | Yes | Yes | Yes | Yes | Yes |
| Observations (median) | 7,174 | 7,174 | 7,174 | 4,451 | 4,451 | 4,451 |
| Observation range | [5,339, 8,777] | [5,339, 8,777] | [5,339, 8,777] | [3,123, 5,482] | [3,123, 5,482] | [3,123, 5,482] |
| Median $R^2$ | 0.025 | 0.031 | 0.032 | 0.093 | 0.102 | 0.103 |
| Median within $R^2$ | 0.007 | 0.013 | 0.014 | 0.036 | 0.044 | 0.045 |
| Ind. − Occ. (median) | | 0.066 | | | −0.058 | |
| Ind. larger (%) | | 91.2 | | | 82.6 | |
| Larger and $p < .05$ (%) | | 48.2 | | | 25.6 | |

Note: Median coefficients; brackets show 2.5th–97.5th percentiles across 500 draws. Gap comparisons refer to columns (2) and (5); tests are country-clustered.

**Table SM42. Unrestricted industry subsampling.**

| | Entry | | | Exit | | |
|---|---|---|---|---|---|---|
| | (1) | (2) | (3) | (4) | (5) | (6) |
| Relatedness density | 0.269 | | | −0.393 | | |
| | [0.080, 0.440] | | | [−0.596, −0.193] | | |
| Occupational relatedness | | 0.058 | 0.003 | | −0.107 | −0.171 |
| | | [0.010, 0.129] | [−0.094, 0.102] | | [−0.200, −0.036] | [−0.348, 0.030] |
| Industrial relatedness | | 0.156 | 0.093 | | −0.192 | −0.252 |
| | | [0.066, 0.259] | [−0.027, 0.257] | | [−0.317, −0.086] | [−0.457, −0.059] |
| Occ. × Ind. | | | 0.166 | | | 0.111 |
| | | | [−0.108, 0.496] | | | [−0.236, 0.380] |
| Ubiquity | 0.005 | 0.010 | 0.010 | −0.047 | −0.043 | −0.043 |
| | [−0.006, 0.022] | [−0.001, 0.026] | [−0.001, 0.025] | [−0.070, −0.029] | [−0.064, −0.027] | [−0.064, −0.027] |
| Country fixed effects | Yes | Yes | Yes | Yes | Yes | Yes |
| Time fixed effects | Yes | Yes | Yes | Yes | Yes | Yes |
| Observations (median) | 7,050.5 | 7,050.5 | 7,050.5 | 4,479 | 4,479 | 4,479 |
| Observation range | [5,345, 9,392] | [5,345, 9,392] | [5,345, 9,392] | [3,327, 5,996] | [3,327, 5,996] | [3,327, 5,996] |
| Median $R^2$ | 0.029 | 0.038 | 0.039 | 0.099 | 0.108 | 0.109 |
| Median within $R^2$ | 0.008 | 0.017 | 0.019 | 0.034 | 0.044 | 0.045 |
| Ind. − Occ. (median) | | 0.095 | | | −0.080 | |
| Ind. larger (%) | | 97.2 | | | 89.2 | |
| Larger and $p < .05$ (%) | | 63.4 | | | 32.8 | |

Note: Median coefficients; brackets show 2.5th–97.5th percentiles across 500 draws. Gap comparisons refer to columns (2) and (5); tests are country-clustered.

In addition, for the subsets retaining all occupation groups, we estimate uncertainty in the mean additive coefficients with a country-level pairs bootstrap. For each outcome, the mean gap over S = 500 subsets is

$$\hat{\Delta} = \frac{1}{S}\sum_{s=1}^{S} \left(\hat{\beta}_{I,s} - \hat{\beta}_{O,s}\right).$$

where I and O denote industrial and occupational relatedness.

We sample 29 complete country panels with replacement in each of B = 1,000 bootstrap resamples. Within each resample, we check occupation coverage again, rebuild the variables and entry/exit samples, and estimate the additive models for 500 eligible industry subsets. Each country resample is shared by all subsets and the 88-industry baseline.

Let $\widehat{\Delta}_b^*$ denote the mean gap in bootstrap resample b, and $\bar{\Delta}^*$ its average across resamples. The bootstrap standard error is

$$\widehat{SE}(\hat{\Delta}) = \sqrt{\frac{1}{B-1}\sum_{b=1}^{B}\left(\hat{\Delta}_b^* - \bar{\Delta}^*\right)^2}.$$

Using quantiles $q_p^*$ of the bootstrap estimates, the basic 95% confidence interval is

$$CI_{0.95} = \left[2\widehat{\Delta} - q_{0.975}^*, 2\widehat{\Delta} - q_{0.025}^*\right].$$

We apply this interval construction to all quantities in Table SM43. Sensitivity checks use percentile intervals, 1,000 industry subsets, and deletion of one country at a time. Inference assumes independent country panels, with the time period and classification fixed.

**Table SM43. Country-bootstrap inference for mean coefficients and gaps under industry subsampling.**

| Quantity | Entry estimate | Basic 95% CI | Exit estimate | Basic 95% CI |
|---|---|---|---|---|
| Mean occupational coefficient | 0.062 | [0.038, 0.084] | −0.111 | [−0.174, −0.083] |
| Mean industrial coefficient | 0.125 | [0.092, 0.159] | −0.173 | [−0.249, −0.150] |
| Mean industrial - occupational gap | 0.063 | [0.032, 0.088] | −0.062 | [−0.115, −0.033] |
| Paired gap reduction relative to baseline | 0.112 | [0.056, 0.187] | 0.161 | [0.114, 0.310] |

Note: Means across 500 industry subsets retaining all occupation groups. Basic 95% confidence intervals use 1,000 country bootstrap resamples.

# SM4. Combined ILOSTAT and Eurostat data

Tables SM44–SM47 estimate the models of Tables 1–4 using ten ISCO-08 occupation groups and 21 industry sections, with Eurostat data filling gaps in the ILOSTAT coverage. Annual filters retain 189–193 of the 210 possible jobs. The 2020 matrix covers 71 countries and 189 jobs, compared with 53 countries and 758 jobs in the main analysis.

Tables SM44–SM46 use two-year averages of ECI (jobs) for 2017–2022, standardized over the pooled panel after aligning the annual signs to the 2020 ILOSTAT reference. Each sample adds 16 countries (Belgium, Bulgaria, Croatia, Denmark, Finland, Germany, Hungary, Ireland, Lithuania, the Netherlands, Norway, Poland, Romania, Slovenia, Spain, and Sweden). The income, inequality, and emissions samples cover 72, 63, and 62 countries. Table SM47 recalculates specialization, relatedness, and ubiquity for adjacent years between 2018 and 2024, and covers 79 countries and 191 jobs, compared with 29 countries in Table 4.

The ECI (jobs) coefficient remains positive for income and negative in the full inequality model, with the most consistent inequality estimates for services. Relatedness remains positively associated with entry and negatively with exit. In the full emissions model, the ECI (jobs) coefficient changes from −0.039 to −0.015 and is no longer significant. The goods-only coefficients become positive and are not significant.

**Table SM44. Income (GDP) — three two-year periods (2017–2022) with period fixed effects; combined ILOSTAT and Eurostat data.**

| | *Dependent variable:* Log GDP per capita | | | | | | | | | | |
|---|---|---|---|---|---|---|---|---|---|---|---|
| | (1) | (2) | (3) | (4) | (5) | (6) | (7) | (8) | (9) | (10) | (11) |
| ECI (jobs) | 0.392*** | | | | 0.250*** | | | | | | |
| | (0.024) | | | | (0.037) | | | | | | |
| ECI (jobs), goods only | | | | | | 0.355*** | 0.167*** | | | 0.179*** | 0.114*** |
| | | | | | | (0.028) | (0.038) | | | (0.040) | (0.040) |
| ECI (jobs), services only | | | | | | | | 0.379*** | 0.193*** | 0.232*** | 0.131*** |
| | | | | | | | | (0.026) | (0.035) | (0.045) | (0.040) |
| ECI (trade) | | 0.345*** | | | 0.045 | | 0.094** | | 0.052 | | 0.052 |
| | | (0.032) | | | (0.035) | | (0.039) | | (0.035) | | (0.037) |
| ECI (technology) | | | 0.295*** | | 0.089*** | | 0.110*** | | 0.116*** | | 0.091*** |
| | | | (0.022) | | (0.031) | | (0.037) | | (0.035) | | (0.032) |
| ECI (research) | | | | 0.195*** | 0.027 | | 0.045** | | 0.051** | | 0.041** |
| | | | | (0.027) | (0.019) | | (0.022) | | (0.022) | | (0.020) |
| Log population | 0.025** | −0.064*** | −0.090*** | −0.074*** | −0.018 | 0.007 | −0.046*** | 0.033** | −0.030* | 0.030** | −0.021 |
| | (0.012) | (0.017) | (0.019) | (0.018) | (0.014) | (0.015) | (0.014) | (0.015) | (0.017) | (0.014) | (0.015) |
| Log natural resource rents | −0.019 | 0.008 | −0.027** | −0.053*** | −0.008 | −0.013 | 0.005 | −0.034** | −0.012 | −0.017 | −0.004 |
| | (0.012) | (0.018) | (0.013) | (0.020) | (0.013) | (0.016) | (0.014) | (0.013) | (0.014) | (0.014) | (0.015) |
| Period fixed effects | Yes | Yes | Yes | Yes | Yes | Yes | Yes | Yes | Yes | Yes | Yes |
| Observations | 185 | 185 | 185 | 185 | 185 | 185 | 185 | 185 | 185 | 185 | 185 |
| $R^2$ | 0.852 | 0.693 | 0.780 | 0.527 | 0.881 | 0.765 | 0.863 | 0.791 | 0.862 | 0.837 | 0.878 |
| Within $R^2$ | 0.850 | 0.688 | 0.777 | 0.521 | 0.879 | 0.762 | 0.861 | 0.788 | 0.860 | 0.834 | 0.877 |

*Note:* *$p<0.1$; **$p<0.05$; ***$p<0.01$. Clustered (country) std. errors in parentheses. Combined ILOSTAT–Eurostat ECI (jobs) based on industry sections, averaged over two-year periods in 2017–2022. Sector indices use jobs from sections A–F (goods) or G–U (services).

**Table SM45. Gini inequality (ATG) — three two-year periods (2017–2022) with period fixed effects; combined ILOSTAT and Eurostat data.**

| | *Dependent variable:* Standardized ATG Gini | | | | | | | | | | |
|---|---|---|---|---|---|---|---|---|---|---|---|
| | (1) | (2) | (3) | (4) | (5) | (6) | (7) | (8) | (9) | (10) | (11) |
| ECI (jobs) | −0.597 | | | | −0.931*** | | | | | | |
| | (0.359) | | | | (0.289) | | | | | | |
| ECI (jobs), goods only | | | | | | −0.299 | −0.455** | | | −0.130 | −0.319* |
| | | | | | | (0.240) | (0.204) | | | (0.234) | (0.181) |
| ECI (jobs), services only | | | | | | | | −0.826*** | −0.877*** | −0.785*** | −0.784*** |
| | | | | | | | | (0.297) | (0.263) | (0.295) | (0.252) |
| ECI (trade) | | −0.485** | | | −0.109 | | −0.264 | | −0.061 | | −0.076 |
| | | (0.208) | | | (0.187) | | (0.185) | | (0.204) | | (0.189) |
| ECI (technology) | | | −0.141 | | 0.001 | | −0.065 | | 0.004 | | 0.025 |
| | | | (0.229) | | (0.213) | | (0.220) | | (0.211) | | (0.211) |
| ECI (research) | | | | 0.504*** | 0.606*** | | 0.531*** | | 0.528*** | | 0.561*** |
| | | | | (0.128) | (0.137) | | (0.133) | | (0.130) | | (0.130) |
| Log GDP per capita | 11.456* | 10.290* | 9.074 | 18.631*** | 24.912*** | 10.902* | 23.049*** | 14.283** | 24.983*** | 14.891** | 27.170*** |
| | (5.810) | (6.015) | (5.938) | (6.248) | (6.170) | (6.373) | (7.154) | (5.905) | (6.021) | (5.984) | (6.230) |
| Log GDP per capita, squared | −1.298* | −1.215* | −1.125 | −2.393*** | −2.907*** | −1.306* | −2.743*** | −1.593** | −2.941*** | −1.642** | −3.152*** |
| | (0.661) | (0.692) | (0.684) | (0.738) | (0.716) | (0.717) | (0.814) | (0.666) | (0.706) | (0.670) | (0.723) |
| Log population | 0.116 | 0.234*** | 0.206** | 0.080 | −0.014 | 0.155* | 0.096 | 0.066 | −0.032 | 0.063 | −0.048 |
| | (0.099) | (0.087) | (0.090) | (0.074) | (0.092) | (0.090) | (0.080) | (0.096) | (0.099) | (0.098) | (0.099) |
| Log natural resource rents | 0.063 | −0.013 | 0.066 | 0.073 | 0.049 | 0.052 | 0.006 | 0.073 | 0.068 | 0.066 | 0.050 |
| | (0.054) | (0.066) | (0.055) | (0.051) | (0.053) | (0.057) | (0.059) | (0.053) | (0.057) | (0.058) | (0.055) |
| Period fixed effects | Yes | Yes | Yes | Yes | Yes | Yes | Yes | Yes | Yes | Yes | Yes |
| Observations | 152 | 152 | 152 | 152 | 152 | 152 | 152 | 152 | 152 | 152 | 152 |
| $R^2$ | 0.349 | 0.359 | 0.322 | 0.431 | 0.514 | 0.332 | 0.485 | 0.395 | 0.525 | 0.398 | 0.540 |
| Within $R^2$ | 0.340 | 0.350 | 0.312 | 0.423 | 0.507 | 0.323 | 0.478 | 0.387 | 0.518 | 0.389 | 0.533 |

*Note:* *$p<0.1$; **$p<0.05$; ***$p<0.01$. Clustered (country) std. errors in parentheses. Combined ILOSTAT–Eurostat ECI (jobs) based on industry sections, averaged over two-year periods in 2017–2022. Sector indices use jobs from sections A–F (goods) or G–U (services).

**Table SM46. Emissions intensity — three two-year periods (2017–2022) with country and period fixed effects; combined ILOSTAT and Eurostat data.**

| | *Dependent variable:* Log emissions per unit of GDP | | | | | | | | | | |
|---|---|---|---|---|---|---|---|---|---|---|---|
| | (1) | (2) | (3) | (4) | (5) | (6) | (7) | (8) | (9) | (10) | (11) |
| ECI (jobs) | −0.013 | | | | −0.015 | | | | | | |
| | (0.031) | | | | (0.032) | | | | | | |
| ECI (jobs), goods only | | | | | | 0.010 | 0.008 | | | 0.011 | 0.009 |
| | | | | | | (0.016) | (0.017) | | | (0.015) | (0.017) |
| ECI (jobs), services only | | | | | | | | −0.030 | −0.028 | −0.031 | −0.028 |
| | | | | | | | | (0.022) | (0.022) | (0.021) | (0.021) |
| ECI (trade) | | 0.007 | | | 0.008 | | −0.008 | | 0.011 | | 0.004 |
| | | (0.041) | | | (0.047) | | (0.048) | | (0.046) | | (0.048) |
| ECI (technology) | | | 0.002 | | −0.003 | | −0.003 | | −0.008 | | −0.009 |
| | | | (0.019) | | (0.017) | | (0.017) | | (0.016) | | (0.017) |
| ECI (research) | | | | −0.033** | −0.033* | | −0.033* | | −0.029 | | −0.029 |
| | | | | (0.016) | (0.018) | | (0.017) | | (0.019) | | (0.018) |
| Log GDP per capita | −0.578*** | −0.575*** | −0.574*** | −0.632*** | −0.638*** | −0.577*** | −0.634*** | −0.590*** | −0.643*** | −0.593*** | −0.644*** |
| | (0.117) | (0.118) | (0.118) | (0.111) | (0.112) | (0.117) | (0.110) | (0.114) | (0.108) | (0.113) | (0.107) |
| Log population | 0.015 | 0.041 | 0.037 | −0.038 | −0.059 | 0.034 | −0.047 | −0.048 | −0.107 | −0.052 | −0.113 |
| | (0.218) | (0.245) | (0.249) | (0.219) | (0.221) | (0.246) | (0.235) | (0.204) | (0.209) | (0.205) | (0.210) |
| Log natural resource rents | 0.004 | 0.004 | 0.004 | 0.003 | 0.004 | 0.004 | 0.003 | 0.005 | 0.005 | 0.005 | 0.005 |
| | (0.007) | (0.007) | (0.007) | (0.007) | (0.007) | (0.007) | (0.007) | (0.007) | (0.006) | (0.006) | (0.006) |
| Country fixed effects | Yes | Yes | Yes | Yes | Yes | Yes | Yes | Yes | Yes | Yes | Yes |
| Period fixed effects | Yes | Yes | Yes | Yes | Yes | Yes | Yes | Yes | Yes | Yes | Yes |
| Observations | 174 | 174 | 174 | 174 | 174 | 174 | 174 | 174 | 174 | 174 | 174 |
| $R^2$ | 0.992 | 0.992 | 0.992 | 0.992 | 0.993 | 0.992 | 0.993 | 0.992 | 0.993 | 0.992 | 0.993 |
| Within $R^2$ | 0.227 | 0.224 | 0.224 | 0.262 | 0.266 | 0.228 | 0.264 | 0.251 | 0.284 | 0.256 | 0.287 |

*Note:* *$p<0.1$; **$p<0.05$; ***$p<0.01$. Clustered (country) std. errors in parentheses. Combined ILOSTAT–Eurostat ECI (jobs) based on industry sections, averaged over two-year periods in 2017–2022. Sector indices use jobs from sections A–F (goods) or G–U (services).

**Table SM47. Entry into and exit from related jobs over adjacent years (2018–2024), with country and year fixed effects; combined ILOSTAT and Eurostat data.**

| | | | *Entry* | | | | | *Exit* | | |
|---|---|---|---|---|---|---|---|---|---|---|
| | | All jobs | | Goods | Services | | All jobs | | Goods | Services |
| | (1) | (2) | (3) | (4) | (5) | (6) | (7) | (8) | (9) | (10) |
| Relatedness density | 0.329*** | | | | | −0.357*** | | | | |
| | (0.048) | | | | | (0.071) | | | | |
| Occupational relatedness | | 0.059*** | 0.075*** | 0.088*** | 0.048*** | | −0.064*** | −0.144*** | −0.094*** | −0.054*** |
| | | (0.011) | (0.020) | (0.018) | (0.011) | | (0.015) | (0.051) | (0.027) | (0.016) |
| Industrial relatedness | | 0.099*** | 0.116*** | | | | −0.124*** | −0.202*** | | |
| | | (0.014) | (0.023) | | | | (0.020) | (0.058) | | |
| Industrial, goods | | | | 0.099** | 0.098** | | | | −0.184*** | −0.063 |
| | | | | (0.045) | (0.049) | | | | (0.064) | (0.067) |
| Industrial, services | | | | 0.050 | 0.096*** | | | | −0.008 | −0.124*** |
| | | | | (0.031) | (0.024) | | | | (0.043) | (0.027) |
| Occupational × industrial | | | −0.038 | | | | | 0.134 | | |
| | | | (0.044) | | | | | (0.082) | | |
| Ubiquity | −0.004* | 0.005** | 0.006** | 0.009*** | 0.003 | −0.044*** | −0.046*** | −0.046*** | −0.037*** | −0.050*** |
| | (0.002) | (0.002) | (0.002) | (0.003) | (0.002) | (0.004) | (0.004) | (0.004) | (0.005) | (0.005) |
| Country fixed effects | Yes | Yes | Yes | Yes | Yes | Yes | Yes | Yes | Yes | Yes |
| Year fixed effects | Yes | Yes | Yes | Yes | Yes | Yes | Yes | Yes | Yes | Yes |
| Observations | 30,340 | 30,340 | 30,340 | 8,381 | 21,959 | 24,129 | 24,129 | 24,129 | 7,295 | 16,834 |
| $R^2$ | 0.034 | 0.031 | 0.032 | 0.057 | 0.032 | 0.095 | 0.096 | 0.096 | 0.092 | 0.112 |
| Within $R^2$ | 0.009 | 0.006 | 0.006 | 0.009 | 0.004 | 0.048 | 0.049 | 0.049 | 0.025 | 0.062 |

*Note:* *$p<0.1$; **$p<0.05$; ***$p<0.01$. Clustered (country) std. errors in parentheses. The combined ILOSTAT and Eurostat data cover 2018–2024. Entry and exit are measured over adjacent years. Industrial relatedness is the sum of the contributions from goods (sections A–F) and services (sections G–U).